\documentclass[12pt,a4paper]{article}
\pdfoutput=1
\usepackage[utf8]{inputenc}
\usepackage[T1]{fontenc}
\usepackage{amsmath,amssymb,mathtools,bm}
\usepackage[notrig]{physics}
\usepackage{booktabs}
\usepackage{array}
\usepackage{graphicx}
\usepackage{geometry}
\usepackage{cite}
\usepackage{hyperref}
\usepackage{orcidlink}
\usepackage{microtype}
\usepackage{placeins}
\usepackage{xcolor}

\hypersetup{colorlinks=true,linkcolor=blue,citecolor=blue,urlcolor=cyan}
\graphicspath{{images/}}

\newcommand{\E}{\mathbb{E}}
\newcommand{\Prob}{\mathbb{P}}
\newcommand{\Cov}{\operatorname{Cov}}
\newcommand{\Var}{\operatorname{Var}}
\newcommand{\vect}{\operatorname{vec}}

\newcommand{\Binom}{\operatorname{Binom}}
\newcommand{\artanh}{\operatorname{artanh}}

\newcommand{\cN}{\mathcal{N}}
\newcommand{\pdata}{p_{\mathrm{data}}}
\newcommand{\pemp}{\widehat p_{M}}
\newcommand{\pone}{p^{(1)}_\Theta}

\begin{document}

\title{\textbf{Noise Effects of CD--1 Training near the Mode-Learning Transition in Restricted Boltzmann Machines}}
\author{Sidney Natzuka Junior\,\orcidlink{0009-0003-4756-6108}\thanks{E-mail: \href{mailto:sidney.natzuka@unesp.br}{sidney.natzuka@unesp.br}}\\[1ex]
\normalsize Instituto de F\'isica Te\'orica, Universidade Estadual Paulista (UNESP),\\
\normalsize Rua Dr. Bento Teobaldo Ferraz 271, 01140-070 S\~ao Paulo, SP, Brazil}
\date{}
\maketitle

\begin{abstract}
In one-step contrastive divergence (CD--1) training of Restricted Boltzmann Machines (RBMs), replacing binary hidden states with their conditional means leaves the expected update at fixed weights unchanged, yet determines whether minibatch data and Gibbs sampling noise smears the mode-learning transition into a smooth crossover or delays a sharp bifurcation. Using a continuous-time It\^o framework for online training of centered Bernoulli--Bernoulli RBMs with zero biases and sampled visible reconstructions on a latent-spike data model, we show that hidden-state conditioning splits the transition into two noise classes across three CD--1 variants: all-sampled (AS), sampling both hidden phases; negative-expected (NE), conditioning only the negative phase; and both-expected (BE), conditioning both phases. Under AS and NE, finite additive noise at zero weights is regularized by cubic restoring terms into a smooth crossover whose width scales as the square root of the learning-rate-to-batch-size ratio, which NE narrows relative to AS. Under BE, conditioning both endpoints eliminates additive noise at zero weights, making the unlearned state an absorbing manifold and inducing a negative It\^o shift that keeps it locally stable up to a delayed threshold (linear in the noise ratio in one dimension and modified by angular diffusion at small batches), with a generalized-Gamma amplitude law above onset. Fixing the mode strength, aspect ratio, weight decay, and the product of the noise ratio with visible layer size drives learnability profiles toward size-independent curves where the BE shift vanishes inversely with layer size while the AS and NE crossover width stays finite.
\end{abstract}


\section{Introduction}\label{sec:introduction}

Restricted Boltzmann Machines (RBMs) are bipartite, energy-based generative models that formulate unsupervised distribution learning in the language of equilibrium statistical mechanics \cite{Smolensky1986,AckleyHintonSejnowski1985,LeCunEtAl2006,Hinton2012}. Beyond their foundational role in deep network pretraining and representation learning \cite{HintonOsinderoTeh2006,HintonSalakhutdinov2006,SalakhutdinovMnihHinton2007,LarochelleBengio2008}, RBMs are widely used across the physical sciences to parameterize quantum many-body wave functions \cite{CarleoTroyer2017}, reconstruct thermodynamic ensembles from Monte Carlo configurations \cite{TorlaiMelko2016,Gu2022Thermodynamics}, and extract collective motifs from biological sequences \cite{TubianaCoccoMonasson2019}. At the same time, because an RBM is simple enough to admit analytical control yet expressive enough to capture collective multi-spin interactions once its latent variables are marginalized out \cite{LeRouxBengio2008,MontufarAy2011,HuangToyoizumi2015,TubianaMonasson2017,DecelleFurtlehnerNavasGomezSeoane2024}, it serves as a canonical theoretical laboratory for the learning dynamics of neural networks \cite{DecelleFurtlehner2021}. A central result of this theoretical program is that RBM training proceeds through a sequence of spectral learning transitions: starting from small weights near the unlearned state $W = 0$, the singular vectors of the weight matrix $W$ successively align with the principal components of the data covariance matrix as their eigenvalues cross a critical stability threshold, undergoing continuous pitchfork bifurcations before interacting nonlinearly in the learned phase \cite{KarakidaOkadaAmari2016,DecelleFissoreFurtlehner2017,DecelleFissoreFurtlehner2018,BachtisBiroliDecelleSeoane2024,XuKrzakalaZdeborova2025}.

This mode-by-mode learning closely parallels principal component analysis (PCA). Near $W = 0$, the learning drift is linear in the weights and amplifies them along the eigenvectors of the data covariance whose eigenvalues exceed a threshold (Sec.~\ref{sec:mean-learnability}), much as Hebbian learning does; its normalized form, Oja's rule, converges to the leading principal component \cite{Oja1982}. For the binary data used in this paper (Sec.~\ref{sec:data-model}), the statistical mechanics of unsupervised learning has located both the number of examples above which batch PCA detects the spike direction \cite{BiehlMietzner1993} and the learning rates at which an online version of Oja's rule can detect it \cite{Biehl1994}. In spiked covariance models, sample PCA has the corresponding sample-size threshold, the BBP transition \cite{BaikBenArousPeche2005,Paul2007}; the high-dimensional dynamics of online PCA has been solved exactly \cite{WangLu2016} and described by diffusion approximations \cite{LiWangLiuZhang2017}; and in linear denoising autoencoders, input noise makes the network ignore low-variance directions, with an effect similar to weight decay \cite{PretoriusKroonKamper2018}.

In practice, however, RBMs are rarely trained by following the exact deterministic gradient of the log-likelihood. Evaluating the negative phase of the likelihood gradient requires equilibrating a block Gibbs chain under the model distribution, whose mixing time grows rapidly as the network develops deep energy valleys during training \cite{SalakhutdinovMurray2008,DecelleFurtlehnerSeoane2021,DabelowUeda2022}. To bypass this bottleneck, Hinton's one-step contrastive divergence (CD--1) algorithm \cite{Hinton2002} truncates the Markov chain to a single Gibbs step initialized at a data sample $v^0$, generating a four-state path $v^0 \to h^0 \to v^1 \to h^1$ and constructing the parameter update from the difference between the endpoint correlations at $(v^0, h^0)$ and $(v^1, h^1)$; related alternatives include persistent contrastive divergence (PCD) \cite{Tieleman2008} and short-run non-persistent MCMC \cite{NijkampHillZhuWu2019}. At general weights, truncating the chain biases the expected update relative to the log-likelihood gradient \cite{Yuille2004,CarreiraPerpinanHinton2005,BengioDelalleau2009,FischerIgel2011} and produces a non-conservative drift \cite{SutskeverTieleman2010}, while constant-step CD has been analyzed as a parameter-space Markov chain under regularity assumptions on exponential-family transition kernels \cite{JiangWuJinWong2018} (though those hypotheses do not directly establish a unique invariant law or finite-window equilibration for latent-variable RBMs). Near the unlearned point $W = 0$, however, the CD--1 drift and the maximum-likelihood gradient agree through cubic order, with an $\mathcal{O}(\|W\|^5)$ difference (Appendix~\ref{app:cd1-ml}). Moreover, because a single Gibbs step at $W = 0$ already produces an independent uniform visible state, longer data-restarted CD chains and independently sampled equilibrium negatives share the exact same leading weight-noise coefficients at the origin (Sec.~\ref{sec:landau}), whereas persistent chains retain particle history across weight updates and alter gradient-estimate variance \cite{Tieleman2008,BerglundRaiko2014}. We therefore confine our analysis to data-restarted CD--1, and verify on our enumerable $12 \times 6$ benchmark that CD--1's truncation bias remains small even at trained weights and drops by roughly an order of magnitude after one additional Gibbs step (Appendix~\ref{app:cd1-ml}).

When implementing CD--1 in a Bernoulli--Bernoulli RBM, practitioners choose how hidden states enter the weight update. The practical guide of Ref.~\cite{Hinton2012} prescribes sampling the data-driven hidden state $h^0$ as a binary vector to generate the reconstruction $v^1$, while replacing the final hidden state $h^1$ with its conditional probability because nothing depends on its sampled value; its summary recipe uses probabilities in both statistics alongside random initial weights to break symmetry. In an earlier empirical test on Bars-and-Stripes, Fischer and Igel \cite[Sec.~7.3, Fig.~8]{FischerIgel2014} compared sampled versus expected positive hidden states (with an expected negative hidden state), finding similar log-likelihoods and smaller run-to-run fluctuations when averaging both endpoints. In our centered spin convention ($v_i, h_a \in \{-1, +1\}$), the conditional means are $t(v) = \tanh z(v)$. Keeping both hidden states sampled defines the \emph{all-sampled} (AS) estimator; replacing only the negative-phase state ($h^1 \to t(v^1)$) defines the \emph{negative-expected} (NE) estimator; and replacing both ($h^0 \to t(v^0)$, $h^1 \to t(v^1)$) defines the \emph{both-expected} (BE) estimator. In all three variants, $v^1$ is still drawn from the binary sample $h^0$ (sampling $v^1$ rather than substituting its conditional mean keeps the linear drift identical to maximum likelihood near $W = 0$).

From the perspective of deterministic or mean-field learning theories \cite{HuangToyoizumi2015,GabrieTramelKrzakala2015,DecelleFissoreFurtlehner2017,DecelleFissoreFurtlehner2018}, AS, NE, and BE are indistinguishable because they share the same expected drift $F(\Theta)$ at fixed parameters and therefore the same deterministic bifurcation threshold $\lambda_c$. In minibatch training with learning rate $\epsilon$ and minibatch size $B$, however, parameter trajectories evolve under a stochastic process whose first two conditional jump moments are governed by the single-path covariance matrix $\Gamma(\Theta)$ scaled by $\kappa = \epsilon / B$ \cite{HeskesKappen1991,Heskes1994,MandtHoffmanBlei2017,LiTaiE2017,SmithLe2018,LiMalladiArora2021}. Thus, CD--1 provides a controlled laboratory for stochastic learning dynamics: while PCA thresholds on the same binary data are set by the sample size \cite{BiehlMietzner1993} or the learning rate \cite{Biehl1994}, comparing AS, NE, and BE holds the data and deterministic drift fixed and alters only the structure of the update covariance.

How training noise shapes learned representations has been studied across several settings: effective learning temperatures in replica theories of RBMs \cite{FachechiAgliariAquaroCoolenMulder2025}, Dyson Brownian motion of singular values controlled by $\epsilon/B$ under PCD in Gaussian RBMs \cite{AartsLuciniPark2025}, long-time diffusion along invariant manifolds \cite{HarshTubianaCoccoMonasson2020}, sequential mode learning in linear networks \cite{SaxeMcClellandGanguli2014}, implicit bias and stochastic collapse of SGD onto zero-noise invariant manifolds \cite{HaoChenWeiLeeMa2021,ChenKuninYamamuraGanguli2023,Ziyin2024,ZiyinLiSimonUeda2022,ZiyinLiGalantiUeda2023,ZiyinLiUeda2025}, and fluctuation peaks at specialization transitions \cite{BarberSaadSollich1996}. From a statistical-mechanics standpoint, the underlying bifurcation mechanisms---rounding of a pitchfork by additive noise \cite{CrauelFlandoli1998,CallawayDoanLambRasmussen2017} and threshold shifting with on--off intermittency under multiplicative noise \cite{SchenzleBrand1979,GrahamSchenzle1982,HorsthemkeLefever1984,PlattSpiegelTresser1993,HeagyPlattHammel1994}---are classical, and an It\^o threshold shift on this binary data model was already identified for the normalized overlap in high-dimensional online PCA \cite{Biehl1994} (distinct from the fixed-dimension unnormalized weight threshold from an absorbing state analyzed below). Our contribution here is to identify the centered zero-weight state at which hidden-state conditioning changes the \emph{order} of the CD--1 noise at fixed mean drift, derive the explicit diffusion and cubic renormalization coefficients, and follow the resulting bifurcation physics and finite-size scaling across the full network.

We analyze online training (fresh data samples at every step) on a single-mode, spin-flip-symmetric latent-spike data distribution using centered ($\pm 1$) units \cite{MontavonMuller2012,MelchiorFischerWiskott2016} with biases frozen at zero (robustness to trained biases and uncentered $\{0,1\}$ units, where BE retains finite additive noise at $W = 0$, is tested in Appendix~\ref{app:robustness}). In this setting, hidden-state conditioning splits the mode-learning transition into two distinct \emph{noise classes}:
\begin{enumerate}
    \item \textbf{Additive-noise crossover (AS and NE):} Sampling $h^0$ leaves a finite additive variance $\Gamma_0 > 0$ at $W = 0$. Near $\lambda_c$, cubic restoring terms regularize the diverging linear noise floor into a finite static inverse-variance scale $-\delta_{\text{eff}} \propto \kappa^{1/2}$. Using a self-consistent Gaussian (Hartree) closure \cite{DesaiZwanzig1978,ChaikinLubensky1995}, we obtain a smooth crossover---analogous to a Ginzburg fluctuation window---of half-width $\propto \kappa^{1/2}$ around a weak-field band center $\lambda_T(\kappa)$ ($\kappa \lesssim 10^{-3}$, where transverse local-field variance stays $\lesssim 0.05$), together with a fluctuation-induced sub-threshold tail of excess reconstructed variance down to $\lambda_u \to 1^+$. Within this class, conditioning $h^1$ (NE) obeys $\Gamma_{\text{NE}} \preceq \Gamma_{\text{AS}}$, narrowing the crossover without changing the mean CD--1 update.
    \item \textbf{Multiplicative-noise delayed threshold (BE):} Conditioning both hidden endpoints sets $\Gamma^{WW}_{\text{BE}}(0) = 0$ for centered units at zero hidden bias, making $W = 0$ an absorbing invariant state. Multiplicative fluctuations generate a negative It\^o drift correction that keeps $W = 0$ locally stable past $\lambda_c$ up to a sharp delayed threshold: $\lambda_s = \lambda_c + \kappa V_{uu}/2$ in the 1D spike projection (within $0.0014$ of the full-space threshold $\lambda_s^{\mathrm{full}}$ at $B = 4$ and sub-grid for $B \ge 6$ on $12 \times 6$, while transverse angular diffusion shifts $\lambda_s^{\mathrm{full}}$ noticeably at $B \le 3$). Above threshold, the stationary spike amplitude $\alpha$ is described by a generalized-Gamma distribution with cubic stiffness renormalized upward by shared transverse kicks, until transverse scattering destabilizes $W = 0$ at strong noise or large $N_v$ (Sec.~\ref{sec:be-theory}).
\end{enumerate}

To measure learning without gauge ambiguities, we introduce the \emph{mode learnability} $\ell$, the fraction of the data's excess spike variance reproduced in a one-step Gibbs reconstruction, and complement it at $12 \times 6$ with exact equilibrium learnability $\ell_{\text{eq}}$ and Kullback--Leibler (KL) divergence $D_{\text{KL}}(\pdata \| p_\Theta)$ to distinguish single-mode recovery from full generative fidelity (which concerns the weights' stationary response to training noise, rather than a mixing-time crossover of the frozen model's Gibbs sampler). Tracking $N_v$ and $N_h$ shows that finite-size effects are governed by $N_h \kappa$ and $N_v \kappa$ (except for the BE threshold shift, which scales with $\kappa$ alone), so holding $\lambda_u$, $\psi = N_h/N_v$, $\rho_W$, and $\kappa N_v$ fixed \cite{SaadSolla1995PRL,SaadSolla1995PRE,BiehlSchwarze1995,BenArousGheissariJagannath2022} drives stationary profiles toward a size-independent limit in which $\lambda_s^{\mathrm{full}} - \lambda_c \propto 1/N_v$ vanishes while the AS/NE crossover width stays finite.

The paper is organized as follows. Section~\ref{sec:exact_cd1} formulates the CD--1 drift, covariance, and the AS, NE, and BE estimators (summarized in Table~\ref{tab:estimators}). Section~\ref{sec:benchmark} introduces the latent-spike data, $\ell$, $\ell_{\text{eq}}$, $D_{\text{KL}}$, and the deterministic benchmark $\ell_{\text{mean}}$. Section~\ref{sec:theory} derives the It\^o SDE, the $W = 0$ covariances, and the cubic drift. Sections~\ref{sec:additive} and~\ref{sec:multiplicative} analyze the additive (AS/NE) and multiplicative (BE) classes, respectively, and Section~\ref{sec:discussion} synthesizes our conclusions, limitations, and practical guidelines. Readers primarily interested in the main physical results can focus on Secs.~\ref{sec:estimators}, \ref{sec:landau}, \ref{sec:additive-phase}, \ref{sec:be-theory}, \ref{sec:be-phase}, and~\ref{sec:discussion}.

\section{The CD--1 Training of RBMs}\label{sec:exact_cd1}

In this section, we establish our notation for the Bernoulli--Bernoulli RBM and formulate the one-step contrastive divergence (CD--1) update, its deterministic mean drift, and its single-path covariance matrix under both sampled and mean-field hidden states.

\subsection{Bernoulli--Bernoulli RBMs}\label{sec:rbm}

A Bernoulli--Bernoulli RBM consists of a visible layer of $N_v$ binary units (also called nodes or neurons) $v_i \in \{-1, +1\}$ and a hidden layer of $N_h$ binary units $h_a \in \{-1, +1\}$, trained so that its marginal distribution over the visible layer approximates a target data distribution $\pdata$. The network parameters $\Theta = (\vect W, b, c)$ comprise the coupling matrix $W \in \mathbb{R}^{N_v \times N_h}$ (with columns $w_a \in \mathbb{R}^{N_v}$ stacked in $\vect W$), visible biases $b \in \mathbb{R}^{N_v}$, and hidden biases $c \in \mathbb{R}^{N_h}$, spanning a parameter space of dimension $D = N_v N_h + N_v + N_h$. The joint Boltzmann--Gibbs distribution is
\begin{equation}
 p_\Theta(v, h) = \frac{1}{\mathcal{Z}(\Theta)} \exp\qty(\sum_{i=1}^{N_v}\sum_{a=1}^{N_h} W_{ia} v_i h_a + \sum_{i=1}^{N_v} b_i v_i + \sum_{a=1}^{N_h} c_a h_a),
 \label{eq:joint}
\end{equation}
where $E_\Theta(v,h)=-v^{\mathsf T}Wh-b^{\mathsf T}v-c^{\mathsf T}h$ is the energy and $\mathcal{Z}(\Theta)=\sum_{v,h}\exp\qty(-E_\Theta(v,h))$ is the partition function. We work throughout in the Ising spin convention $v_i, h_a \in \{-1, +1\}$ with temperature set to unity. Up to a factor of $2$, these spins are binary $\{0,1\}$ variables shifted by $1/2$, which coincides with centered binary units \cite{MontavonMuller2012,MelchiorFischerWiskott2016} on the zero-mean data of Sec.~\ref{sec:data-model}. Centered and uncentered RBMs parameterize the same equilibrium model class, but follow different gradient updates \cite{MelchiorFischerWiskott2016}; for the both-expected estimator of Eq.~\eqref{eq:estimator-variants}, this parameterization difference changes the noise class qualitatively (Sec.~\ref{sec:landau}, Appendix~\ref{app:robustness}).

Because there are no intra-layer couplings, units within each layer are mutually independent when conditioned on the opposite layer. Conditioned on the opposing layer, each unit experiences a pre-activation local field
\begin{equation}
 z_a(v) = \sum_{i=1}^{N_v} W_{ia} v_i + c_a = w_a \cdot v + c_a, \qquad y_i(h) = \sum_{a=1}^{N_h} W_{ia} h_a + b_i = (Wh)_i + b_i,
 \label{eq:fields}
\end{equation}
and its single-unit conditional probabilities and conditional means $t_a(v)$ and $\tau_i(h)$ are
\begin{align}
 p_\Theta(h_a = \pm 1 \mid v) &= \frac{1 \pm \tanh z_a(v)}{2}, \qquad t_a(v) \equiv \E[h_a \mid v] = \tanh z_a(v), \label{eq:cond-h} \\
 p_\Theta(v_i = \pm 1 \mid h) &= \frac{1 \pm \tanh y_i(h)}{2}, \qquad \tau_i(h) \equiv \E[v_i \mid h] = \tanh y_i(h). \label{eq:cond-v}
\end{align}
Summing over the hidden configurations gives the marginal distribution of the visible layer:
\begin{equation}
 p_\Theta(v) = \sum_h p_\Theta(v, h) = \frac{1}{\mathcal{Z}(\Theta)} e^{b^{\mathsf T} v} \prod_{a=1}^{N_h} 2\cosh z_a(v).
 \label{eq:visible-marginal}
\end{equation}

We write $\pdata$ for the population data distribution and study online training with fresh independent draws from $\pdata$ at every step (the exact drift and covariance formulas of this section carry over to an empirical sample $\pemp$ by replacing $\pdata \to \pemp$, though finite-sample generalization effects are outside the scope of this work). Maximum-likelihood training maximizes the average log-likelihood $\mathcal{L}(\Theta) = \E_{v\sim\pdata}[\log p_\Theta(v)]$ via gradient ascent. Differentiating Eq.~\eqref{eq:visible-marginal} yields the log-likelihood gradient:
\begin{align}
 \partial_{W_{ia}}\mathcal{L} &= \E_{v\sim\pdata}[v_i t_a(v)] - \E_{v\sim p_\Theta}[v_i t_a(v)], \nonumber \\
 \partial_{b_i}\mathcal{L} &= \E_{v\sim\pdata}[v_i] - \E_{v\sim p_\Theta}[v_i], \label{eq:exact-gradient} \\
 \partial_{c_a}\mathcal{L} &= \E_{v\sim\pdata}[t_a(v)] - \E_{v\sim p_\Theta}[t_a(v)]. \nonumber
\end{align}
The first expectation in each line is evaluated under the data distribution $\pdata$ (the \emph{positive phase}), whereas the second is evaluated under the equilibrium model distribution $p_\Theta$ (the \emph{negative phase}). Evaluating the negative phase exactly requires an exponential sum over $2^{\min(N_v, N_h)}$ states or long Markov chain Monte Carlo runs whose accuracy depends on mixing times \cite{AckleyHintonSejnowski1985,SalakhutdinovMurray2008}. The CD--1 algorithm \cite{Hinton2002} bypasses this cost by replacing the equilibrium distribution $p_\Theta(v)$ in the negative phase with the one-step reconstruction distribution $\pone(v)$ obtained after a single Gibbs step initialized at the data \cite{Yuille2004,BengioDelalleau2009,SutskeverTieleman2010}. 

A single CD--1 path consists of four states generated by three conditional draws:
\begin{equation}
 v^0 \sim \pdata, \qquad h^0 \sim p_\Theta(\cdot \mid v^0), \qquad v^1 \sim p_\Theta(\cdot \mid h^0), \qquad h^1 \sim p_\Theta(\cdot \mid v^1),
 \label{eq:chain-law}
\end{equation}
with joint path probability distribution
\begin{equation}
 p_{\rm chain}(v^0, h^0, v^1, h^1) = \pdata(v^0)\, p_\Theta(h^0 \mid v^0)\, p_\Theta(v^1 \mid h^0)\, p_\Theta(h^1 \mid v^1).
 \label{eq:chain-density}
\end{equation}
We denote expectations with respect to $p_{\rm chain}$ by $\E_{\rm chain}[\cdot]$. Marginalizing Eq.~\eqref{eq:chain-density} over $v^0, h^0$, and $h^1$ gives the one-step reconstruction distribution of the visible layer:
\begin{equation}
 \pone(v^1) = \sum_{v^0}\sum_{h^0} \pdata(v^0)\, p_\Theta(h^0 \mid v^0)\, p_\Theta(v^1 \mid h^0).
 \label{eq:reconstruction}
\end{equation}
From each realized path, the raw single-path parameter increment $g = (\vect g^W, g^b, g^c) \in \mathbb{R}^D$ is constructed from the endpoint differences:
\begin{equation}
 g^W_{ia} = v_i^0 h_a^0 - v_i^1 h_a^1, \qquad g^b_i = v_i^0 - v_i^1, \qquad g^c_a = h_a^0 - h_a^1.
 \label{eq:increments}
\end{equation}
This update is a biased estimator of the log-likelihood gradient in Eq.~\eqref{eq:exact-gradient} \cite{CarreiraPerpinanHinton2005,FischerIgel2011}. Including an $L_2$ weight-decay penalty $\rho_W \ge 0$, the regularized single-path update is $f(\Theta) = g - (\rho_W \vect W, 0, 0)$, so that a single-path step with learning rate $\epsilon$ updates the weights by $\Delta W = \epsilon(g^W - \rho_W W)$.

\subsection{Drift and Noise of the CD--1 Update}

Taking the expectation of the raw increment $g$ under the path distribution \eqref{eq:chain-density} defines the unregularized CD--1 drift $G(\Theta) \equiv \E_{\rm chain}[g]$. Conditioning on the visible endpoints via Eq.~\eqref{eq:cond-h} gives
\begin{align}
 \E_{\rm chain}[v_i^0 h_a^0] &= \E_{v^0 \sim \pdata}\qty[v_i^0\, \E[h_a^0 \mid v^0]] = \E_{v \sim \pdata}\qty[v_i t_a(v)], \label{eq:drift-pos} \\
 \E_{\rm chain}[v_i^1 h_a^1] &= \E_{v^1 \sim \pone}\qty[v_i^1\, \E[h_a^1 \mid v^1]] = \E_{v \sim \pone}\qty[v_i t_a(v)]. \label{eq:drift-neg}
\end{align}
Subtracting Eq.~\eqref{eq:drift-neg} from Eq.~\eqref{eq:drift-pos} and including the $L_2$ regularization yields the deterministic CD--1 mean drift $F(\Theta) \equiv \E_{\rm chain}[f(\Theta)] = G(\Theta) - (\rho_W \vect W, 0, 0)$:
\begin{align}
 F^W_{ia}(\Theta) &= G^W_{ia}(\Theta) - \rho_W W_{ia} = \E_{v \sim \pdata}\qty[v_i t_a(v)] - \E_{v \sim \pone}\qty[v_i t_a(v)] - \rho_W W_{ia}, \nonumber \\
 F^b_i(\Theta) &= G^b_i(\Theta) = \E_{v \sim \pdata}[v_i] - \E_{v \sim \pone}[v_i], \label{eq:raw-drift} \\
 F^c_a(\Theta) &= G^c_a(\Theta) = \E_{v \sim \pdata}\qty[t_a(v)] - \E_{v \sim \pone}\qty[t_a(v)]. \nonumber 
\end{align}
At general weights, $F^W(\Theta)$ differs from the regularized maximum-likelihood gradient $F^W_{\mathrm{ML}}(\Theta) = \partial_W \mathcal{L} - \rho_W W$ of Eq.~\eqref{eq:exact-gradient}; near the unlearned point $W = 0$ (with $b = c = 0$), however, the two drifts agree through cubic order, with an $\mathcal{O}(\|W\|^5)$ difference (Appendix~\ref{app:cd1-ml}).

Since the weight-decay term $\rho_W W$ is deterministic for a given $\Theta$, the fluctuations of the regularized update $f$ and raw increment $g$ around their means coincide ($f_A - F_A = g_A - G_A$). They are characterized by the single-path covariance matrix
\begin{equation}
 \Gamma_{AA'}(\Theta) = \E_{\rm chain}\qty[\qty(g_A - G_A)\qty(g_{A'} - G_{A'})],
 \label{eq:gamma}
\end{equation}
where $A, A' \in \{1, \dots, D\}$ index the components of $\Theta$. The matrix $\Gamma(\Theta)$ is a symmetric, positive-semidefinite $3 \times 3$ block matrix coupling weights and biases. The mean and variance of CD updates have been analyzed for Gaussian Boltzmann machines \cite{WilliamsAgakov2002}, and Ref.~\cite{BerglundRaiko2014} measured and compared the gradient-estimate variance of CD, persistent CD, and exact sampling in binary RBMs, highlighting the variance impact of chain persistence.

Writing each increment component as a difference between its positive- and negative-phase terms, $g_A = g_A^{+} - g_A^{-}$, expands the second moment into four terms:
\begin{equation}
 \E_{\rm chain}[g_A g_{A'}] = \E_{\rm chain}\qty[g_A^{+} g_{A'}^{+}] + \E_{\rm chain}\qty[g_A^{-} g_{A'}^{-}] - \E_{\rm chain}\qty[g_A^{+} g_{A'}^{-}] - \E_{\rm chain}\qty[g_A^{-} g_{A'}^{+}].
 \label{eq:four-terms}
\end{equation}
The first two terms depend on a single endpoint of the Markov path, whereas the last two are \emph{cross-phase correlations} governed by the three-stage marginal distribution
\begin{equation}
 \Xi_\Theta(v^0, h^0, v^1) = \pdata(v^0)\, p_\Theta(h^0 \mid v^0)\, p_\Theta(v^1 \mid h^0),
 \label{eq:three-stage}
\end{equation}
obtained by marginalizing Eq.~\eqref{eq:chain-density} over $h^1$. Using the conditional second moment of the hidden units,
\begin{equation}
 H_{ad}(v) \equiv \E[h_a h_d \mid v] = t_a(v) t_d(v) + \delta_{ad}\qty[1 - t_a^2(v)],
 \label{eq:cond-moments}
\end{equation}
where $H_{aa}(v) = 1$ since $h_a^2 = 1$, and taking the conditional expectation over $h^1$ given $v^1$, the weight--weight covariance block takes the form
\begin{align}
 \Gamma^{WW}_{ia, jd} &= \E_{v \sim \pdata}\qty[v_i v_j H_{ad}(v)] + \E_{v \sim \pone}\qty[v_i v_j H_{ad}(v)] \nonumber \\
 &\quad - \E_{\Xi}\qty[v_i^0 h_a^0\, v_j^1 t_d(v^1)] - \E_{\Xi}\qty[v_j^0 h_d^0\, v_i^1 t_a(v^1)] - G^W_{ia} G^W_{jd}.
 \label{eq:cov-WW}
\end{align}
The remaining five covariance blocks ($\Gamma^{Wb},\Gamma^{Wc},\Gamma^{bb},\Gamma^{bc},\Gamma^{cc}$) are listed in Appendix~\ref{app:blocks}.

In minibatch training, each parameter step averages $B$ independent paths restarted from fresh data draws, $\widehat{G} = \frac{1}{B} \sum_{r=1}^B g^{(r)}$, yielding an unbiased estimate of $G(\Theta)$ whose covariance scales inversely with $B$:
\begin{equation}
 \E\qty[\widehat{G}\mid \Theta] = G(\Theta), \qquad \Cov\qty(\widehat{G} \mid \Theta) = \frac{\Gamma(\Theta)}{B}.
 \label{eq:batch-scaling}
\end{equation}
Applying the law of total covariance to a single path with $m(v^0) \equiv \E[g \mid v^0, \Theta]$ separates the two physical noise sources inside $\Gamma(\Theta)$:
\begin{equation}
 \Gamma(\Theta) = \Cov_{v^0 \sim \pdata}\!\big[m(v^0)\big] + \E_{v^0 \sim \pdata}\!\big[\Cov(g \mid v^0, \Theta)\big],
 \label{eq:noise-decomp}
\end{equation}
where the first term is variability across data draws $v^0$ and the second is Gibbs-path sampling noise at fixed input $v^0$; both are divided by $B$ in Eq.~\eqref{eq:batch-scaling}.

\subsection{Sampled versus Expected Hidden States}\label{sec:estimators}

While the path in Eq.~\eqref{eq:chain-law} uses sampled hidden states $h^0$ and $h^1$ to construct the increment \eqref{eq:increments}, in practice one often replaces the hidden states in the update formula with their conditional expectations $t(v) = \tanh z(v)$ \cite{Hinton2012,FischerIgel2014}; for the negative phase alone this is a Rao--Blackwellization of the update \cite{SwerskyChenMarlinDeFreitas2010}, whereas conditioning $h^0$ as well is not a conditional expectation of the sampled increment. By Eqs.~\eqref{eq:drift-pos}--\eqref{eq:drift-neg}, all three substitutions leave the expected CD--1 drift $F(\Theta)$ in Eq.~\eqref{eq:raw-drift} unchanged at fixed $\Theta$, while altering the sampling covariance $\Gamma(\Theta)$:
\begin{align}
  \text{All-sampled (AS):}&\quad g^W = v^0(h^0)^{\mathsf T} - v^1(h^1)^{\mathsf T}, & g^c &= h^0 - h^1, \nonumber \\
  \text{Negative-expected (NE):}&\quad g^W = v^0(h^0)^{\mathsf T} - v^1 t(v^1)^{\mathsf T}, & g^c &= h^0 - t(v^1), \label{eq:estimator-variants} \\
  \text{Both-expected (BE):}&\quad g^W = v^0 t(v^0)^{\mathsf T} - v^1 t(v^1)^{\mathsf T}, & g^c &= t(v^0) - t(v^1). \nonumber
\end{align}
Because $g^b = v^0 - v^1$ contains no hidden variables, it is identical across all three estimators. In all three cases, the path $v^0 \to h^0 \to v^1 \to h^1$ still samples the binary state $h^0$ to generate $v^1$; only the hidden statistics entering the outer products change. As we derive in Sec.~\ref{sec:landau} (with biases frozen at $b = c = 0$ on $\pm 1$ units), this leaves the single-path weight variance along the data spike at $W = 0$ equal to $\lambda_u + 1$ (AS), $\lambda_u$ (NE), and $0$ (BE)---splitting the three estimators into the two noise classes summarized in Table~\ref{tab:estimators}. (Conditioning $h^0$ while sampling $h^1$ goes against Ref.~\cite{Hinton2012} and retains finite negative-phase noise at $W = 0$, placing it in the additive class of Sec.~\ref{sec:additive}.)

\begin{table}[t]
\centering
\caption{Summary of the three CD--1 estimators of Eq.~\eqref{eq:estimator-variants} for centered ($\pm 1$) units at $b = c = 0$ on the latent-spike model (Secs.~\ref{sec:theory}--\ref{sec:multiplicative}). All three share the same expected drift at fixed weights and the deterministic threshold $\lambda_c = 1 + \rho_W$. For BE, $\lambda_s$ denotes the projected 1D threshold and $\lambda_s^{\mathrm{full}}$ the full-space threshold; finite-size scaling holds $\lambda_u$, $\psi = N_h/N_v$, $\rho_W$, and $\kappa N_v$ fixed.}
\label{tab:estimators}
\footnotesize
\setlength{\tabcolsep}{3.6pt}
\begin{tabular}{@{}llllp{3.4cm}p{3.9cm}@{}}
\toprule
Est. & Hidden stats & $\Gamma_0(0)$ & Noise class & Onset behavior & Finite-size scaling \\
\midrule
AS & $h^0,\, h^1$ & $\lambda_u + 1$ & Additive & Smooth crossover, width $\propto \kappa^{1/2}$ & Width $(N_h\kappa)^{1/2}$; transverse shift $\propto N_v\kappa$ \\
NE & $h^0,\, t(v^1)$ & $\lambda_u$ & Additive ($\Gamma_{\mathrm{NE}}\preceq\Gamma_{\mathrm{AS}}$) & Narrower crossover, width $\propto \kappa^{1/2}$ & Same, lower noise temp. \\
BE & $t(v^0),\, t(v^1)$ & $0$ & Multiplicative & Absorbing $W=0$; sharp $\lambda_s,\,\lambda_s^{\mathrm{full}}$ & $\lambda_s^{\mathrm{full}}-\lambda_c \sim 1/N_v$; $\Delta_3/\Lambda_3 \propto N_v\kappa$ \\
\bottomrule
\end{tabular}
\end{table}

The negative-expected update $g_{\rm NE}$ is the conditional expectation of $g_{\rm AS}$ given $(v^0, h^0, v^1)$:
\begin{equation}
 g_{\rm NE} = \E_{\rm chain}\qty[g_{\rm AS} \mid v^0, h^0, v^1].
 \label{eq:ne-cond-exp}
\end{equation}
By the law of total covariance, their covariance difference is positive semidefinite:
\begin{equation}
 \Gamma_{\rm AS} - \Gamma_{\rm NE} = \E_{\rm chain}\qty[\Cov\qty(g_{\rm AS} \mid v^0, h^0, v^1)] \succeq 0,
 \label{eq:psd-order}
\end{equation}
so $\Gamma_{\rm NE}\preceq\Gamma_{\rm AS}$: conditioning the final hidden state reduces or preserves the variance along every direction in parameter space simultaneously. The same argument underlies the variance reduction of a single statistic in Ref.~\cite[Proposition~1]{SwerskyChenMarlinDeFreitas2010}.

By contrast, additionally replacing $h^0$ with $t(v^0)$ in the positive phase does not guarantee a universal variance reduction. Writing the residual between NE and BE as
\begin{equation}
 R = g_{\rm NE} - g_{\rm BE} = \qty(\vect\qty[v^0\qty(h^0-t(v^0))^{\mathsf T}],\,0,\,h^0-t(v^0)),
 \label{eq:positive-residual}
\end{equation}
we have $\E_{\rm chain}[R] = 0$, and the covariance difference between AS and BE decomposes as
\begin{equation}
 \Gamma_{\rm AS}-\Gamma_{\rm BE}
 =\qty(\Gamma_{\rm AS}-\Gamma_{\rm NE})+\Cov(R)
 +\Cov(g_{\rm BE},R)+\Cov(R,g_{\rm BE}).
 \label{eq:be-covariance-difference}
\end{equation}
Because the cross-covariance terms $\Cov(g_{\rm BE}, R) + \Cov(R, g_{\rm BE})$ have no definite sign, conditioning both endpoints modifies the cross-phase correlations alongside the marginal variances, as anticipated in Ref.~\cite{Hinton2012}: the sampled positive statistic is correlated with the negative one through the binary state $h^0$ that generates the reconstruction. Note also that fixed-weight covariance orderings such as Eq.~\eqref{eq:psd-order} do not by themselves order stationary learnability or equilibrium KL divergence across trained machines, which depend on the nonlinear stationary weight law analyzed in Secs.~\ref{sec:additive}--\ref{sec:multiplicative}.

\section{A Benchmark with One Tunable Mode}\label{sec:benchmark}

To compare how the three estimators in Eq.~\eqref{eq:estimator-variants} learn data structure, we now introduce a tractable benchmark data distribution with a single tunable mode, define our operational measure of mode learnability, and derive the deterministic learnability.

\subsection{Latent-Spike Data}\label{sec:data-model}

We consider a synthetic binary data distribution $\pdata$ designed around three properties: (i) visible states are binary Ising spins $v_i \in \{-1, +1\}$; (ii) the covariance spectrum has a single dominant eigenvector (spike) of tunable strength; and (iii) the distribution is spin-flip symmetric, $\pdata(v) = \pdata(-v)$, so that the bias drifts in Eq.~\eqref{eq:raw-drift} vanish identically at $b = c = 0$, allowing us to hold $b = c = 0$ throughout and isolate the weight dynamics.

Each data sample is generated by drawing a latent sign $s \in \{-1, +1\}$ with equal probability $\Prob(s = +1) = \Prob(s = -1) = 1/2$, and drawing the visible units $v_1, \dots, v_{N_v}$ independently conditioned on $s$ with magnetization $m_0 \in [0, 1]$:
\begin{equation}
    \Prob(v_i \mid s) = \frac{1 + s\,m_0\,v_i}{2}, \qquad \E[v_i \mid s] = s\,m_0.
\end{equation}
The same ensemble was used in the statistical mechanics of unsupervised learning \cite{BiehlMietzner1993,Biehl1994}; it is the visible marginal of an RBM with a single hidden unit $s$ and uniform couplings $\artanh m_0$, which, up to sign flips of the visible units, is the teacher of Ref.~\cite{HuangToyoizumi2016}, a setting extended to teachers with several hidden units in Ref.~\cite{TheriaultToselloTantari2025}. Marginalizing over $s$ gives $\E[v_i] = 0$ and pairwise correlations $\E[v_i v_j] = \E_s[s^2 m_0^2] = m_0^2$ for $i \neq j$, while $\E[v_i^2] = 1$. The data covariance matrix $C^0 \equiv \E_{v \sim \pdata}[v v^{\mathsf T}]$ is therefore
\begin{equation}
    C^0 = (1 - m_0^2)I_{N_v} + m_0^2\,\mathbf{1}\mathbf{1}^{\mathsf T}.
    \label{eq:C0}
\end{equation}
For $m_0 > 0$, its unique leading eigenvector is the uniform spike mode $u \equiv \mathbf{1}/\sqrt{N_v}$ with eigenvalue (the \emph{mode strength})
\begin{equation}
  \lambda_u = 1 + (N_v - 1)m_0^2,
\end{equation}
while the $(N_v - 1)$-dimensional orthogonal complement (the transverse subspace) is isotropic with degenerate eigenvalue $\lambda_t = 1 - m_0^2$. The spectral gap $\Delta \lambda \equiv \lambda_u - \lambda_t = N_v m_0^2$ sets the signal-to-noise ratio, tunable via $m_0$ or $N_v$. For any visible configuration $v$, we denote its projection along the spike mode by
\begin{equation}
    X(v) \equiv u^{\mathsf T} v = \frac{1}{\sqrt{N_v}} \sum_{i=1}^{N_v} v_i, \qquad X^0 \equiv u^{\mathsf T} v^0, \qquad X^1 \equiv u^{\mathsf T} v^1.
    \label{eq:X-def}
\end{equation}

To track how the network aligns with $u$, we decompose the weight matrix $W$ (and each of its columns $w_a$) into its spike projection and transverse complement:
\begin{equation}
    W = u x^{\mathsf T} + W_\perp, \qquad w_a = x_a u + w_{\perp, a},
    \label{eq:W-decomp}
\end{equation}
where the spike amplitude $x_a \in \mathbb{R}$ and transverse weight vector $w_{\perp, a} \in \mathbb{R}^{N_v}$ of hidden unit $a$ are
\begin{equation}
    x_a \equiv u^{\mathsf T} w_a = \sum_{i=1}^{N_v} u_i W_{ia}, \qquad w_{\perp, a} \equiv (I_{N_v} - u u^{\mathsf T})w_a, \qquad u^{\mathsf T} w_{\perp, a} = 0.
\end{equation}
Because the energy $E(v, h) = -v^{\mathsf T} W h$ is invariant under flipping the sign of any hidden unit ($h_a \to -h_a, w_a \to -w_a$), we monitor two gauge-invariant quadratic observables: the total \emph{spike power} $P_u$ and the \emph{transverse power per mode} $P_t$:
\begin{equation}
\begin{split}
    P_u &\equiv \|x\|^2 = \sum_{a=1}^{N_h} x_a^2 = u^{\mathsf T} W W^{\mathsf T} u, \\
    P_t &\equiv \frac{\|W_\perp\|_F^2}{N_v - 1} = \frac{1}{N_v - 1}\sum_{a=1}^{N_h} \|w_{\perp, a}\|^2 = \frac{\Tr(W W^{\mathsf T}) - P_u}{N_v - 1}.
\end{split}
    \label{eq:Pu-Pt}
\end{equation}
Condensation onto the spike mode corresponds to $P_u \gg P_t$, whereas an unlearned or isotropic state has $P_u \approx P_t$.

\subsection{Mode Learnability and Equilibrium Generative Metrics}\label{sec:learnability}

To quantify mode recovery operationally, we introduce the \emph{mode learnability} $\ell$, defined from the one-step reconstruction covariance $C^{(1)} = \Cov_{v^1 \sim \pone}(v^1) = \E_{\rm chain}[v^1 (v^1)^{\mathsf T}]$ as
\begin{equation}
    \ell = \frac{u^{\mathsf T} C^{(1)} u - 1}{\lambda_u - 1},
    \label{eq:ell}
\end{equation}
which measures the normalized excess spike variance reproduced in the one-step reconstruction $v^1$ relative to the data excess variance $\lambda_u - 1$ (for instance, at $\lambda_u = 1.20$, a reconstruction variance $u^{\mathsf T} C^{(1)} u = 1.05$ corresponds to $\ell = 0.25$). As a ratio of excess variances, $\ell$ is undefined at isotropy ($\lambda_u = 1$) and can in principle be negative (when $u^{\mathsf T} C^{(1)} u < 1$, e.g.\ under fluctuating visible biases in Appendix~\ref{app:robustness}) or exceed unity (if the reconstruction overestimates spike variance).

Because the visible units $v^1_i$ are conditionally independent given $h^0$ with conditional mean $\tau_i(h^0) = \tanh(W h^0)_i$ (Eq.~\eqref{eq:cond-v} at $b = 0$), the conditional second moment of $v^1$ takes the same form as Eq.~\eqref{eq:cond-moments}:
\begin{equation}
    \E[v^1_i v^1_j \mid h^0] = \tau_i(h^0) \tau_j(h^0) + \delta_{ij}\qty[1 - \tau_i^2(h^0)].
    \label{eq:v1-cond-cov}
\end{equation}
Taking the expectation over $h^0$ and expanding $\tau_i(h^0) = (W h^0)_i + \mathcal{O}(W^3)$ with $\E[h^0 (h^0)^{\mathsf T}] = I_{N_h} + \mathcal{O}(W^2)$ gives the small-weight expansion of the reconstruction covariance matrix:
\begin{equation}
    C^{(1)}_{ij} = \delta_{ij} + (1 - \delta_{ij})\E_{h^0}\qty[\tau_i(h^0)\tau_j(h^0)] = \delta_{ij} + (1 - \delta_{ij})(W W^{\mathsf T})_{ij} + \mathcal{O}(W^4).
    \label{eq:C1-expansion}
\end{equation}
Projecting Eq.~\eqref{eq:v1-cond-cov} onto $u_i = 1/\sqrt{N_v}$ yields the variance-reduced estimator used in our simulations:
\begin{equation}
\begin{split}
    \E\qty[(X^1)^2 \,\big|\, h^0] &= 1 + \qty[u^{\mathsf T} \tau(h^0)]^2 - \frac{\|\tau(h^0)\|^2}{N_v}, \\
    u^{\mathsf T} C^{(1)} u - 1 &= \E_{h^0}\qty[\qty(u^{\mathsf T} \tau(h^0))^2 - \frac{\|\tau(h^0)\|^2}{N_v}],
\end{split}
    \label{eq:ell-estimator}
\end{equation}
which analytically integrates out the final visible draw $v^1$ while averaging over fresh draws of $(v^0, h^0)$ in our numerical simulations (see Appendix~\ref{app:protocol}).

Four properties make $\ell$ a natural order parameter for CD--1 learning:
\begin{enumerate}
    \item \textbf{Unlearned baseline ($W = 0$):} At the unlearned point $W = 0$ (with $b = c = 0$), the local fields \eqref{eq:fields} and conditional expectations \eqref{eq:cond-h}--\eqref{eq:cond-v} vanish identically ($t(v) = 0, \tau(h) = 0$). Consequently, $h^0, v^1$, and $h^1$ are mutually independent, unbiased spin configurations independent of $v^0$, both $\pone$ and $p_\Theta$ reduce to the uniform distribution with $C^{(1)}\big|_{W=0} = \Cov_{p_\Theta}(v)\big|_{W=0} = I_{N_v}$, and $\ell = 0$.
    \item \textbf{Gauge invariance:} $\ell$ is invariant under permutations and sign flips of the hidden units, requiring no symmetry-breaking gauge choice.
    \item \textbf{Cancellation of isotropic weight floors:} Because $(v^1_i)^2 = 1$, $\Tr C^{(1)} = N_v = \Tr C^0$, making $1$ the mean eigenvalue of both covariance matrices. Projecting Eq.~\eqref{eq:C1-expansion} onto $u$ and using Eq.~\eqref{eq:Pu-Pt} gives
    \begin{equation}
    \begin{split}
        u^{\mathsf T} C^{(1)} u - 1 &= u^{\mathsf T} W W^{\mathsf T} u - \frac{1}{N_v}\Tr(W W^{\mathsf T}) + \mathcal{O}(W^4) \\
        &= \left(1 - \frac{1}{N_v}\right)(P_u - P_t) + \mathcal{O}(W^4).
    \end{split}
        \label{eq:ell-small}
    \end{equation}
    Thus, to second order in $W$, an isotropic weight floor ($P_u = P_t$) contributes nothing to $\ell$, and $\ell > 0$ requires preferential weight condensation along the signal direction ($P_u > P_t$). At order $\mathcal{O}(W^4)$, however, one-step memory of the input $v^0$ can yield $\ell > 0$ even when $P_u = P_t$ and the equilibrium visible marginal is uniform.
    \item \textbf{Alignment with CD--1 dynamics:} $C^{(1)}$ is evaluated under the same one-step reconstruction law $\pone$ that drives the CD--1 negative phase \cite{NijkampHillZhuWu2019,DecelleFurtlehnerSeoane2021,AgoritsasCataniaDecelleSeoane2023}, distinct from equilibrium sampling, while coinciding with $\Cov_{p_\Theta}(v)$ to $\mathcal{O}(W^2)$ (Appendix~\ref{app:cd1-ml}).
\end{enumerate}

To verify directly that the one-step observable $\ell$ reflects genuine equilibrium generative learning rather than input memory, on our $12 \times 6$ benchmark ($2^{12} = 4096$ visible states) we also evaluate the \emph{equilibrium learnability} and \emph{Kullback--Leibler (KL) divergence},
\begin{equation}
    \ell_{\mathrm{eq}} = \frac{u^{\mathsf T}\Cov_{p_\Theta}(v)\,u - 1}{\lambda_u - 1}, \qquad
    D_{\mathrm{KL}}(\pdata \| p_\Theta) = \sum_{v} \pdata(v)\ln\frac{\pdata(v)}{p_\Theta(v)},
    \label{eq:ell-eq-kl}
\end{equation}
alongside the normalized KL reduction
\begin{equation}
    \eta_{\mathrm{KL}} \equiv 1 - \frac{D_{\mathrm{KL}}(\pdata \| p_\Theta)}{D_{\mathrm{KL}}(\pdata \| p_{\mathrm{unif}})},
    \label{eq:eta-kl}
\end{equation}
where $\eta_{\mathrm{KL}} = 0$ at the uniform baseline $W = 0$, $\eta_{\mathrm{KL}} > 0$ denotes lower KL divergence than uniform, and $\eta_{\mathrm{KL}} < 0$ denotes degradation relative to uniform (Sec.~\ref{sec:kl-check}). To $\mathcal{O}(W^2)$, the log-likelihood gain relative to the uniform model obeys
\begin{equation}
    \mathcal{L}(W) - \mathcal{L}(0) = \frac{1}{2}(\lambda_u - 1)(P_u - P_t) + \mathcal{O}(W^4),
    \label{eq:loglik-gain}
\end{equation}
while at $\mathcal{O}(W^4)$ transverse weight noise incurs a direct likelihood penalty. Unlike normalized singular-vector overlaps \cite{WatkinNadal1994,ReimannVandenBroeck1996,BiehlMietzner1993} or pointwise reconstruction error \cite{Hinton2012,BuchacaEtAl2013}, $\ell$ and Eqs.~\eqref{eq:ell-eq-kl}--\eqref{eq:eta-kl} track both amplitude and alignment.

\subsection{Deterministic Learnability}\label{sec:mean-learnability}

We first derive the learnability reached under the noiseless flow $\dot{W} = F^W(W)$ of Eq.~\eqref{eq:raw-drift}. Expanding $t_a(v) = \tanh(w_a \cdot v) = w_a \cdot v + \mathcal{O}(W^3)$ around $W = 0$ and using $C^{(1)}\big|_{W=0} = I_{N_v}$ (Property~1) linearizes the drift:
\begin{equation}
    F^W(W) = \left(C^0 - I_{N_v} - \rho_W I_{N_v}\right) W + \mathcal{O}(W^3),
\end{equation}
which coincides with the linearized log-likelihood gradient (Appendix~\ref{app:cd1-ml}). In the spike--transverse decomposition \eqref{eq:W-decomp}, the linearized flow decouples along the eigenspaces of $C^0$:
\begin{equation}
    \dot{x}_a = \delta\, x_a + \mathcal{O}(W^3), \qquad \dot{w}_{\perp, a} = \mu_t\, w_{\perp, a} + \mathcal{O}(W^3),
\end{equation}
with critical threshold and linear growth rates
\begin{equation}
    \lambda_c \equiv 1 + \rho_W, \qquad \delta \equiv \lambda_u - \lambda_c, \qquad \mu_t \equiv \lambda_t - \lambda_c = -m_0^2 - \rho_W.
    \label{eq:rates-def}
\end{equation}
Whenever $m_0^2 + \rho_W > 0$, transverse modes are strictly linearly damped ($\mu_t < 0$), whereas the spike mode becomes linearly unstable above $\lambda_u = \lambda_c$ ($\delta > 0$), recovering the spectral threshold of continuous-time maximum-likelihood learning \cite{DecelleFissoreFurtlehner2017,DecelleFissoreFurtlehner2018} at $\rho_W = 0$. Below, we use the relative distance to threshold $\delta / \lambda_c$ as our control parameter.

Above threshold ($\delta > 0$), we consider the equal-magnitude symmetric branch in which transverse weights vanish and all hidden units share the same spike amplitude $\alpha \ge 0$ up to signs $\sigma_a = \operatorname{sgn}(x_a) \in \{-1, +1\}$:
\begin{equation}
    W = \alpha\, u \sigma^{\mathsf T}, \qquad x_a = \sigma_a \alpha, \qquad w_{\perp, a} = 0.
\end{equation}
This branch is invariant under the noiseless CD--1 flow; on the $12 \times 6$ benchmark, numerical differentiation of the exact enumerated CD--1 drift confirms that all $N_v N_h = 72$ Jacobian eigenvalues are strictly real and negative along the positive branch at $\lambda_u = 1.25, 1.40, 1.70$, and generic off-branch initializations drive $P_t \to 0$ while column magnitudes relax toward $\alpha_\star$ (Appendix~\ref{app:protocol}). On this symmetric branch, the local fields in Eq.~\eqref{eq:fields} depend only on $X(v) = u^{\mathsf T} v$ and the signed hidden magnetization $S^0 \equiv \sigma^{\mathsf T} h^0 = \sum_{a=1}^{N_h} \sigma_a h^0_a$:
\begin{equation}
    z_a(v) = \sigma_a \alpha X(v), \qquad y_i(h^0) = \alpha S^0 u_i = \frac{\alpha S^0}{\sqrt{N_v}}.
\end{equation}
Thus $\tau(h^0) = \sqrt{N_v}\tanh(\alpha S^0 / \sqrt{N_v})\,u$, and Eq.~\eqref{eq:ell-estimator} gives the deterministic learnability at the stationary amplitude $\alpha_\star$:
\begin{equation}
    \ell_{\text{mean}} = \frac{N_v - 1}{\lambda_u - 1}\,\E_{S^0}\!\left[\tanh^2\!\left(\frac{\alpha_\star S^0}{\sqrt{N_v}}\right)\right].
    \label{eq:ell-mean}
\end{equation}
Projecting $\dot{W} = F^W(W)$ onto $u$ and using $\tanh(\sigma_a \alpha X) = \sigma_a \tanh(\alpha X)$ shows that every column amplitude obeys $\dot{\alpha} = \phi(\alpha)$, with amplitude drift
\begin{equation}
    \phi(\alpha) = \E_{v^0 \sim \pdata}\!\left[X^0 \tanh(\alpha X^0)\right] - \E_{v^1 \sim \pone}\!\left[X^1 \tanh(\alpha X^1)\right] - \rho_W \alpha,
    \label{eq:branch-drift}
\end{equation}
whose positive root $\phi(\alpha_\star) = 0$ fixes $\alpha_\star$; both $\phi(\alpha)$ and the expectation over $S^0$ in Eq.~\eqref{eq:ell-mean} reduce to exact finite binomial sums (Appendix~\ref{app:moments}). Near threshold ($\delta \to 0^+$), expanding $\tanh(\alpha X) = \alpha X - \frac{1}{3}\alpha^3 X^3 + \mathcal{O}(\alpha^5)$ in Eq.~\eqref{eq:branch-drift} yields
\begin{equation}
\begin{split}
    \phi(\alpha) = {}& \alpha\left(\E_{v^0 \sim \pdata}\!\left[(X^0)^2\right] - \E_{v^1 \sim \pone}\!\left[(X^1)^2\right] - \rho_W\right) \\
    & - \frac{\alpha^3}{3}\left(\E_{v^0 \sim \pdata}\!\left[(X^0)^4\right] - \E_{v^1 \sim \pone}\!\left[(X^1)^4\right]\right) + \mathcal{O}(\alpha^5).
\end{split}
\end{equation}
In the positive phase, $\E[(X^0)^2] = \lambda_u$, and summing over spin-index coincidences in $\E[(u^{\mathsf T} v^0)^4]$ (Appendix~\ref{app:moments}) gives the fourth moment
\begin{equation}
\begin{split}
    \mu_4 \equiv \E_{v^0 \sim \pdata}\!\left[(X^0)^4\right] = \frac{1}{N_v}\Big[&3N_v - 2 + (N_v - 1)(6N_v - 8)m_0^2 \\
    &+ (N_v - 1)(N_v - 2)(N_v - 3)m_0^4\Big].
\end{split}
    \label{eq:mu4}
\end{equation}
In the negative phase of the symmetric configuration, expanding $\tanh(\alpha S^0 / \sqrt{N_v}) = \alpha S^0 / \sqrt{N_v} + \mathcal{O}(\alpha^3)$ in Eq.~\eqref{eq:ell-estimator} requires $\E[(S^0)^2]$ at zeroth order ($\alpha = 0$), where the hidden units $h^0_a$ are mutually independent and unbiased ($\E[h^0_a h^0_b]\big|_{\alpha=0} = \delta_{ab}$), so that
\begin{equation}
    \E\!\left[(S^0)^2\right] = \sum_{a,b=1}^{N_h} \sigma_a \sigma_b \E[h^0_a h^0_b] = N_h + \mathcal{O}(\alpha^2).
    \label{eq:S0-second-moment}
\end{equation}
This gives $\E[(X^1)^2] = 1 + (1 - N_v^{-1})\alpha^2 \E[(S^0)^2] + \mathcal{O}(\alpha^4) = 1 + N_h(1 - N_v^{-1})\alpha^2 + \mathcal{O}(\alpha^4)$, in agreement with Eq.~\eqref{eq:ell-small} for $P_u = N_h \alpha^2$ and $P_t = 0$. Similarly, because the fourth-moment term carries a prefactor $\alpha^3$, $\E[(X^1)^4]$ is only needed at $\alpha = 0$, where the reconstructed visible units $v^1_i$ are mutually independent and unbiased, yielding $\E[(X^1)^4]\big|_{\alpha=0} = 3 - 2/N_v$. Combining these contributions gives the cubic Landau expansion
\begin{equation}
    \phi(\alpha) = \delta \alpha - \Lambda_3 \alpha^3 + \mathcal{O}(\alpha^5), \qquad \Lambda_3 = \frac{\mu_4}{3} - 1 + \frac{2}{3N_v} + N_h\left(1 - \frac{1}{N_v}\right).
    \label{eq:landau-branch}
\end{equation}
For $\delta > 0$, expanding Eq.~\eqref{eq:ell-mean} to order $\alpha_\star^2$ using Eq.~\eqref{eq:S0-second-moment} and substituting the stable fixed point $\alpha_\star^2 = \delta / \Lambda_3 + \mathcal{O}(\delta^2)$ produces a linear onset of learnability above $\lambda_c$:
\begin{equation}
    \ell_{\text{mean}} = \frac{N_v - 1}{\lambda_u - 1}\,\frac{\alpha_\star^2}{N_v}\E\!\left[(S^0)^2\right]\Big|_{\alpha_\star=0} + \mathcal{O}(\delta^2) = \frac{N_h(1 - N_v^{-1})}{\Lambda_3}\,\frac{\delta}{\lambda_u - 1} + \mathcal{O}(\delta^2).
\end{equation}

\section{Stochastic Weight Dynamics Near the Unlearned State}\label{sec:theory}

Although the three estimators in Eq.~\eqref{eq:estimator-variants} share the same expected drift $F^W(\Theta)$ at fixed weights, their single-path covariances $\Gamma(\Theta)$ differ qualitatively at $W = 0$. Below, we formulate the continuous-time It\^o SDE and evaluate $\Gamma^{WW}(0)$ (Sec.~\ref{sec:landau}), then derive the cubic restoring drift that stabilizes fluctuations near $\lambda_c$ (Sec.~\ref{sec:cubic}).

\subsection{Noise at the Unlearned State}\label{sec:landau}

Under minibatch updates of size $B$ (Eq.~\eqref{eq:batch-scaling}) and learning rate $\epsilon$, the weights evolve at step $k$ ($t = \epsilon k$, $\Delta t = \epsilon$) as $W(k + 1) = W(k) + \epsilon\big[F^W(W(k)) + \xi_k\big]$, where $\xi_k = \widehat{G}^W - G^W(W(k))$ has zero mean and conditional covariance $\Gamma^{WW}(W(k))/B$. Because the single-step increment covariance is $\epsilon^2 \Gamma^{WW}(W)/B = (\epsilon/B)\Gamma^{WW}(W)\,\Delta t$, matching the first two conditional jump moments yields the leading weak-noise It\^o SDE \cite{HeskesKappen1991,Heskes1994,LiTaiE2017,LiMalladiArora2021}
\begin{equation}
    \mathrm{d}W = F^W(W)\,\mathrm{d}t + \sqrt{\kappa}\,L(W)\,\mathrm{d}\mathcal{B}_t, \qquad L(W) L(W)^{\mathsf T} = \Gamma^{WW}(W), \qquad \kappa \equiv \frac{\epsilon}{B},
    \label{eq:ito-W}
\end{equation}
where $\mathcal{B}_t$ is a standard Wiener process and $\kappa = \epsilon / B$ is the effective noise strength. The It\^o (non-anticipating) interpretation is fixed by the discrete algorithm itself, because $\xi_k$ is evaluated at $W(k)$ before the update. For a scalar multiplicative step $x_{k+1} = x_k[1 + \epsilon(\delta + \xi_k)]$ with $\E[\xi_k \mid x_k] = 0$ and $\Var(\xi_k \mid x_k) = V_{uu}/B$, expanding the per-unit-time logarithmic growth rate for small projected jumps gives
\begin{equation}
    \frac{1}{\epsilon}\E\!\left[\ln\left|\frac{x_{k+1}}{x_k}\right|\,\bigg|\,x_k\right] = \frac{1}{\epsilon}\E\big[\ln|1 + \epsilon(\delta + \xi_k)|\big] = \delta - \frac{\epsilon}{2}\!\left(\delta^2 + \frac{V_{uu}}{B}\right) + \mathcal{O}\!\left(\epsilon^2 \E|\delta + \xi_k|^3\right).
    \label{eq:discrete-ito}
\end{equation}
Near the threshold crossing $\delta = \mathcal{O}(\kappa)$, the deterministic $-\epsilon\delta^2/2$ term is subleading, leaving the negative It\^o shift $-\kappa V_{uu}/2$ of Sec.~\ref{sec:be-theory} as an intrinsic consequence of the pre-point discrete update (exact discrete binomial-convolution thresholds agree with the continuous-time diffusion threshold to within $2.64 \times 10^{-4}$ even at $B = 1$, and finite-step scaling in $\kappa$ is tested in Appendix~\ref{app:protocol}).

At the unlearned point $W = 0$ (with $b = c = 0$), every hidden unit is an unbiased coin independent of the data and a single Gibbs step already draws an independent uniform reconstruction $v^1$ (Property~1 of Sec.~\ref{sec:learnability}). Consequently, for the same hidden-endpoint conventions, longer data-restarted CD--$k$ chains ($k \ge 1$) and independently sampled equilibrium negatives yield the exact same $W = 0$ additive floors below and the same leading projected BE variance in Sec.~\ref{sec:be-theory} (whereas summing the negative phase analytically removes the reconstruction-noise contribution). Since $t(v) = 0$ at $W = 0$, the three single-path increments of Eq.~\eqref{eq:estimator-variants} reduce to $v^0(h^0)^{\mathsf T} - v^1(h^1)^{\mathsf T}$ (AS), $v^0(h^0)^{\mathsf T}$ (NE), and $0$ (BE), whose weight--weight covariances follow (for AS, by evaluating Eq.~\eqref{eq:cov-WW} at $W = 0$):
\begin{equation}
    \Gamma^{WW}_{{\rm AS},\,ia,jd}\Big|_{W=0} = \delta_{ad}\qty(C^0_{ij} + \delta_{ij}), \qquad
    \Gamma^{WW}_{{\rm NE},\,ia,jd}\Big|_{W=0} = \delta_{ad}\,C^0_{ij}, \qquad
    \Gamma^{WW}_{\rm BE}\Big|_{W=0} = 0.
    \label{eq:Gamma-zero}
\end{equation}
In the decomposition~\eqref{eq:noise-decomp}, the first term vanishes at $W = 0$ ($m(v^0) = 0$), so both nonzero floors arise purely from Gibbs-path sampling noise shaped by the data covariance $C^0$. Both covariances are diagonal in the hidden index and share the eigenvectors of $C^0$, so that every column $a$ receives uncorrelated increments along $u$ and along each transverse direction $e_\perp \perp u$ (which become independent Gaussian increments in the diffusion approximation~\eqref{eq:ito-W}), with unlearned noise variances
\begin{equation}
\begin{split}
    \Gamma_0 &\equiv \Var\qty(u^{\mathsf T} g^W_{\cdot a})\Big|_{W=0} = \lambda_u + 1 \;\;\text{(AS)}, \qquad \lambda_u \;\;\text{(NE)}, \qquad 0 \;\;\text{(BE)}, \\
    \Gamma_t &\equiv \Var\qty(e_\perp^{\mathsf T} g^W_{\cdot a})\Big|_{W=0} = \lambda_t + 1 \;\;\text{(AS)}, \qquad \lambda_t \;\;\text{(NE)}, \qquad 0 \;\;\text{(BE)}.
\end{split}
    \label{eq:Gamma0-Gammat}
\end{equation}
In the AS entries, the unit term is the variance contributed by the sampled negative-phase pair $(v^1, h^1)$, whereas $\lambda_u$ (or $\lambda_t$) is the variance of the sampled positive-phase product $v^0 h^0_a$ along the corresponding eigenvector of $C^0$; conditioning the final hidden state removes the variance from sampling $h^1$, producing the ordering $\Gamma_{\rm NE} \preceq \Gamma_{\rm AS}$ of Eq.~\eqref{eq:psd-order}. Under AS and NE, the sampled hidden states inject additive noise even at the unlearned point. Under BE, however, both the drift and the noise of every column vanish at $W = 0$, so that the unlearned state is invariant and the leading fluctuations are multiplicative in the weights. This cancellation relies on the centered units of Sec.~\ref{sec:rbm}: for uncentered $\{0,1\}$ units, the hidden conditional mean at zero weights and biases is $1/2$ instead of $0$, so that the BE weight increment at the unlearned point is proportional to the visible difference $v^0 - v^1$ for every hidden unit and keeps a finite variance; the unlearned state is then not invariant, and the analysis of Sec.~\ref{sec:multiplicative} does not apply.

Below threshold ($\delta < 0$), linearizing $F^W(W)$ around $W = 0$ and evaluating the diffusion at $\Gamma^{WW}(0)$ decouples Eq.~\eqref{eq:ito-W} into independent Ornstein--Uhlenbeck processes:
\begin{equation}
    \mathrm{d}x_a = -|\delta|\,x_a\,\mathrm{d}t + \sqrt{\kappa \Gamma_0}\,\mathrm{d}\mathcal{B}_{u,a}, \qquad
    \mathrm{d}w_{\perp, a} = -|\mu_t|\,w_{\perp, a}\,\mathrm{d}t + \sqrt{\kappa \Gamma_t}\,\mathrm{d}\mathcal{B}_{\perp, a},
\end{equation}
with stationary variances and linear power floors
\begin{equation}
    \langle x_a^2 \rangle_{\text{lin}} = \frac{\kappa \Gamma_0}{2|\delta|} + \mathcal{O}(\epsilon), \qquad
    P_u^{\text{lin}} = N_h \frac{\kappa \Gamma_0}{2|\delta|}, \qquad
    P_t^{\text{lin}} = N_h \frac{\kappa \Gamma_t}{2|\mu_t|}.
    \label{eq:linear-floor}
\end{equation}
While $|\mu_t| = m_0^2 + \rho_W > 0$ keeps $P_t^{\text{lin}}$ finite across the transition, under additive noise ($\Gamma_0 > 0$) the linear restoring rate $|\delta|$ vanishes at $\lambda_u = \lambda_c$, causing $P_u^{\text{lin}}$ to diverge (critical slowing down).

\subsection{The Cubic Restoring Drift}\label{sec:cubic}

Near $\lambda_c$, the growing fluctuations of $x_a$ are stabilized by the third-order terms of $F^W(W)$. Expanding Eq.~\eqref{eq:raw-drift} to $\mathcal{O}(W^3)$ in the fixed-dimension small-local-field regime ($\|W^{\mathsf T}v\|_\infty, \|Wh\|_\infty \ll 1$) using Eq.~\eqref{eq:C1-expansion} (derived in Appendix~\ref{app:couplings}) yields the third-order weight drift
\begin{equation}
    F^{W,(3)}_{ia} = -\frac{1}{3}\E_{v \sim \pdata}\!\left[v_i (w_a \cdot v)^3\right] + \frac{1}{3} W_{ia}^3 - \sum_{b \neq a}\left[(w_a \cdot w_b) W_{ib} - W_{ib}^2 W_{ia}\right].
    \label{eq:F-cubic-tensor}
\end{equation}
Projecting Eq.~\eqref{eq:F-cubic-tensor} onto $u$ and averaging over an orthonormal basis of the transverse subspace---which assumes transversely isotropic fluctuations and drops terms odd in $w_{\perp,a}$ (Appendix~\ref{app:couplings})---yields the projected cubic spike drift
\begin{equation}
\begin{split}
    F_{u, a}(W) \equiv u^{\mathsf T} F^W_{\cdot a}(W) = {}& \delta x_a - g_s x_a^3 - g_c x_a \sum_{b \neq a} x_b^2 \\
    & + x_a\left[\chi_1 \|w_{\perp, a}\|^2 + \chi_2 \sum_{b \neq a} \|w_{\perp, b}\|^2\right] \\
    & - \left(1 - \frac{2}{N_v}\right)\sum_{b \neq a} x_b \big(w_{\perp, a}^{\mathsf T} w_{\perp, b}\big) + \mathcal{O}(W^5),
\end{split}
    \label{eq:Fu-cubic}
\end{equation}
up to omitted odd-transverse and fifth-order terms, with the couplings
\begin{equation}
\begin{gathered}
    g_s = \frac{\mu_4}{3} - \frac{1}{3N_v}, \qquad
    g_c = 1 - \frac{1}{N_v}, \\
    \chi_1 = \frac{1}{N_v} - \E_{v \sim \pdata}\!\left[X(v)^2 (e_\perp \cdot v)^2\right], \qquad
    \chi_2 = \frac{1}{N_v},
\end{gathered}
    \label{eq:cubic-couplings}
\end{equation}
where $\mu_4$ is given by Eq.~\eqref{eq:mu4} and the mixed fourth moment for any unit vector $e_\perp \perp u$ is (Appendix~\ref{app:moments})
\begin{equation}
    \E_{v \sim \pdata}\!\left[X(v)^2 (e_\perp \cdot v)^2\right] =\lambda_u \lambda_t - 4 m_0^2(1 - m_0^2) + \frac{-2 + 8m_0^2 - 6m_0^4}{N_v}.
    \label{eq:x2y2}
\end{equation}
Under the independent-column Gaussian closure used for AS and NE in Sec.~\ref{sec:additive-learnability}, the cross-column expectation $\langle x_b (w_{\perp,a}^{\mathsf T} w_{\perp,b}) \rangle$ in the last sum of Eq.~\eqref{eq:Fu-cubic} vanishes for $b \neq a$ (note that vanishing unconditional $\langle w_{\perp,a}^{\mathsf T} w_{\perp,b} \rangle = 0$ alone is not sufficient without factoring out $x_b$); under BE, however, all columns share the same random update matrix, so this cross-column inner product dominates the cubic stiffness renormalization in Sec.~\ref{sec:be-learnability}. In the symmetric configuration ($x_a = \pm\alpha, w_{\perp, a} = 0$), the self- and cross-column couplings sum to $g_s + (N_h - 1)g_c = \Lambda_3$ of Eq.~\eqref{eq:landau-branch}.

\section{Additive-Noise: All-Sampled and Negative-Expected Estimators}\label{sec:additive}

Under AS and NE, the unlearned noise variance $\Gamma_0 > 0$ in Eq.~\eqref{eq:Gamma0-Gammat} is finite and additive. Below, we derive the cubic regularization of the noise floor at $\lambda_c$ (Sec.~\ref{sec:additive-theory}), incorporate the transverse noise floor to obtain the crossover band center and analytical learnability truncation (Sec.~\ref{sec:additive-learnability}), test these predictions against stationary phase diagrams, cuts, and equilibrium generative metrics (Sec.~\ref{sec:additive-phase}), and establish the finite-size scaling laws (Sec.~\ref{sec:additive-sizes}).

\subsection{Static Regularization at Threshold}\label{sec:additive-theory}

We begin in the spike subspace by setting $w_{\perp, a} = 0$ and freezing the single-path covariance at its unlearned value $\Gamma^{WW}(0)$ (transverse feedback is restored in Sec.~\ref{sec:additive-learnability}, and the constant-noise approximation is tested in Appendix~\ref{app:constnoise}). Projecting the It\^o SDE~\eqref{eq:ito-W} onto the spike mode $u$ then yields $N_h$ coupled Langevin equations for the column spike amplitudes $x = (x_1, \dots, x_{N_h})^{\mathsf T}$:
\begin{equation}
    \mathrm{d}x_a = F_{u,a}(x, 0)\,\mathrm{d}t + \sqrt{2 T_u}\,\mathrm{d}\mathcal{B}_{u,a}, \qquad
    F_{u,a}(x, 0) = \delta x_a - g_s x_a^3 - g_c x_a \sum_{b \neq a} x_b^2, \qquad
    T_u \equiv \frac{\kappa \Gamma_0}{2},
    \label{eq:langevin-x}
\end{equation}
where $T_u$ acts as an effective noise temperature of this reduced constant-diffusion model. Because Eq.~\eqref{eq:langevin-x} is a gradient flow in a confining quartic potential $U(x)$ (Appendix~\ref{app:constnoise}), its stationary density $p(x) \propto \exp[-U(x)/T_u]$ is smooth across $\lambda_c$: for $g_s > g_c$, the joint density develops $2^{N_h}$ sign-related equal-magnitude maxima for every $\delta > 0$ while all moments vary smoothly across $\delta = 0$, replacing the sharp deterministic pitchfork bifurcation with a smooth crossover \cite{CrauelFlandoli1998,CallawayDoanLambRasmussen2017}.

Near and below threshold, the stationary distribution of $x$ remains unimodal and centered at the origin. To obtain an analytical expression for the stationary spike variance $\sigma_x^2 \equiv \langle x_a^2 \rangle$, we apply a self-consistent Gaussian (Hartree) closure \cite{DesaiZwanzig1978,ChaikinLubensky1995} to Eq.~\eqref{eq:langevin-x}. Approximating the stationary law by an isotropic zero-mean Gaussian $\prod_{a=1}^{N_h} \cN(0, \sigma_x^2)$, Wick's theorem (or Stein's lemma) replaces the cubic restoring terms by their best linear approximation in $x_a$:
\begin{equation}
    x_a^3 \longrightarrow 3\langle x_a^2 \rangle x_a = 3\sigma_x^2 x_a, \qquad
    x_a \sum_{b \neq a} x_b^2 \longrightarrow x_a \sum_{b \neq a} \langle x_b^2 \rangle = (N_h - 1)\sigma_x^2 x_a.
    \label{eq:wick-contraction}
\end{equation}
The factor of $3$ arises from the three Gaussian pairings in $\langle x_a^4 \rangle = 3\sigma_x^4$, whereas independent columns satisfy $\langle x_a^2 x_b^2 \rangle = \sigma_x^4$. Substituting Eq.~\eqref{eq:wick-contraction} into Eq.~\eqref{eq:langevin-x} linearizes the drift into $F_{u,a}(x, 0) \simeq (\delta - \Lambda_{\text{H}}\sigma_x^2)x_a$, reducing the dynamics to an effective Ornstein--Uhlenbeck process:
\begin{equation}
    \mathrm{d}x_a \simeq \delta_{\text{eff}}\,x_a\,\mathrm{d}t + \sqrt{2 T_u}\,\mathrm{d}\mathcal{B}_{u,a}, \qquad
    \delta_{\text{eff}} \equiv \delta - \Lambda_{\text{H}}\sigma_x^2, \qquad
    \Lambda_{\text{H}} \equiv 3g_s + (N_h - 1)g_c,
    \label{eq:effective-ou}
\end{equation}
where $|\delta_{\text{eff}}| = T_u / \sigma_x^2 > 0$ is a static inverse-variance scale (the linear restoring rate of the Gaussian closure, distinct from a directly measured dynamical relaxation time) and $\Lambda_{\text{H}}$ is the Hartree stiffness. Within the reduced quartic spike model~\eqref{eq:langevin-x}, Eq.~\eqref{eq:langevin-x} has the form of an $O(N_h)$ $\phi^4$ Langevin system with cubic anisotropy suppressed as $1/N_h$ \cite{DesaiZwanzig1978}, so the Hartree closure becomes exact in the joint limit $N_h \to \infty$ at fixed $N_h T_u / \Lambda_{\mathrm{H}}$ (while in the full RBM dynamics, accuracy additionally requires controlling omitted transverse and higher-order terms, quantified at finite $N_h$ in Appendix~\ref{app:constnoise}).

Matching Eq.~\eqref{eq:effective-ou} to its stationary variance $\sigma_x^2 = \langle x_a^2 \rangle = -T_u / \delta_{\text{eff}}$ yields the self-consistency quadratic
\begin{equation}
    \delta_{\text{eff}}^2 - \delta\,\delta_{\text{eff}} - \Lambda_{\text{H}} T_u = 0,
    \label{eq:hartree}
\end{equation}
whose unique physical (negative) root---since the positive root gives $\sigma_x^2 < 0$---is
\begin{equation}
    \delta_{\text{eff}} = \frac{1}{2}\left(\delta - \sqrt{\delta^2 + 4 \Lambda_{\text{H}} T_u}\right) < 0, \qquad
    \sigma_x^2 = -\frac{T_u}{\delta_{\text{eff}}}.
    \label{eq:hartree-root}
\end{equation}
Deep below threshold ($-\delta \gg \sqrt{\Lambda_{\text{H}} T_u}$), Eq.~\eqref{eq:hartree-root} recovers the linear floor $\sigma_x^2 \simeq T_u/|\delta|$ of Eq.~\eqref{eq:linear-floor}; well above threshold ($\delta \gg \sqrt{\Lambda_{\text{H}} T_u}$), it gives $\sigma_x^2 \simeq \delta/\Lambda_{\text{H}}$. The crossover between these regimes occurs when the two terms under the square root are comparable; by convention, we define the crossover half-width---analogous to a Ginzburg fluctuation window in Landau theory---as $\sqrt{\Lambda_{\text{H}} T_u}$. Right at the deterministic threshold $\lambda_u = \lambda_c$ ($\delta = 0$), Eq.~\eqref{eq:hartree-root} predicts a finite static inverse-variance scale and spike power:
\begin{equation}
    \delta_{\text{eff}}\Big|_{\lambda_u = \lambda_c} = -\sqrt{\Lambda_{\text{H}} T_u} = -\sqrt{\frac{\Lambda_{\text{H}} \kappa \Gamma_0}{2}}, \qquad
    P_u\Big|_{\lambda_u = \lambda_c} = N_h \sqrt{\frac{\kappa \Gamma_0}{2\Lambda_{\text{H}}}}.
    \label{eq:rate-threshold}
\end{equation}

\begin{figure}[t]
\centering
\includegraphics[width=0.95\textwidth]{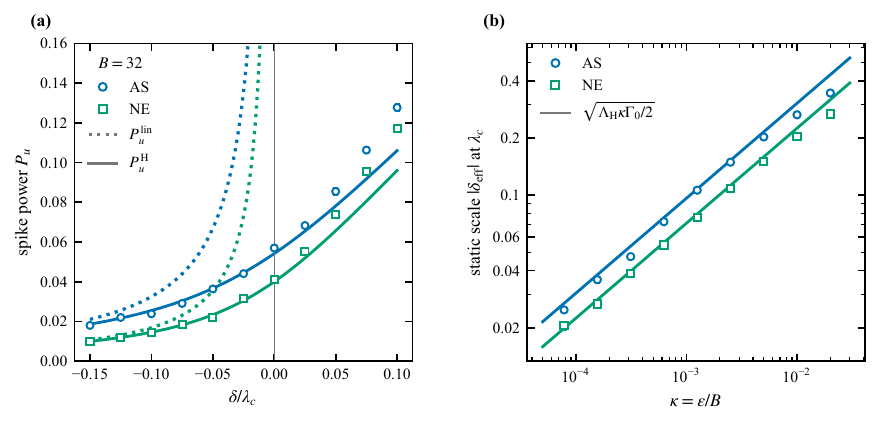}
\caption{Regularization of the linear noise floor at threshold under additive noise ($12 \times 6$ machine, $\epsilon = 0.02$, $\rho_W = 0.20$, $16$ machines per point; initialization and protocol in Appendix~\ref{app:protocol}). (a)~Stationary spike power $P_u$ [Eq.~\eqref{eq:Pu-Pt}] against $\delta/\lambda_c$ [Eq.~\eqref{eq:rates-def}] at $B = 32$ ($\kappa = \epsilon/B = 6.25 \times 10^{-4}$ [Eq.~\eqref{eq:ito-W}]): AS and NE simulations (symbols, error bars: standard errors), linear Ornstein--Uhlenbeck floor $P_u^{\mathrm{lin}}$ of Eq.~\eqref{eq:linear-floor} (dotted), and the undressed Hartree prediction $P_u^{\mathrm{H}} = -N_h T_u / \delta_{\text{eff}}$ of Eq.~\eqref{eq:hartree-root} (solid); the thin vertical line marks $\lambda_c$ [Eq.~\eqref{eq:rates-def}]. (b)~Static inverse-variance scale at $\lambda_u = \lambda_c$, $|\delta_{\text{eff}}| = N_h \kappa \Gamma_0 / (2P_u)$ [Eqs.~\eqref{eq:Gamma0-Gammat} and~\eqref{eq:hartree-root}], against $\kappa$, compared with Eq.~\eqref{eq:rate-threshold} (solid lines, with Hartree stiffness $\Lambda_{\text{H}}$ from Eq.~\eqref{eq:effective-ou}). No parameters are fitted.}
\label{fig:floor}
\end{figure}

Figure~\ref{fig:floor} tests these predictions across the transition. In Fig.~\ref{fig:floor}(a), cubic restoring forces cap the diverging linear floor as $\lambda_u \to \lambda_c$, rounding the bifurcation into a smooth crossover tracked closely by the undressed Hartree curve up to $\lambda_c$. Conditioning the negative phase lowers $\Gamma_0$ from $\lambda_u + 1$ (AS) to $\lambda_u$ (NE), reducing both $P_u$ and the crossover width at fixed $\kappa$.

Figure~\ref{fig:floor}(b) isolates the static inverse-variance scale $|\delta_{\text{eff}}| = N_h \kappa \Gamma_0 / (2P_u)$ inferred directly from stationary $P_u$ at $\lambda_u = \lambda_c$. Over nearly two decades of weak-to-moderate noise ($\kappa \le 5 \times 10^{-3}$), the simulations follow the $\kappa^{1/2}$ scaling of Eq.~\eqref{eq:rate-threshold} (fitted exponents are given in Appendix~\ref{app:protocol}). Within the reduced quartic spike model~\eqref{eq:langevin-x} at $\delta = 0$, rescaling $x = T_u^{1/4} y$ yields $P_u \propto \kappa^{1/2}$ (and hence $|\delta_{\text{eff}}| \propto \kappa^{1/2}$) exactly without any closure, whereas the Hartree closure supplies the prefactor $\Lambda_{\text{H}}$ and the crossover-width convention (with the exact quartic integral giving $P_u$ about $6.6\%$ larger than the Hartree prediction at $N_h = 6$, Appendix~\ref{app:constnoise}). At strong noise ($\kappa \ge 10^{-2}$, $B \le 2$), the measured points bend below the cubic line due to beyond-cubic saturation of the spike drift and nonlinear transverse feedback (Appendix~\ref{app:constnoise}).

\subsection{Analytical Learnability Approximation}\label{sec:additive-learnability}

In Sec.~\ref{sec:additive-theory}, we set $w_{\perp, a} = 0$ in the cubic spike drift $F_{u,a}(W)$ of Eq.~\eqref{eq:Fu-cubic}. In the full $N_v \times N_h$ weight space, however, additive noise continuously excites all $N_v - 1$ transverse directions alongside the spike mode, and the mixed terms $x_a\big[\chi_1 \|w_{\perp, a}\|^2 + \chi_2 \sum_{b \neq a} \|w_{\perp, b}\|^2\big]$ in Eq.~\eqref{eq:Fu-cubic} feed these transverse fluctuations back into the spike drift.

To include this feedback within the Gaussian (Hartree) closure, we model the components of $W$ as independent zero-mean Gaussian variables with variance $\sigma_x^2$ along $u$ and $\sigma_\perp^2$ along each transverse direction. This closure factorizes spike--transverse mixed moments and sets the cross-column average $\langle x_b (w_{\perp,a}^{\mathsf T} w_{\perp,b}) \rangle = 0$ for $b \neq a$ in Eq.~\eqref{eq:Fu-cubic}. Because the transverse modes remain linearly damped across the transition ($\mu_t = -m_0^2 - \rho_W < 0$), their linear variance is $\kappa \Gamma_t / (2|\mu_t|)$ [Eq.~\eqref{eq:linear-floor}]. Projecting the cubic drift~\eqref{eq:F-cubic-tensor} onto a transverse unit vector $e_\perp$ and applying the Gaussian contractions of Eq.~\eqref{eq:wick-contraction} (Appendix~\ref{app:couplings}) dresses the transverse growth rate to
\begin{equation}
    \tilde{\mu}_t = \mu_t - (N_v \lambda_t - 1)\sigma_\perp^2 + K\big(\sigma_x^2 - \sigma_\perp^2\big), \qquad K \equiv \chi_1 + (N_h - 1)\chi_2.
    \label{eq:mu-dressed}
\end{equation}
The term in $K$ vanishes at isotropy ($\lambda_u \to 1$) and shifts $\sigma_\perp^2$ only weakly across the crossover band. Discarding it, the stationary balance $\sigma_\perp^2 = T_t / |\tilde{\mu}_t|$ with $T_t \equiv \kappa \Gamma_t / 2$ yields
\begin{equation}
    \sigma_\perp^2 = \frac{\sqrt{\mu_t^2 + 4(N_v \lambda_t - 1)T_t} - |\mu_t|}{2(N_v \lambda_t - 1)},
    \label{eq:s2-hartree}
\end{equation}
which reduces to the linear floor $\kappa \Gamma_t / (2|\mu_t|)$ at weak noise and grows as $[T_t / (N_v \lambda_t - 1)]^{1/2}$ at strong noise. The expected squared transverse norm per column and the transverse power per mode follow immediately:
\begin{equation}
    \big\langle \|w_{\perp, a}\|^2 \big\rangle = (N_v - 1)\sigma_\perp^2, \qquad
    P_t^{\text{H}} = \frac{1}{N_v - 1}\sum_{a=1}^{N_h} \big\langle \|w_{\perp, a}\|^2 \big\rangle = N_h \sigma_\perp^2.
    \label{eq:transverse-column-norm}
\end{equation}

Applying Wick's theorem to the mixed spike--transverse terms in Eq.~\eqref{eq:Fu-cubic} replaces the squared transverse norms by their expectation~\eqref{eq:transverse-column-norm},
\begin{equation}
    x_a\left[\chi_1 \|w_{\perp, a}\|^2 + \chi_2 \sum_{b \neq a} \|w_{\perp, b}\|^2\right] \longrightarrow \Delta\delta(\lambda_u, \kappa)\,x_a,
    \label{eq:wick-transverse}
\end{equation}
producing a noise-induced shift of the linear spike growth rate,
\begin{equation}
    \Delta\delta(\lambda_u, \kappa) \equiv K\big\langle \|w_{\perp, a}\|^2 \big\rangle = K(N_v - 1)\sigma_\perp^2.
    \label{eq:delta-shift}
\end{equation}
Substituting both contractions~\eqref{eq:wick-contraction} and~\eqref{eq:wick-transverse} into Eq.~\eqref{eq:Fu-cubic} linearizes the spike drift into
\begin{equation}
    F_{u,a}(W) \simeq \big[\underbrace{\delta + \Delta\delta(\lambda_u, \kappa)}_{\equiv\,\tilde{\delta}} - \Lambda_{\text{H}}\sigma_x^2\big] x_a = \tilde{\delta}_{\text{eff}}\,x_a, \qquad
    \tilde{\delta}_{\text{eff}} \equiv \tilde{\delta} - \Lambda_{\text{H}}\sigma_x^2.
    \label{eq:dressed-drift}
\end{equation}
Thus, the transverse noise floor shifts the bare linear growth rate $\delta = \lambda_u - \lambda_c$ to the dressed rate $\tilde{\delta} \equiv \delta + \Delta\delta(\lambda_u, \kappa)$. Near isotropy, $K \approx (N_h + 2)/N_v - 1$, so $K < 0$ whenever $N_h < N_v - 2$; in this compressive regime, $\Delta\delta < 0$ acts as additional damping on the spike mode. The mode strength at which $\tilde{\delta}$ vanishes obeys the implicit condition $\lambda_T = \lambda_c - \Delta\delta(\lambda_T, \kappa)$; evaluating its leading perturbative approximation with couplings and variances at $\lambda_c$ defines the theoretical \emph{crossover band center},
\begin{equation}
    \lambda_T(\kappa) \simeq \lambda_c - \Delta\delta(\lambda_c, \kappa) = \lambda_c - \big[K(N_v - 1)\sigma_\perp^2\big]_{\lambda_u = \lambda_c}.
    \label{eq:lambda-T}
\end{equation}
At critical scaling ($x \sim \kappa^{1/4}$, $w_\perp \sim \kappa^{1/2}$), both the transverse feedback $x\|w_\perp\|^2$ and omitted higher-order contributions---such as spike quintic terms $x^5$, $\mathcal{O}(x^2)$ state-dependent diffusion, and the variation of couplings across the $\mathcal{O}(\kappa^{1/2})$ crossover---enter the spike balance at the same relative $\mathcal{O}(\kappa^{1/2})$ order ($\mathcal{O}(\kappa^{5/4})$ in the drift). Equation~\eqref{eq:lambda-T} therefore isolates the transverse contribution within the cubic/Hartree closure rather than giving a complete asymptotic prediction for the $\mathcal{O}(\kappa)$ shift of a fitted crossover center. Because this cubic truncation requires small transverse local fields $\E[(w_{\perp,a}\cdot v)^2] \simeq (N_v - 1)\sigma_\perp^2 \ll 1$, a useful small-field proxy is the linear transverse local-field variance $N_v \kappa \Gamma_t / (2|\mu_t|)$. At $\lambda_c$ on our $12 \times 6$ benchmark ($\rho_W = 0.20$), this proxy evaluates to $54.5\,\kappa$ (AS) and $27.0\,\kappa$ (NE); we therefore adopt the conservative weak-field criterion $\kappa \le 10^{-3}$, where the transverse local-field variance stays below $0.055$ (AS) and $0.027$ (NE).

Replacing $\delta$ by $\tilde{\delta} \simeq \lambda_u - \lambda_T(\kappa)$ in Eq.~\eqref{eq:hartree-root} yields the dressed static scale and stationary spike power,
\begin{equation}
    \tilde{\delta}_{\text{eff}} = \frac{1}{2}\left(\tilde{\delta} - \sqrt{\tilde{\delta}^2 + 4 \Lambda_{\text{H}} T_u}\right) < 0, \qquad
    P_u^{\text{H}} = N_h \sigma_x^2 = -N_h \frac{T_u}{\tilde{\delta}_{\text{eff}}},
    \label{eq:Pu-hartree-dressed}
\end{equation}
which places the theoretical crossover band between the \emph{band edges} $\lambda_T(\kappa) \pm \sqrt{\Lambda_{\text{H}} T_u}$ for $\kappa \le 10^{-3}$.

Finally, inserting $P_u^{\text{H}}$ and $P_t^{\text{H}}$ into the quadratic observation expansion~\eqref{eq:ell-small} gives the cubic/Hartree truncation for the stationary learnability:
\begin{equation}
    \ell_{\text{trunc}}(\lambda_u, \kappa) = \frac{1 - N_v^{-1}}{\lambda_u - 1}\left(P_u^{\text{H}} - P_t^{\text{H}}\right) = \frac{N_h(1 - N_v^{-1})}{\lambda_u - 1}\left(-\frac{\kappa \Gamma_0}{2\tilde{\delta}_{\text{eff}}} - \sigma_\perp^2\right).
    \label{eq:ell-as-ne-theory}
\end{equation}
Both powers must be dressed consistently because dividing by $\lambda_u - 1$ requires $P_u - P_t$ to vanish at isotropy: as $\lambda_u \to 1$, Eqs.~\eqref{eq:mu4}, \eqref{eq:cubic-couplings}, and~\eqref{eq:x2y2} give $\Lambda_{\text{H}} - K(N_v - 1) = N_v \lambda_t - 1$, so spike and transverse modes share the same Hartree self-energy and noise temperature ($\Gamma_0 = \Gamma_t$), keeping $\ell_{\text{trunc}}$ finite. Equation~\eqref{eq:ell-as-ne-theory} applies below threshold and inside the weak-noise crossover ($\tilde{\delta} \lesssim \sqrt{\Lambda_{\text{H}} T_u}$, $\kappa \le 10^{-3}$). Well above threshold ($\tilde{\delta} \gg \sqrt{\Lambda_{\text{H}} T_u}$), the weights concentrate near $x_a = \pm \alpha_\star$ rather than the origin, and the $\mathcal{O}(W^4)$ pairwise hidden-unit correlations omitted from Eq.~\eqref{eq:ell-small} lift $\ell$ toward $\ell_{\text{mean}}$ of Eq.~\eqref{eq:ell-mean}.

\paragraph{The weak-signal limit ($\lambda_u \to 1^+$).}
As $\lambda_u \to 1^+$ ($m_0^2 \to 0$), $\lambda_t \to 1^-$ and $C^0 \to I_{N_v}$. For fixed $\rho_W > 0$, both spike and transverse modes remain gapped below threshold ($|\delta|, |\mu_t| \to \rho_W$), while their spectral separation vanishes:
\begin{equation}
    \delta - \mu_t = \Gamma_0 - \Gamma_t = \lambda_u - \lambda_t = \frac{N_v}{N_v - 1}(\lambda_u - 1) \longrightarrow 0.
\end{equation}
In the linear Ornstein--Uhlenbeck regime~\eqref{eq:linear-floor}, subtracting $P_t^{\text{lin}}$ from $P_u^{\text{lin}}$ gives
\begin{equation}
    P_u^{\text{lin}} - P_t^{\text{lin}} = \frac{N_h \kappa}{2}\left(\frac{\Gamma_0}{|\delta|} - \frac{\Gamma_t}{|\mu_t|}\right) = \frac{N_h \kappa}{2}\,\frac{\Gamma_t + |\mu_t|}{|\delta|\,|\mu_t|}\,(\lambda_u - \lambda_t).
    \label{eq:Pu-Pt-susceptibility}
\end{equation}
Two mechanisms reinforce one another here: the $\Gamma_t$ term reflects the softer restoring spring along $u$ ($|\delta| < |\mu_t|$), while the $|\mu_t|$ term reflects the larger update kicks along $u$ ($\Gamma_0 > \Gamma_t$); at small weight decay ($\rho_W \ll \Gamma_t$), the softer spring dominates. Because the unnormalized excess variance $u^{\mathsf T} C^{(1)} u - 1 \propto P_u - P_t$ vanishes linearly with $\lambda_u - 1$, dividing by $\lambda_u - 1$ in Eq.~\eqref{eq:ell} yields a finite $0/0$ one-sided, weak-noise \emph{susceptibility limit} (requiring $\rho_W > 0$):
\begin{equation}
    \lim_{\lambda_u \to 1^+} \ell_{\text{lin}} = \frac{N_h \kappa}{2\rho_W^2}\big(\rho_W + \Gamma_0\big|_{\lambda_u=1}\big) =
    \begin{cases}
        \dfrac{N_h \kappa (2 + \rho_W)}{2\rho_W^2} & \text{(AS)}, \\[8pt]
        \dfrac{N_h \kappa (1 + \rho_W)}{2\rho_W^2} & \text{(NE)}.
    \end{cases}
    \label{eq:ell-plateau}
\end{equation}
As a bare linear susceptibility scaling as $N_h \kappa / \rho_W^2$, Eq.~\eqref{eq:ell-plateau} can exceed unity at strong noise or large hidden width; within the small-field cubic regime of Eq.~\eqref{eq:ell-as-ne-theory}, cubic restoring forces regularize $\ell_{\mathrm{trunc}}$ downward (keeping it below $1$ across the weak-to-moderate noise parameters studied here, even though the general definition~\eqref{eq:ell} does not forbid values above $1$). The sub-threshold tail of $\ell$ therefore reflects fluctuation-induced linear susceptibility along $u$ rather than mode condensation; whether this weak alignment improves or degrades the full generative model $p_\Theta$ is tested directly in Sec.~\ref{sec:kl-check}.

\subsection{Phase Diagrams and Stationary Learnability Profiles}\label{sec:additive-phase}

To test the theory across mode strengths and noise levels, we map the stationary learnability $\ell$ of the $12 \times 6$ machine ($\epsilon = 0.02, \rho_W = 0.20, \lambda_c = 1.20$) across $73$ mode strengths $\lambda_u \in [1.02, 1.74]$ and $16$ minibatch sizes $B = 1, \dots, 256$. Each grid point averages over $16$ independent machines and over the final $10^4$ steps of a $3 \times 10^4$-step run ($t = 600$); simulation, stationarity, and smoothing details are given in Appendix~\ref{app:protocol}.

\begin{figure}[t]
\centering
\includegraphics[width=0.94\textwidth]{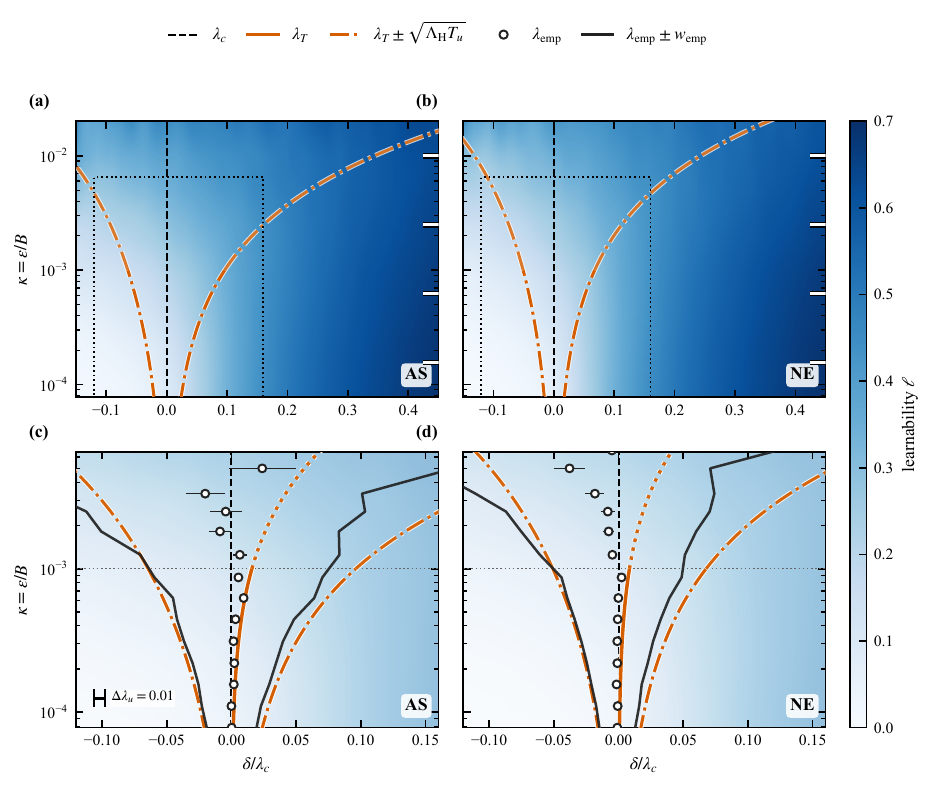}
\caption{Stationary learnability $\ell$ [Eq.~\eqref{eq:ell}] of the spike mode across the $(\delta/\lambda_c, \kappa)$ plane [Eqs.~\eqref{eq:rates-def} and~\eqref{eq:ito-W}] under additive noise ($12 \times 6$ machine, $\epsilon = 0.02$, $\rho_W = 0.20$, $16$ machines per point on a $73 \times 16$ grid, lightly smoothed as in Appendix~\ref{app:protocol}). (a,b)~Full phase diagrams for AS and NE; short white ticks on the right border mark the four horizontal cuts of Fig.~\ref{fig:curves-additive}, and the dotted rectangle marks the zoomed region of panels~(c,d). Overlaid curves show the deterministic threshold $\lambda_c$ [Eq.~\eqref{eq:rates-def}, black dashed] and theoretical crossover scale edges $\lambda_T(\kappa) \pm \sqrt{\Lambda_{\text{H}} T_u}$ [Eqs.~\eqref{eq:langevin-x}, \eqref{eq:effective-ou}, \eqref{eq:lambda-T}, and~\eqref{eq:Pu-hartree-dressed}, orange dash-dotted]. (c,d)~Zoomed view near $\delta = 0$ comparing $\lambda_c$, $\lambda_T(\kappa)$ [Eq.~\eqref{eq:lambda-T}, orange solid inside its weak-field window $\kappa \le 10^{-3}$ marked by the horizontal dotted line and orange dotted above], and $\lambda_T \pm \sqrt{\Lambda_{\text{H}} T_u}$ against the empirical crossover center $\lambda_{\text{emp}}$ (open circles with nominal fit standard error; rows with $\mathrm{s.e.} \ge 0.035$ omitted, Appendix~\ref{app:protocol}) and half-width edges $\lambda_{\text{emp}} \pm w_{\text{emp}}$ (black solid) from three-parameter weighted fits to unsmoothed $P_u(\lambda_u)$ [Eq.~\eqref{eq:Pu-Pt}] over $\lambda_u \in [1.02, 1.38]$ ($\delta/\lambda_c \in [-0.15, 0.15]$); the scale bar in (c) marks the raw signal grid spacing $\Delta\lambda_u = 0.01$.}
\label{fig:heatmaps-additive}
\end{figure}

Throughout the phase diagrams, we distinguish three scales: the deterministic threshold $\lambda_c$, the crossover center $\lambda_T(\kappa)$ (with empirical counterpart $\lambda_{\text{emp}}$), and the crossover half-width $\sqrt{\Lambda_{\text{H}} T_u}$ (marking theoretical crossover scales rather than confidence bounds). Figures~\ref{fig:heatmaps-additive}(a,b) show the simulated AS and NE phase diagrams. At weak noise ($\kappa \lesssim 10^{-4}$), the boundary between white ($\ell \approx 0$) and blue ($\ell > 0$) is nearly vertical at $\delta = 0$, recovering $\ell_{\text{mean}}$ \cite{BachtisBiroliDecelleSeoane2024}. As $\kappa$ grows, the transition fans out as $\kappa^{1/2}$ into the sub-threshold region, filling the upper-left corner with the susceptibility tail of Eq.~\eqref{eq:ell-plateau}. Comparing panels~(a) and~(b) illustrates the covariance ordering $\Gamma_{\text{NE}} \preceq \Gamma_{\text{AS}}$: conditioning $h^1$ reduces the crossover half-width by the factor $\sqrt{\lambda_u/(\lambda_u + 1)}$ and suppresses the sub-threshold shading.

Figures~\ref{fig:heatmaps-additive}(c,d) zoom into the narrow region around $\delta = 0$ to compare $\lambda_T(\kappa)$ and $\lambda_T \pm \sqrt{\Lambda_{\text{H}} T_u}$ directly against the empirical crossover center $\lambda_{\text{emp}}(\kappa)$ and half-width $w_{\text{emp}}(\kappa)$ obtained from weighted three-parameter Hartree fits to unsmoothed $P_u(\lambda_u)$ (full fit form, free slope, reduced $\chi^2$, window sensitivity, and excluded high-uncertainty rows in Appendix~\ref{app:protocol}). The empirical half-width $w_{\text{emp}}$ is tightly resolved and nearly insensitive to the fitting interval across $[1.02, 1.38]$, $[1.08, 1.32]$, and $[1.12, 1.28]$, cleanly tracking the $\kappa^{1/2}$ fan (narrower than $\sqrt{\Lambda_{\text{H}} T_u}$ by the finite-$N_h$ stiffness factor $\sqrt{\Lambda_3/\Lambda_{\mathrm{H}}} \approx 0.834$). By contrast, the smaller center displacement $\lambda_{\text{emp}} - \lambda_c$ is much less sharply constrained: within $\kappa \le 10^{-3}$, AS exhibits a small rightward displacement consistent in scale with $\lambda_T(\kappa)$, whereas for NE the predicted shift $\lambda_T - \lambda_c \le 0.007$ lies below the raw grid spacing $\Delta\lambda_u = 0.01$ and the fitted displacement even changes sign depending on whether points outside the local Hartree core are included in the window (Appendix~\ref{app:protocol}). Likewise, above $\kappa \sim 10^{-3}$, growing fit uncertainties and omitted rows ($B \le 3$ for AS, $B \le 2$ for NE) preclude a sharp determination of a strong-noise center turnover from these fits alone, though the constant-noise controls of Appendix~\ref{app:constnoise} confirm the breakdown of cubic transverse dressing there.

\begin{figure}[t]
\centering
\includegraphics[width=\textwidth]{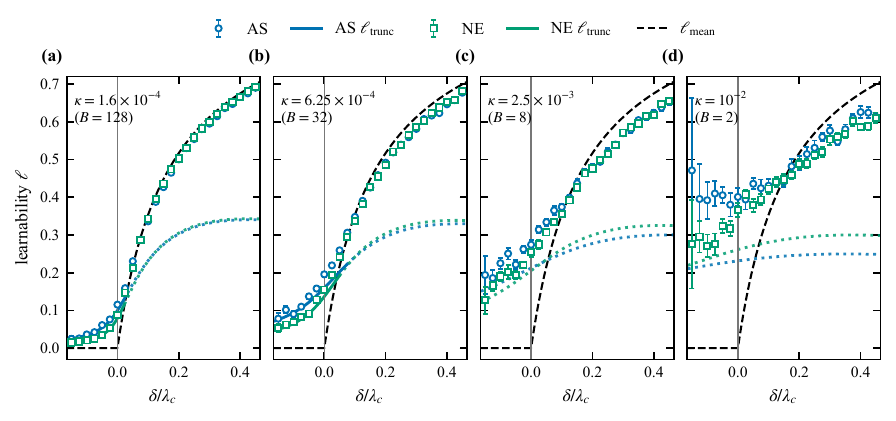}
\caption{Stationary learnability $\ell$ [Eq.~\eqref{eq:ell}] against $\delta/\lambda_c$ [Eq.~\eqref{eq:rates-def}] under AS and NE along the four horizontal cuts marked on Fig.~\ref{fig:heatmaps-additive}: simulations (symbols: mean over $16$ machines, error bars: standard errors), the cubic/Hartree truncation $\ell_{\text{trunc}}$ of Eq.~\eqref{eq:ell-as-ne-theory} (solid within its weak-field domain $\kappa \le 10^{-3}$ and $\lambda_u \le \lambda_T + \sqrt{\Lambda_{\text{H}} T_u}$ [Eqs.~\eqref{eq:lambda-T} and~\eqref{eq:Pu-hartree-dressed}] in panels~(a,b); dotted outside that domain in panels~(a,b) and throughout panels~(c,d) where $\kappa \ge 2.5 \times 10^{-3}$), and $\ell_{\text{mean}}$ of Eq.~\eqref{eq:ell-mean} (black dashed). Thin vertical grey line: deterministic threshold $\lambda_c$ [Eq.~\eqref{eq:rates-def}]. In panel~(d) ($\kappa = 10^{-2}$), the dotted $\ell_{\text{trunc}}$ curves lie far outside the perturbative cubic regime and falsely predict $\ell_{\text{trunc}}^{\text{NE}} > \ell_{\text{trunc}}^{\text{AS}}$, reversing the true ordering ($\ell^{\text{AS}} > \ell^{\text{NE}}$) observed in the simulations. Parameters: $12 \times 6$, $\epsilon = 0.02$, $\rho_W = 0.20$.}
\label{fig:curves-additive}
\end{figure}

Figure~\ref{fig:curves-additive} shows four horizontal cuts of Fig.~\ref{fig:heatmaps-additive}, separating the regimes where each benchmark applies. Below threshold in the weak-field regime [Figs.~\ref{fig:curves-additive}(a,b), $\kappa \le 10^{-3}$], the cubic/Hartree truncation $\ell_{\text{trunc}}$ (solid) tracks the positive sub-threshold tail ($\ell > \ell_{\text{mean}} = 0$), with NE consistently below AS; even at moderate noise [Fig.~\ref{fig:curves-additive}(c), $\kappa = 2.5 \times 10^{-3}$, plotted dotted outside the conservative $\kappa \le 10^{-3}$ window], the extrapolation still follows the sub-threshold data closely. Above the crossover ($\delta \gg \sqrt{\Lambda_{\text{H}} T_u}$), $\ell_{\text{trunc}}$ leaves its perturbative domain (dotted) and the data instead follow $\ell_{\text{mean}}$ (dashed), sagging below it at stronger noise due to state-dependent fluctuations in the learned phase (Appendix~\ref{app:constnoise}). At strong noise [Fig.~\ref{fig:curves-additive}(d), $\kappa = 10^{-2}$], the large error bars near $\lambda_u \to 1^+$ reflect the vanishing $(\lambda_u - 1)$ denominator in Eq.~\eqref{eq:ell}. Here, non-perturbative transverse local fields cause $\ell_{\text{trunc}}$ to underpredict the tail and falsely place the dotted NE theory curve above the AS theory curve, whereas the simulated NE learnability remains below AS throughout.

\subsubsection{Equilibrium Learnability and KL Divergence}\label{sec:kl-check}

\begin{figure}[t]
\centering
\includegraphics[width=\textwidth]{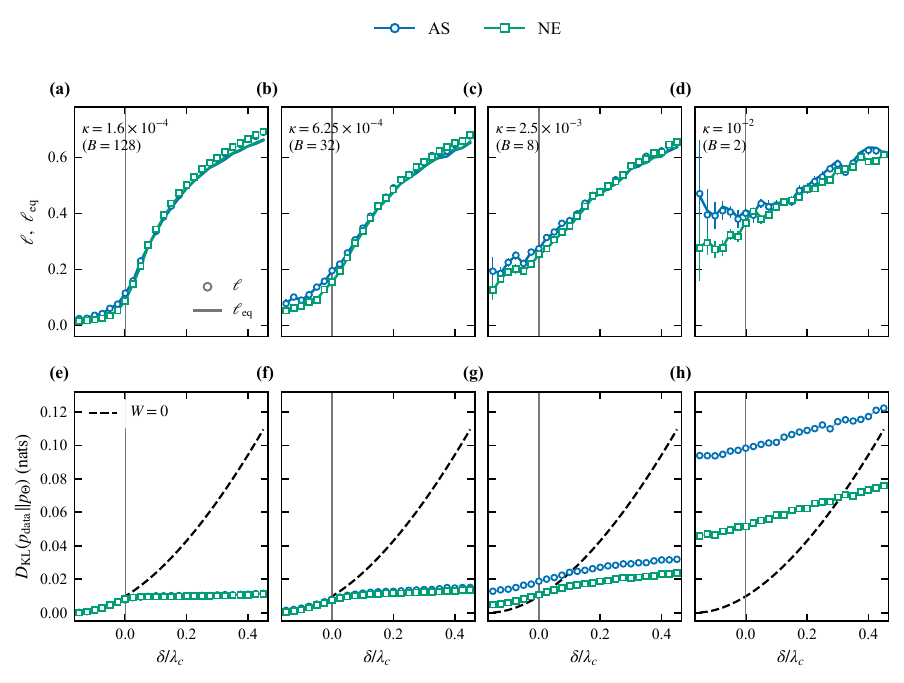}
\caption{Equilibrium comparison for AS and NE along the four horizontal cuts of Fig.~\ref{fig:curves-additive} ($12 \times 6$, $\epsilon = 0.02$, $\rho_W = 0.20$, $16$ machines per point; error bars: standard errors). (a--d)~One-step learnability $\ell$ [Eq.~\eqref{eq:ell}, open symbols] compared with equilibrium learnability $\ell_{\mathrm{eq}}$ [Eq.~\eqref{eq:ell-eq-kl}, solid lines of the same color] against $\delta/\lambda_c$ [Eq.~\eqref{eq:rates-def}]. (e--h)~Equilibrium KL divergence $D_{\mathrm{KL}}(\pdata \| p_\Theta)$ [Eq.~\eqref{eq:ell-eq-kl}] for AS and NE (symbols) compared with the unlearned uniform baseline $D_{\mathrm{KL}}(\pdata \| p_{\mathrm{unif}})$ at $W = 0$ (black dashed).}
\label{fig:kl-comparison}
\end{figure}

\begin{figure}[t]
\centering
\includegraphics[width=0.92\textwidth]{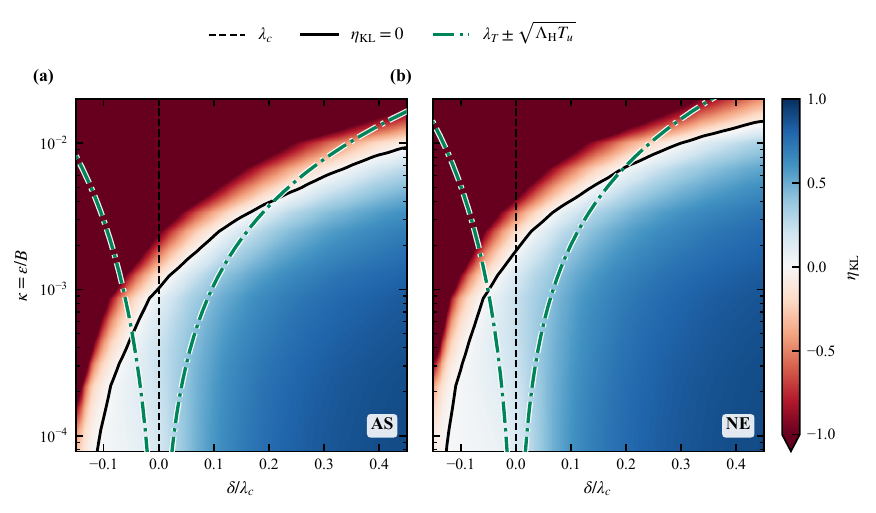}
\caption{Equilibrium generative performance across the full $73 \times 16$ phase diagrams on the $12 \times 6$ machine for (a)~AS and (b)~NE, showing the normalized KL reduction $\eta_{\mathrm{KL}}$ [Eq.~\eqref{eq:eta-kl}] across the $(\delta/\lambda_c, \kappa)$ plane [Eqs.~\eqref{eq:rates-def} and~\eqref{eq:ito-W}] (smoothed as in Appendix~\ref{app:protocol}; $\eta_{\mathrm{KL}} = 0$ at uniform $W = 0$, blue: lower KL than uniform, red: higher KL than uniform, saturated below $-1.0$). Overlaid curves show the deterministic threshold $\lambda_c$ [Eq.~\eqref{eq:rates-def}, black dashed], the break-even contour $\eta_{\mathrm{KL}} = 0$ (black solid), and the theoretical learnability crossover edges $\lambda_T \pm \sqrt{\Lambda_{\text{H}} T_u}$ [Eqs.~\eqref{eq:lambda-T} and~\eqref{eq:Pu-hartree-dressed}, green dash-dotted].}
\label{fig:kl-phase}
\end{figure}

Because $\ell$ probes the one-step reconstruction $C^{(1)}$ rather than the equilibrium visible marginal $p_\Theta$ (Sec.~\ref{sec:learnability}), Figs.~\ref{fig:kl-comparison} and~\ref{fig:kl-phase} compare $\ell$ directly against $\ell_{\mathrm{eq}}$, $D_{\mathrm{KL}}(\pdata \| p_\Theta)$, and $\eta_{\mathrm{KL}}$ [Eqs.~\eqref{eq:ell-eq-kl}--\eqref{eq:eta-kl}] for AS and NE on our enumerable $12 \times 6$ frozen-bias machine (the architecture restriction on all exact equilibrium comparisons in this work; quantitative metrics in Appendix~\ref{app:protocol}). First, $\ell_{\mathrm{eq}}$ closely tracks $\ell$ across the phase diagram [Figs.~\ref{fig:kl-comparison}(a--d), median $|\ell - \ell_{\mathrm{eq}}| \le 0.006$]; the largest discrepancies for AS and NE ($0.054$ and $0.037$) occur below threshold at strong noise ($B = 1$, where noisy weights are largest), whereas at weak noise the small differences appear deep in the learned phase. The sub-threshold AS and NE tail of $\ell$ therefore reflects genuine equilibrium spike correlations in $p_\Theta$, not merely one-step input memory.

Second, Figs.~\ref{fig:kl-comparison}(e--h) compare the trained equilibrium KL divergence $D_{\mathrm{KL}}(\pdata \| p_\Theta)$ against the unlearned uniform ($W = 0$) baseline $D_{\mathrm{KL}}(\pdata \| p_{\mathrm{unif}})$ (black dashed), where smaller $D_{\mathrm{KL}}$ indicates a better generative model. As $\delta$ increases, the data distribution moves farther from uniform, so the $W = 0$ baseline rises steadily. At weak noise [Figs.~\ref{fig:kl-comparison}(e,f)], the trained RBM tracks the uniform baseline below threshold (dipping slightly below it near $\lambda_c$) and flattens at a small residual KL divergence above threshold once the spike mode is learned. At stronger noise [Figs.~\ref{fig:kl-comparison}(g,h)], however, additive updates load all $N_v - 1$ orthogonal directions with random transverse weights ($P_t > 0$); these spurious transverse couplings corrupt $p_\Theta$ and push $D_{\mathrm{KL}}(\pdata \| p_\Theta)$ well \emph{above} the uniform baseline even where $\ell > 0$, illustrating the distinction between recovering one covariance mode and modeling the full distribution.

Figure~\ref{fig:kl-phase} maps the resulting normalized KL reduction $\eta_{\mathrm{KL}}$ across the full $(\delta/\lambda_c, \kappa)$ plane alongside the learnability crossover edges $\lambda_T \pm \sqrt{\Lambda_{\text{H}} T_u}$, highlighting why $\eta_{\mathrm{KL}}$ and $\ell$ behave differently (because $D_{\mathrm{KL}}(\pdata \| p_{\mathrm{unif}}) = \mathcal{O}((\lambda_u - 1)^2)$ vanishes at isotropy, $\eta_{\mathrm{KL}}$ becomes increasingly noise-sensitive as $\lambda_u \to 1^+$; the raw unnormalized $D_{\mathrm{KL}}$ cuts in Figs.~\ref{fig:kl-comparison}(e--h) avoid this small-denominator amplification). Near isotropy, $P_u - P_t \propto (\lambda_u - 1)\kappa$ [Eq.~\eqref{eq:Pu-Pt-susceptibility}], so by Eq.~\eqref{eq:loglik-gain} the positive log-likelihood gain from spike alignment scales as $(\lambda_u - 1)^2 \kappa$, matching the $(\lambda_u - 1)^2$ scaling of $D_{\mathrm{KL}}(\pdata \| p_{\mathrm{unif}})$ and contributing a positive $\mathcal{O}(\kappa)$ term to $\eta_{\mathrm{KL}}$. By contrast, the $\mathcal{O}(W^4)$ likelihood penalty from transverse weight noise scales as $\kappa^2$, contributing $-\mathcal{O}(\kappa^2/(\lambda_u - 1)^2)$ to $\eta_{\mathrm{KL}}$. At small $\kappa$, the linear alignment gain beats the tiny quadratic penalty even well below the lower crossover edge, producing a light-blue region ($\eta_{\mathrm{KL}} > 0$) left of $\lambda_T - \sqrt{\Lambda_{\text{H}} T_u}$. As $\kappa$ grows, the $\mathcal{O}(\kappa^2)$ transverse penalty overtakes the gain and sweeps the break-even contour $\eta_{\mathrm{KL}} = 0$ across $\lambda_c$ and into the learned phase, turning the noisy upper-left region strongly red ($\eta_{\mathrm{KL}} < 0$). Across the noisy regime, NE keeps $D_{\mathrm{KL}}$ consistently lower than AS by reducing the additive transverse floor.

\subsection{Finite-Size Scaling}\label{sec:additive-sizes}

\begin{figure}[tp]
\centering
\includegraphics[width=0.8\textwidth]{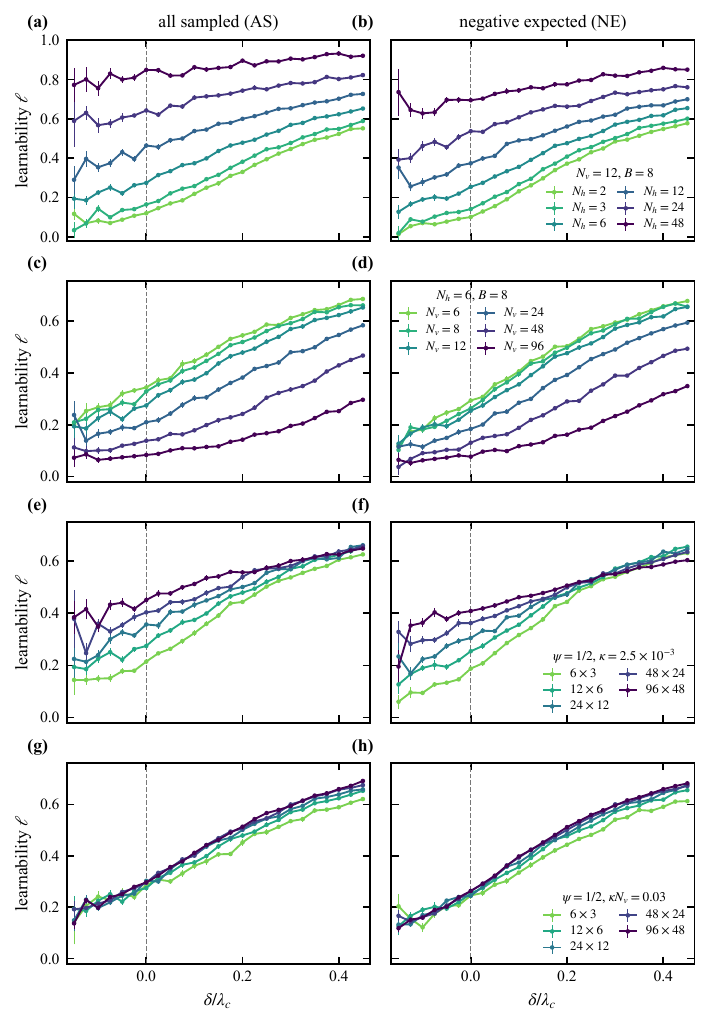}
\caption{Dependence of the stationary learnability $\ell$ [Eq.~\eqref{eq:ell}] against $\delta/\lambda_c$ [Eq.~\eqref{eq:rates-def}] on the machine dimensions under AS (left column) and NE (right column), with $\epsilon = 0.02$, $\rho_W = 0.20$, and $16$ machines per point (error bars: standard errors). (a,b)~Varying hidden width $N_h = 2, \dots, 48$ at fixed $N_v = 12$ and $B = 8$ ($\kappa = \epsilon/B = 2.5 \times 10^{-3}$ [Eq.~\eqref{eq:ito-W}]). (c,d)~Varying visible size $N_v = 6, \dots, 96$ at fixed $N_h = 6$ and $B = 8$. (e,f)~Proportional scaling at fixed compression ratio $\psi = N_h/N_v = 1/2$ and fixed noise strength $\kappa = 2.5 \times 10^{-3}$ ($B = 8$). (g,h)~The same proportional machines at fixed $\kappa N_v = 0.03$ ($B = 2N_v/3$). Darker curves denote larger machines; dashed vertical line: deterministic threshold $\lambda_c$ [Eq.~\eqref{eq:rates-def}].}
\label{fig:sizes-additive}
\end{figure}

The analytical theory of Secs.~\ref{sec:additive-theory} and~\ref{sec:additive-learnability} predicts that $N_h$ and $N_v$ control orthogonal features of the additive-noise crossover, tested across four scans in Fig.~\ref{fig:sizes-additive}. Increasing $N_h$ at fixed $N_v$ and $\kappa$ [Figs.~\ref{fig:sizes-additive}(a,b)] widens the crossover band as $(N_h \kappa)^{1/2}$ via $\Lambda_{\text{H}} \propto N_h$ and lifts the susceptibility intercept~\eqref{eq:ell-plateau} as $N_h \kappa$, with cubic saturation damping $\ell$ well below unity across this scan even when the bare linear intercept exceeds $1$ (while the unnormalized excess variance $(\lambda_u - 1)\ell$ remains small as $\lambda_u \to 1^+$).

Conversely, increasing $N_v$ at fixed $N_h$ and $\kappa$ [Figs.~\ref{fig:sizes-additive}(c,d)] enlarges the transverse noise floor $(N_v - 1)\sigma_\perp^2$ through $N_v \kappa$, pushing the onset rightward and suppressing the sub-threshold tail. Because both dimensions enter to leading order only through $N_h \kappa$ and $N_v \kappa$, growing $N_v$ and $N_h$ proportionally at fixed $\psi = N_h/N_v = 1/2$ and fixed $\kappa$ [Figs.~\ref{fig:sizes-additive}(e,f)] broadens the crossover and lifts the sub-threshold tail. Scaling $B \propto N_v$ to hold $\kappa N_v = 0.03$ fixed alongside $\lambda_u$, $\psi = 1/2$, and $\rho_W = 0.20$ (so the transverse gap $|\mu_t| = \rho_W + (\lambda_u - 1)/(N_v - 1) \to \rho_W$ stays $\mathcal{O}(1)$) keeps both $N_h \kappa = \psi \kappa N_v$ and $N_v \kappa$ invariant [Figs.~\ref{fig:sizes-additive}(g,h)] (noting that at $\kappa N_v = 0.03$, the AS transverse local-field proxy approaches $\kappa N_v \Gamma_t / (2\rho_W) \approx 0.15$ as $N_v$ grows, so this path probes a finite, non-vanishing transverse field rather than the asymptotic weak-field limit). Along this path, the profiles approach a common size-independent curve with monotonically shrinking residuals as $N_v$ grows ($12 \times 6$ still carries a statistically resolved finite-size offset relative to $96 \times 48$, whereas $48 \times 24$ and $96 \times 48$ agree within roughly one standard error; Appendix~\ref{app:protocol}), consistent with the $\kappa \propto 1/N_v$ scaling of online learning \cite{SaadSolla1995PRL,SaadSolla1995PRE,BiehlSchwarze1995,BenArousGheissariJagannath2022}.

\FloatBarrier
\section{Multiplicative-Noise: Both-Expected Estimator}\label{sec:multiplicative}

Conditioning both hidden endpoints in BE sets $\Gamma_0 = \Gamma_t = 0$ [Eq.~\eqref{eq:Gamma0-Gammat}] for centered units at zero hidden bias, leaving $W = 0$ an absorbing invariant state. Below, we derive the projected multiplicative It\^o threshold shift $\lambda_s$ and its full-space transverse refinement $\lambda_s^{\mathrm{full}}$ (Sec.~\ref{sec:be-theory}), obtain the renormalized generalized-Gamma stationary distribution above threshold (Sec.~\ref{sec:be-learnability}), and test the phase diagram, equilibrium KL ranking, and finite-size scaling (Sec.~\ref{sec:be-phase}).

\subsection{The Shift of the Threshold}\label{sec:be-theory}

Expanding $g^W_{\text{BE}}$ in Eq.~\eqref{eq:estimator-variants} to first order around $W = 0$ via $t(v) = W^{\mathsf T} v + \mathcal{O}(W^3)$ shows that the single-path update is purely multiplicative in $W$:
\begin{equation}
    g^W_{\text{BE}} = Q W + \mathcal{O}(W^3), \qquad Q \equiv v^0 (v^0)^{\mathsf T} - v^1 (v^1)^{\mathsf T},
\end{equation}
with the random matrix $Q$ shared by all $N_h$ columns. Along $u$, a column $w_a = x_a u$ receives single-path noise $u^{\mathsf T} Q u\,x_a$ with variance $V_{uu} x_a^2$, where $V_{uu}$ splits into positive-phase data variance and uniform CD--1 reconstruction variance [Eq.~\eqref{eq:noise-decomp}]:
\begin{equation}
    V_{uu} \equiv \Var\!\left[(X^0)^2 - (X^1)^2\right]\Big|_{W=0} = \underbrace{\mu_4 - \lambda_u^2}_{\text{data}} + \underbrace{2 - \frac{2}{N_v}}_{\text{reconstruction}}.
    \label{eq:v2}
\end{equation}

Projecting the It\^o SDE~\eqref{eq:ito-W} onto the 1D spike subspace ($w_{\perp,a} = 0$) gives geometric Brownian motion,
\begin{equation}
    \mathrm{d}x_a = \delta x_a\,\mathrm{d}t + \sqrt{\kappa V_{uu}}\,x_a\,\mathrm{d}\mathcal{B}_t.
\end{equation}
We characterize linearized stability by the \emph{top Lyapunov exponent}, the asymptotic typical logarithmic growth rate $\gamma \equiv \lim_{t\to\infty} \frac{1}{t}\E[\ln \|w(t)\|]$ (or $\frac{1}{2t}\E[\ln P_u(t)]$ in the 1D reduction). Applying It\^o's lemma to $\ln |x_a|$ (matching the discrete expansion~\eqref{eq:discrete-ito}) yields $\mathrm{d}\ln |x_a| = (\delta - \tfrac{1}{2}\kappa V_{uu})\mathrm{d}t + \sqrt{\kappa V_{uu}}\,\mathrm{d}\mathcal{B}_t$, giving the 1D projected Lyapunov exponent and projected diffusion threshold:
\begin{align}
    \gamma &= \delta - \frac{\kappa V_{uu}}{2}, \label{eq:lyapunov} \\
    \lambda_s &= \lambda_c + \frac{\kappa V_{uu}(\lambda_s)}{2} = \lambda_c + \frac{\kappa V_{uu}(\lambda_c)}{2} + \mathcal{O}(\kappa^2). \label{eq:be-threshold}
\end{align}
Across the window $\lambda_c < \lambda_u < \lambda_s$, multiplicative fluctuations render the deterministically unstable origin $x_a = 0$ locally stable ($\gamma < 0$)---a classical multiplicative-noise threshold shift \cite{SchenzleBrand1979,GrahamSchenzle1982,HorsthemkeLefever1984} with direct counterparts in online PCA under Oja's rule \cite{Oja1982,Biehl1994,WangLu2016} and stochastic collapse in deep neural networks \cite{ChenKuninYamamuraGanguli2023,Ziyin2024,ZiyinLiSimonUeda2022,ZiyinLiGalantiUeda2023,ZiyinLiUeda2025}. Because $Q u$ has transverse components even at infinitesimal amplitude, the full $N_v$-dimensional linearized discrete update $w_{k+1} = [(1 - \epsilon\rho_W)I + \epsilon\bar{Q}_k]w_k$ defines a distinct full-space Lyapunov exponent $\gamma_{\mathrm{full}}$ and stability threshold $\lambda_s^{\mathrm{full}}(\kappa)$. On our $12 \times 6$ benchmark, the exact discrete 1D projected threshold (from binomial convolution of Eq.~\eqref{eq:discrete-ito}) agrees with the continuous-time diffusion threshold $\lambda_s$ to within $2.64 \times 10^{-4}$ even at $B = 1$ (Appendix~\ref{app:protocol}), confirming that the much larger discrepancy between $\lambda_s$ and $\lambda_s^{\mathrm{full}}$ at small $B$ is angular rather than a time-step artifact.

\begin{figure}[t]
\centering
\includegraphics[width=0.72\textwidth]{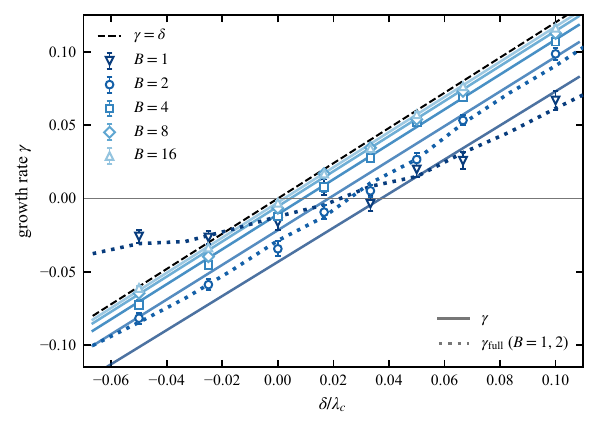}
\caption{Typical exponential growth rate $\gamma$ of the spike mode under BE against $\delta/\lambda_c$ [Eq.~\eqref{eq:rates-def}], fitted to $\langle \ln P_u \rangle / 2$ [Eq.~\eqref{eq:Pu-Pt}] over $t \in [10, 80]$ ($64$ machines per point, $12 \times 6$, $\epsilon = 0.02$, $\rho_W = 0.20$; error bars: standard errors). Solid colored lines: 1D It\^o prediction $\gamma$ of Eq.~\eqref{eq:lyapunov}; dashed black line: deterministic rate $\gamma = \delta$ [Eq.~\eqref{eq:rates-def}]; dotted colored curves ($B = 1, 2$): top Lyapunov exponent $\gamma_{\mathrm{full}}$ of the full $12 \times 12$ linearized discrete BE update $w_{k+1} = [(1 - \epsilon\rho_W)I + \epsilon \bar{Q}_k]w_k$. No parameters are fitted.}
\label{fig:lyapunov}
\end{figure}

Figure~\ref{fig:lyapunov} compares Eq.~\eqref{eq:lyapunov} against full RBM simulations (symbols) and against $\gamma_{\mathrm{full}}$ (dotted curves for $B = 1, 2$). Across all $16$ minibatch sizes [Fig.~\ref{fig:app-be-checks}(a)], $\lambda_s$ tracks $\lambda_s^{\mathrm{full}}$ within sub-grid accuracy ($< 0.0011$) for $B \ge 6$ and within $0.0014$ ($11\%$ of the shift) at $B = 4$. At $B = 3$, transverse angular diffusion produces a resolved upward shift ($+0.0035$, or $20\%$), and at $B \le 2$ large deviations emerge in opposite directions: at $B = 2$ the measured rate lies below Eq.~\eqref{eq:lyapunov} on both sides of $\lambda_s$, whereas at $B = 1$ below $\lambda_s$ it flattens well above Eq.~\eqref{eq:lyapunov}. Both deviations disappear when transverse weights are projected out ($W = u x^{\mathsf T}$; Appendix~\ref{app:protocol}) and are reproduced by the full $12 \times 12$ linearized dynamics via two competing angular-diffusion effects:
\begin{itemize}
    \item At $B = 2, 3$ ($\kappa = 10^{-2}, 6.7 \times 10^{-3}$), small-angle transverse kicks $u^{\mathsf T} Q w_{\perp,a}$ add a negative $\mathcal{O}(\kappa^2)$ It\^o damping $-\kappa V_{tu}\|w_{\perp,a}\|^2/(2x_a^2)$, pushing the stability boundary \emph{upward} ($\lambda_s^{\mathrm{full}} > \lambda_s$).
    \item At $B = 1$ ($\kappa = 2 \times 10^{-2}$), strong off-diagonal scattering spreads the column direction $\hat{w} = w/\|w\|$ across the unit sphere, so the positive radial scattering drift derived below pulls the boundary back \emph{downward} ($\lambda_s^{\mathrm{full}} < \lambda_s$).
\end{itemize}

\paragraph{Transverse scattering and norm-growth instability.}
Writing a column as $w_a = \|w_a\|\,\hat{w}$ ($\|\hat{w}\| = 1$) and applying It\^o's lemma to $\ln \|w_a\|^2 = 2\ln\|w_a\|$ gives the conditional radial drift given the direction $\hat{w}$ (so that averaging over the stationary distribution of $\hat{w}$ yields $2\gamma_{\mathrm{full}}$, where the factor of $2$ relates log squared norm to log amplitude):
\begin{align}
    \frac{\mathrm{d}}{\mathrm{d}t}\E\big[\ln \|w_a\|^2 \,\big|\, \hat{w}\big] = &2 \hat{w}^{\mathsf T}\!\left(C^0 - I_{N_v} - \rho_W I_{N_v}\right)\hat{w} + \kappa\Big[\E\big\|\big(Q - \E[Q]\big)\hat{w}\big\|^2 - 2\Var(\hat{w}^{\mathsf T} Q \hat{w})\Big] \nonumber \\ \xrightarrow{m_0 \to 0}\; & -2\rho_W + 2\kappa\Big(N_v - 5 + 4\sum_{i=1}^{N_v} \hat{w}_i^4\Big),
    \label{eq:be-growth}
\end{align}
using $\E\|(Q - \E[Q])\hat{w}\|^2 = 2(N_v - 1)$ and $\Var(\hat{w}^{\mathsf T} Q \hat{w}) = 4(1 - \sum_i \hat{w}_i^4)$ at $m_0 = 0$. Because the angular sum satisfies $1/N_v \le \sum_{i=1}^{N_v} \hat{w}_i^4 \le 1$ (with isotropic spherical average $3/(N_v + 2)$), Eq.~\eqref{eq:be-growth} yields rigorous diffusion-level bounds for local stability of $W = 0$ at isotropy ($m_0 = 0$):
\begin{equation}
    \kappa\!\left(N_v - 5 + \frac{4}{N_v}\right) < \rho_W \;\;\text{(necessary)}, \qquad
    \kappa(N_v - 1) < \rho_W \;\;\text{(sufficient)},
    \label{eq:be-validity}
\end{equation}
with the isotropic-orientation estimate $\kappa[N_v - 5 + 12/(N_v + 2)] < \rho_W$. In the isotropic ($m_0 = 0$) diffusion limit, violating the necessary condition strictly [$\kappa(N_v - 5 + 4/N_v) > \rho_W$] guarantees local instability, whereas equality is a marginal boundary case; at finite signal ($m_0 > 0$), the directional term $2 N_v m_0^2 (\hat{w}\cdot u)^2$ in Eq.~\eqref{eq:be-growth} can remain $\mathcal{O}(1)$ even when $m_0^2$ is small, so Eq.~\eqref{eq:be-validity} serves as an isotropic reference band [Fig.~\ref{fig:app-be-checks}(b)] while the exact stability boundary at finite $\lambda_u$ is set by the full linearized exponent $\gamma_{\mathrm{full}} = 0$.

On our $12 \times 6$ benchmark ($\rho_W = 0.20$), the sufficient bound $\kappa(N_v - 1) < \rho_W$ holds for $B \ge 2$ ($\kappa \le 10^{-2}$), and $\gamma_{\mathrm{full}} < 0$ holds below $\lambda_c$ down to $B = 1$. Once the necessary bound in Eq.~\eqref{eq:be-validity} is violated (at large $N_v$, strong noise, or small $\rho_W$), $W = 0$ loses local stability to isotropic norm growth even for $\lambda_u < \lambda_c$: weights settle onto a nonzero isotropic transverse floor ($P_u \approx P_t > 0$, giving $\ell \approx 0$ by Property~3), and off-diagonal kicks $u^{\mathsf T} Q w_{\perp,a}$ from this floor inject effective additive noise into the spike mode, rounding BE into a smooth onset. This mechanism is verified directly at $N_v = 96, B = 8$ in Fig.~\ref{fig:app-be-checks}(b), where $\gamma_{\mathrm{full}}$ is strictly positive throughout $\lambda_u \le \lambda_c$ inside the $m_0 = 0$ bounds of Eq.~\eqref{eq:be-validity} and the nonlinear runs exhibit an isotropic floor $P_u \approx P_t > 0$ below $\lambda_c$.

\subsection{Learnability above \texorpdfstring{$\lambda_s$}{lambda\_s}}\label{sec:be-learnability}

Above $\lambda_s$, the deterministic drift pulls all $N_h$ columns toward the symmetric configuration $x_a = \sigma_a \alpha$, while the shared multiplicative matrix $Q$ preserves existing column proportionality at linear order and scatters weight along a shared transverse vector $\eta \perp u$ ($w_{\perp, a} \simeq \sigma_a \alpha\,\eta$). Equalizing column magnitudes relies on the deterministic cubic anisotropy, $\mathrm{d}\ln|x_a/x_b|/\mathrm{d}t = -(g_s - g_c)(x_a^2 - x_b^2)$, which slows down near onset; below, we adopt the leading approximation of locked column amplitudes, fast weakly tilted transverse relaxation ($\gamma \ll |\mu_t|$), and angle--amplitude factorization. Under these assumptions, each of the $N_v - 1$ transverse components relaxes at rate $|\mu_t|$ under kicks of variance $V_{tu}$, giving
\begin{equation}
\begin{split}
    \E\|\eta\|^2 &= \frac{(N_v - 1)\,\kappa V_{tu}}{2|\mu_t|}, \\
    V_{tu} &\equiv \E\qty[(e_\perp^{\mathsf T} Q\, u)^2]\Big|_{W=0} = \underbrace{\E_{v \sim \pdata}\!\left[X(v)^2 (e_\perp \cdot v)^2\right]}_{\text{data}} + \underbrace{1 - \frac{2}{N_v}}_{\text{reconstruction}}.
\end{split}
    \label{eq:be-eta}
\end{equation}
Because the transverse vector is shared across columns ($w_{\perp, a}^{\mathsf T} w_{\perp, b} = \sigma_a \sigma_b \alpha^2 \|\eta\|^2$), the cross-column inner product in Eq.~\eqref{eq:Fu-cubic} does not average out. Replacing $\|\eta\|^2$ by its mean~\eqref{eq:be-eta} renormalizes the cubic restoring stiffness upward from $\Lambda_3$ to $\tilde{\Lambda}_3 \equiv \Lambda_3 + \Delta_3$:
\begin{equation}
    \phi_{\text{eff}}(\alpha) = \delta \alpha - \tilde{\Lambda}_3 \alpha^3 + \mathcal{O}(\alpha^5), \qquad
    \Delta_3 \equiv \E\|\eta\|^2 \qty[-\chi_1 + (N_h - 1)\qty(1 - \chi_2 - \frac{2}{N_v})] > 0,
    \label{eq:be-renorm}
\end{equation}
whose relative correction $\Delta_3 / \Lambda_3$ grows linearly with $N_v \kappa$ (the bracket in Eq.~\eqref{eq:be-renorm} is verified against enumerated drift derivatives in Appendix~\ref{app:protocol}).

Retaining this cubic drift truncation and the leading $\mathcal{O}(\alpha^2)$ multiplicative diffusion variance yields the one-dimensional It\^o SDE
\begin{equation}
    \mathrm{d}\alpha = \left(\delta \alpha - \tilde{\Lambda}_3 \alpha^3\right)\mathrm{d}t + \sqrt{\kappa V_{uu}}\,\alpha\,\mathrm{d}\mathcal{B}_t.
    \label{eq:be-sde}
\end{equation}
(At fixed $N_v$, an $\mathcal{O}(\alpha^4)$ term in the amplitude diffusion variance also enters at order $\mathcal{O}(\kappa)$ in the cubic balance of $\mathrm{d}\ln\alpha$, whereas in the large-$N_v$ scaling of Sec.~\ref{sec:be-phase} the transverse correction $\Delta_3/\Lambda_3 \propto N_v\kappa$ remains $\mathcal{O}(1)$ while $\mathcal{O}(\kappa)$ terms vanish as $1/N_v$.) Setting the stationary probability current $J(\alpha) = (\delta \alpha - \tilde{\Lambda}_3 \alpha^3)p_{\text{BE}} - \frac{1}{2}\partial_\alpha(\kappa V_{uu}\alpha^2 p_{\text{BE}})$ to zero on $\alpha > 0$ integrates directly to the generalized-Gamma density
\begin{equation}
    p_{\text{BE}}(\alpha) = \frac{1}{\mathcal{Z}_\alpha}\,\alpha^{\frac{2\gamma}{\kappa V_{uu}} - 1} \exp\!\left(-\frac{\tilde{\Lambda}_3}{\kappa V_{uu}}\alpha^2\right), \qquad
    \mathcal{Z}_\alpha = \frac{1}{2}\Gamma\!\left(\frac{\gamma}{\kappa V_{uu}}\right)\left(\frac{\kappa V_{uu}}{\tilde{\Lambda}_3}\right)^{\!\frac{\gamma}{\kappa V_{uu}}},
    \label{eq:be-density}
\end{equation}
where $\gamma = \delta - \kappa V_{uu} / 2 \approx \lambda_u - \lambda_s(\kappa)$ and $\Gamma(\cdot)$ is the Euler gamma function. Equivalently, $\alpha^2$ follows a Gamma distribution with shape $\gamma/(\kappa V_{uu})$ and scale $\kappa V_{uu}/\tilde{\Lambda}_3$. In Stratonovich form, the reduced scalar SDE~\eqref{eq:be-sde} matches the normal form of on--off intermittency \cite{PlattSpiegelTresser1993,HeagyPlattHammel1994,AumaitreMallickPetrelis2006}: while $\alpha = 0$ is absorbing for every $\gamma$, $p_{\text{BE}}(\alpha)$ is normalizable on $\alpha > 0$ if and only if $\gamma > 0$, whereas $\alpha = 0$ is locally stable for $\gamma < 0$ (with $\gamma = 0$ the critical boundary case). Within this reduced scalar normal form, the regime $0 < \gamma < \kappa V_{uu}/2$ exhibits a power-law divergence as $\alpha \to 0$, producing intermittent bursts and linear scaling of every moment with $\gamma$---in particular $\langle \alpha \rangle \propto \gamma$, contrasting with the deterministic square-root onset $\alpha_\star \propto \delta^{1/2}$.

\begin{figure}[t]
\centering
\includegraphics[width=0.95\textwidth]{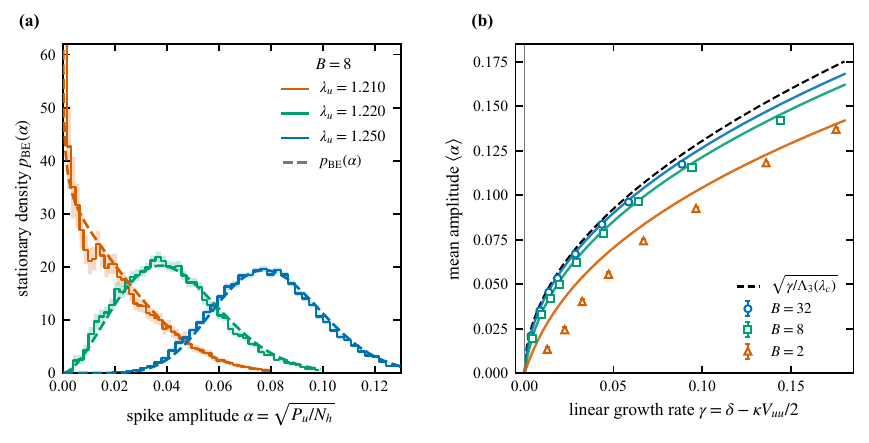}
\caption{Stationary spike-amplitude statistics under BE above threshold ($12 \times 6$, $\epsilon = 0.02$, $\rho_W = 0.20$, $64$ machines per point, sampled every $50$ steps over $t \in [400, 1000)$). (a)~Stationary density $p_{\mathrm{BE}}(\alpha)$ of the spike amplitude $\alpha = \sqrt{P_u/N_h}$ [Eq.~\eqref{eq:Pu-Pt}] at $B = 8$ ($\kappa = 2.5 \times 10^{-3}$ [Eq.~\eqref{eq:ito-W}]) for $\lambda_u = 1.210$, $1.220$, and $1.250$: step histograms over $50$ uniform bins truncated at the empirical $99.5$th percentile and renormalized over the retained mass (shaded bands: $\pm 1\text{ s.e.}$ across the $64$ independent machines), compared with the parameter-free generalized-Gamma prediction $p_{\mathrm{BE}}(\alpha)$ of Eq.~\eqref{eq:be-density} (dashed). (b)~Mean amplitude $\langle \alpha \rangle = \langle \sqrt{P_u/N_h} \rangle$ against the 1D linear growth rate $\gamma = \delta - \kappa V_{uu}/2$ [Eqs.~\eqref{eq:v2} and~\eqref{eq:lyapunov}] across $B = 32, 8, 2$ (symbols: simulations, error bars: standard errors), compared with the generalized-Gamma first moment derived from Eq.~\eqref{eq:be-density} (solid) and the reference curve $\sqrt{\gamma/\Lambda_3(\lambda_c)}$ evaluated directly on the $\gamma$-axis (black dashed; note that mapping the deterministic amplitude $\alpha_\star = \sqrt{\delta/\Lambda_3}$ of Eq.~\eqref{eq:landau-branch} at fixed $\lambda_u$ shifts horizontally by $\kappa V_{uu}/2$ for each $B$).}
\label{fig:be-amplitude}
\end{figure}

Figure~\ref{fig:be-amplitude} tests the reduced scalar prediction~\eqref{eq:be-density} directly on the full $12 \times 6$ network beyond the quadratic learnability $\ell$ (column-locking ratios and distance metrics in Fig.~\ref{fig:app-be-checks}(d) and Appendix~\ref{app:protocol}). In Fig.~\ref{fig:be-amplitude}(a), the simulated densities at $B = 8$ closely follow the parameter-free generalized-Gamma law~\eqref{eq:be-density} across both the bursty divergent-density regime near onset ($\lambda_u = 1.210$) and the unimodal learned regime ($\lambda_u = 1.220, 1.250$). In Fig.~\ref{fig:be-amplitude}(b), the simulated mean amplitude $\langle \alpha \rangle = \langle \sqrt{P_u/N_h} \rangle$ tracks the generalized-Gamma first moment closely for $B = 32$ and $B = 8$ (within a few percent across the scanned range), capturing the curvature below the square-root reference $\sqrt{\gamma/\Lambda_3(\lambda_c)}$; because only a single sampled point at $B = 8$ ($\lambda_u = 1.210$, $\gamma/(\kappa V_{uu}) = 0.42 < 1/2$) lies inside the divergent-density regime (and none at $B = 32$), these data test the crossover shape rather than resolving the asymptotic $\gamma \to 0^+$ linear exponent. Consistent with slow cubic column locking near onset, $\langle |x_a| \rangle / \langle \alpha \rangle$ starts near $0.87\text{--}0.90$ above threshold and approaches unity deeper in the learned phase [Fig.~\ref{fig:app-be-checks}(d)]. At $B = 2$, the curve is shifted rightward by the full-space threshold offset $\lambda_s^{\mathrm{full}} - \lambda_s$ of Sec.~\ref{sec:be-theory} before rejoining the 1D prediction at larger $\gamma$.

From the Gamma distribution of $\alpha^2$, the stationary second moment follows immediately:
\begin{equation}
    \langle \alpha^2 \rangle_{\text{BE}} = \frac{\gamma}{\tilde{\Lambda}_3} = \frac{\delta - \kappa V_{uu} / 2}{\Lambda_3 + \Delta_3} \qquad (\gamma > 0),
    \label{eq:be-alpha2}
\end{equation}
with $\langle \alpha^2 \rangle_{\text{BE}} = 0$ for $\gamma \le 0$. Substituting $P_u^{\text{BE}} = N_h \langle \alpha^2 \rangle_{\text{BE}}$ and $P_t^{\text{BE}} = \frac{N_h}{N_v - 1}\E\|\eta\|^2 \langle \alpha^2 \rangle_{\text{BE}}$ into Eq.~\eqref{eq:ell-small} yields the cubic BE learnability truncation:
\begin{equation}
    \ell_{\text{trunc}}^{\text{BE}}(\lambda_u, \kappa) = \frac{N_h(1 - N_v^{-1})}{\lambda_u - 1}\left(1 - \frac{\E\|\eta\|^2}{N_v - 1}\right)\frac{\gamma}{\Lambda_3 + \Delta_3}\,\Theta(\gamma),
    \label{eq:ell-be-theory}
\end{equation}
where $\Theta(\cdot)$ is the Heaviside step function. As in the additive case, Eq.~\eqref{eq:ell-be-theory} captures the small-amplitude onset immediately above threshold; deeper in the learned phase, the $\mathcal{O}(W^4)$ hidden-unit correlations omitted from Eq.~\eqref{eq:ell-small} lift $\ell$ above $\ell_{\text{trunc}}^{\text{BE}}$ toward $\ell_{\text{mean}}$ (depressed by $\Delta_3$ at strong noise).

\subsection{Phase Diagram, Equilibrium KL Ranking, and Finite-Size Scaling}\label{sec:be-phase}

\begin{figure}[t]
\centering
\includegraphics[width=\textwidth]{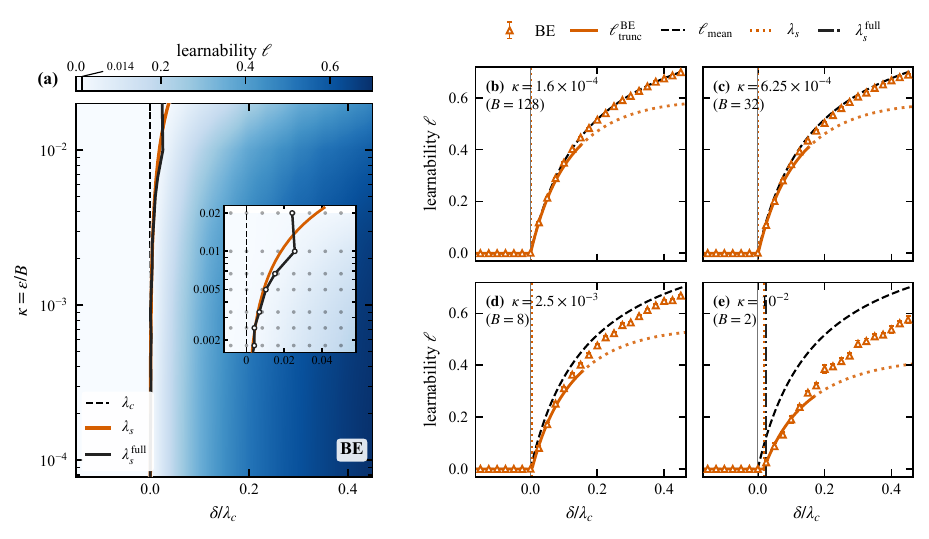}
\caption{Stationary learnability $\ell$ [Eq.~\eqref{eq:ell}] under BE ($12 \times 6$, $\epsilon = 0.02$, $\rho_W = 0.20$, $16$ machines per point). (a)~Smoothed phase diagram over $(\delta/\lambda_c, \kappa)$ [Eqs.~\eqref{eq:rates-def} and~\eqref{eq:ito-W}; white floor inside the gap: smoothed $\ell < 0.014$, marked on the color scale] with deterministic threshold $\lambda_c$ [Eq.~\eqref{eq:rates-def}, black dashed], projected 1D threshold $\lambda_s(\kappa)$ [Eq.~\eqref{eq:be-threshold}, orange solid], and full-space threshold $\lambda_s^{\mathrm{full}}(\kappa)$ (black solid), defined where the full $12 \times 12$ linearized growth rate $\gamma_{\mathrm{full}}$ of Fig.~\ref{fig:lyapunov} vanishes (Sec.~\ref{sec:be-theory}). Inset: magnified view of the narrow $\lambda_c$--$\lambda_s$ wedge with the raw unsmoothed grid points (grey dots, spaced by $\Delta\lambda_u = 0.01$) marking the signal resolution directly beside the displacements; standard-error bars on $\lambda_s^{\mathrm{full}}$ are smaller than the open circle markers. (b--e)~Horizontal cuts comparing simulations (symbols), the unshifted 1D truncation $\ell_{\text{trunc}}^{\text{BE}}$ of Eq.~\eqref{eq:ell-be-theory} (starting at $\lambda_s$; solid in the small-amplitude onset regime, dotted beyond), and $\ell_{\text{mean}}$ of Eq.~\eqref{eq:ell-mean} (black dashed); thin grey line: $\lambda_c$; orange dotted line: projected 1D threshold $\lambda_s$; black dash-dotted line in (e): measured full-space threshold $\lambda_s^{\mathrm{full}}$ at $B = 2$. No parameters are fitted.}
\label{fig:phase-be}
\end{figure}

Figure~\ref{fig:phase-be} tests the multiplicative-noise predictions across the $(\delta/\lambda_c, \kappa)$ plane. Rather than opening into a broad crossover as under AS and NE, the boundary between the unlearned ($\ell \approx 0$) and learned ($\ell > 0$) phases remains sharp down to the $0.01$ signal grid spacing. As highlighted in the inset of Fig.~\ref{fig:phase-be}(a), the onset tracks the projected threshold $\lambda_s(\kappa)$ within sub-grid accuracy for $B \ge 6$ (and within $0.0014$ at $B = 4$), while at $B \le 3$ it follows the full-space boundary $\lambda_s^{\mathrm{full}}(\kappa)$ as it bends right at $B = 3, 2$ and back left at $B = 1$. Immediately near threshold at weak noise (e.g.\ $B = 256, \lambda_u = \lambda_c$, where the linearized decay time is $\sim 5900$ versus run length $t = 600$), critical slowing leaves tiny finite-time residuals ($\ell = 0.0018 \pm 0.0004$); extended $t = 3000$ trajectories from multiple initial weight scales confirm monotonic decay of $\langle \ln P_u \rangle$ below $\lambda_s^{\mathrm{full}}$ and convergence to a unique stationary state above it (Appendix~\ref{app:stationarity}). Above threshold at strong noise ($\kappa \sim 10^{-2}$), the blue shading pales as $\Delta_3$ depresses the learned amplitude.

The horizontal cuts in Figs.~\ref{fig:phase-be}(b--e) confirm that $\ell$ vanishes below $\lambda_s^{\mathrm{full}}$ and that the simulations follow $\ell_{\text{trunc}}^{\text{BE}}$ (solid) immediately above onset, capturing the progressively shallower initial slope $\propto (\Lambda_3 + \Delta_3)^{-1}$ (while at $B = 2$ in panel~(e), the simulations cross zero at $\lambda_s^{\mathrm{full}}$ rather than at the unshifted 1D onset $\lambda_s$ of the orange curve). Deeper into the learned phase, $\ell_{\text{trunc}}^{\text{BE}}$ levels off (dotted) while the data rise toward $\ell_{\text{mean}}$, sagging below it at strong noise due to $\Delta_3$. Within this model, BE learnability never exceeds $\ell_{\text{mean}}$: multiplicative fluctuations delay the onset and compress the ordered amplitude without producing a sub-threshold tail.

Evaluating the equilibrium metrics~\eqref{eq:ell-eq-kl}--\eqref{eq:eta-kl} on the same $12 \times 6$ BE grid confirms that $\ell_{\mathrm{eq}}$ tracks $\ell$ closely. For generative quality, the equilibrium KL ranking among AS, NE, and BE depends systematically on distance from onset, as summarized descriptively by the sample-mean winner map across the $12 \times 6$ frozen-bias $73 \times 16$ grid in Fig.~\ref{fig:app-additive-kl-size}(d):
\begin{itemize}
    \item Below $\lambda_s^{\mathrm{full}}$, a frozen-bias BE machine converging to $W = 0$ stays at the uniform baseline ($\eta_{\mathrm{KL}} = 0$), beating AS and NE wherever additive transverse noise degrades $p_\Theta$ ($\eta_{\mathrm{KL}} < 0$), but losing to weak-noise AS and NE inside their sub-threshold $\eta_{\mathrm{KL}} > 0$ pocket.
    \item Immediately above $\lambda_s^{\mathrm{full}}$ at weak-to-moderate noise ($\lambda_u - \lambda_s^{\mathrm{full}} \lesssim 0.02\text{--}0.04$), AS and NE briefly retain a \emph{lower} equilibrium KL than BE (forming the narrow blue/green reversal sliver right of $\lambda_s^{\mathrm{full}}$ in Fig.~\ref{fig:app-additive-kl-size}(d), resolved beyond $2\text{ s.e.}$ at $41$ grid points), because BE's delayed amplitude grows slowly near onset while weak-noise AS and NE already capture spike correlations with minimal transverse corruption.
    \item Deeper into the learned phase ($\lambda_u \ge \lambda_s^{\mathrm{full}} + 0.05$), BE achieves the lowest mean $D_{\mathrm{KL}}(\pdata \| p_\Theta)$ across $>99\%$ of grid points, because its multiplicative noise avoids the additive transverse floor of AS and NE.
\end{itemize}

\begin{figure}[t]
\centering
\includegraphics[width=0.9\textwidth]{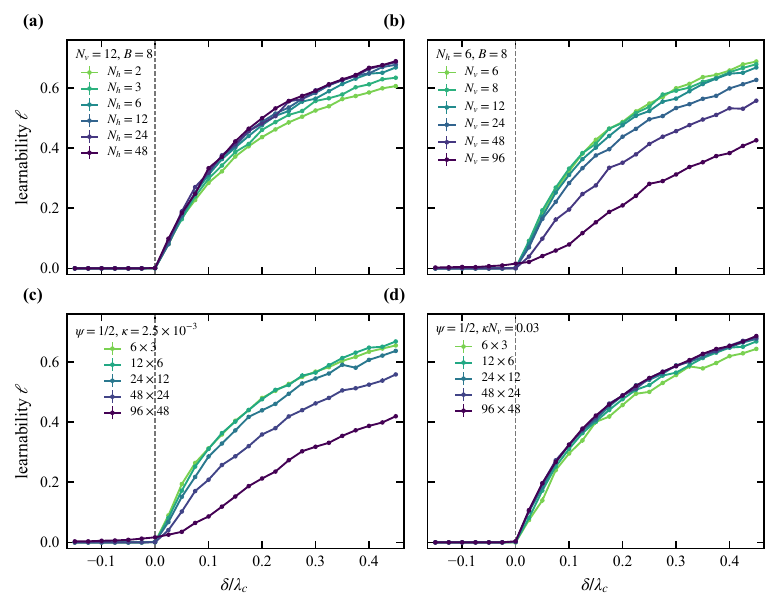}
\caption{Dependence of stationary learnability $\ell$ [Eq.~\eqref{eq:ell}] against $\delta/\lambda_c$ [Eq.~\eqref{eq:rates-def}] on machine dimensions under BE ($\epsilon = 0.02$, $\rho_W = 0.20$, $16$ machines per point). (a)~Varying $N_h = 2, \dots, 48$ at $N_v = 12, B = 8$ ($\kappa = \epsilon/B = 2.5 \times 10^{-3}$ [Eq.~\eqref{eq:ito-W}]). (b)~Varying $N_v = 6, \dots, 96$ at $N_h = 6, B = 8$. (c)~Proportional scaling at $\psi = N_h/N_v = 1/2$ and fixed $\kappa = 2.5 \times 10^{-3}$ ($B = 8$). (d)~Same machines at fixed $\kappa N_v = 0.03$ ($B = 2N_v/3$). Darker curves denote larger machines; dashed vertical line: $\lambda_c$ [Eq.~\eqref{eq:rates-def}].}
\label{fig:sizes-be}
\end{figure}

Figure~\ref{fig:sizes-be} tests the architectural scaling of BE. Unlike the $(N_h \kappa)^{1/2}$ broadening of AS and NE, the linearized local threshold $\lambda_s^{\mathrm{full}}$ of BE is independent of $N_h$ because the shared linearized update $w_{k+1} = [(1 - \epsilon\rho_W)I + \epsilon \bar{Q}_k]w_k$ acts identically on every column; accordingly, across a $24$-fold increase in hidden width [Fig.~\ref{fig:sizes-be}(a)], the onset remains pinned at threshold with $\ell \approx 0$ below it (while above onset, individual column amplitudes scale as $\alpha^2 \propto 1/N_h$ through $\Lambda_3$, keeping the total spike power $P_u = N_h \alpha^2$ and $\ell$ nearly invariant). Conversely, increasing $N_v$ at fixed $N_h$ and $\kappa$ [Fig.~\ref{fig:sizes-be}(b)] enlarges $\E\|\eta\|^2 \propto (N_v - 1)\kappa$ and $\Delta_3/\Lambda_3$, depressing the learned curve until $N_v = 96$ violates the necessary stability bound~\eqref{eq:be-validity} ($\kappa(N_v - 5 + 4/N_v) > \rho_W$), where $\gamma_{\mathrm{full}} > 0$ below $\lambda_c$ produces a nonzero isotropic floor $P_u \approx P_t > 0$ and a small rounded sub-threshold tail emerges (verified directly in Sec.~\ref{sec:be-theory} and Appendix~\ref{app:protocol}).

Under proportional scaling at fixed $\kappa$ [Fig.~\ref{fig:sizes-be}(c)], growing $N_v \kappa$ steadily increases the relative stiffness correction $\Delta_3/\Lambda_3$ and suppresses learned learnability, especially past the norm-growth boundary at $96 \times 48$. Scaling $B \propto N_v$ to hold $\kappa N_v = 0.03$ fixed alongside $\lambda_u$, $\psi = 1/2$, and $\rho_W = 0.20$ [Fig.~\ref{fig:sizes-be}(d)] keeps $\E\|\eta\|^2$ and $\Delta_3/\Lambda_3$ invariant and drives the profiles toward a size-independent limiting curve [shrinking residuals in Fig.~\ref{fig:app-additive-kl-size}(c)]. Along this single scaling path ($\kappa N_v = 0.03 < \rho_W$), even though transverse kicks keep the stationary alignment strictly below unity, direct linearized measurements across $N_v = 12, 24, 48, 96$ [Fig.~\ref{fig:app-be-checks}(c)] are consistent with the full-space threshold shift $\lambda_s^{\mathrm{full}} - \lambda_c$ vanishing as $1/N_v$ near the 1D curve $\lambda_s - \lambda_c$. Heuristically, decomposing $\ln\|w\| = \ln|x| + \tfrac{1}{2}\ln(1 + \|\eta\|^2)$ motivates $\mathcal{O}(1/N_v)$ scaling whenever the stationary angular distribution keeps $\eta = w_\perp / x$ well controlled (so $\frac{\mathrm{d}}{\mathrm{d}t}\E[\ln(1 + \|\eta\|^2)] = 0$ cancels the $\mathcal{O}(\kappa N_v)$ radial scattering drift against transverse damping, leaving an $\mathcal{O}(\kappa) = \mathcal{O}(1/N_v)$ residual on $\ln|x|$). Because $\ln|x|$ is singular at $x = 0$ and the angular contribution $\kappa V_{tu}\E\|\eta\|^2$ is of the same $\mathcal{O}(1/N_v)$ order as $\kappa V_{uu}$, this heuristic does not prove equality of the asymptotic $1/N_v$ prefactor to the 1D coefficient $V_{uu}/2$, and the finite-size points in Fig.~\ref{fig:app-be-checks}(c) leave room within uncertainties for a small $\mathcal{O}(1/N_v)$ angular correction.

\FloatBarrier
\section{Conclusions}\label{sec:discussion}

We have analyzed how the sampling fluctuations of the three standard data-restarted CD--1 estimators---AS, NE, and BE---reshape the spectral mode-learning transition of centered Bernoulli--Bernoulli RBMs. Although replacing binary hidden states with their conditional expectations leaves the expected CD--1 update at fixed weights unchanged (preserving the deterministic threshold $\lambda_c = 1 + \rho_W$), it splits the stochastic dynamics at $W = 0$ into two distinct noise classes (Table~\ref{tab:estimators}), determined by whether the weight increment retains an additive noise floor at $W = 0$. Separately, we showed that near $W = 0$ with zero biases the expected CD--1 weight drift and the maximum-likelihood gradient agree through cubic order, with an $\mathcal{O}(\|W\|^5)$ difference (Appendix~\ref{app:cd1-ml}), so the entire Landau expansion governing onset coincides with maximum-likelihood ascent; moreover, exact $12 \times 6$ checks at trained weights show that the drift discrepancy $\|F^W_{\mathrm{CD}k} - F^W_{\mathrm{ML}}\|_F$ remains small under CD--1 and drops by roughly an order of magnitude after one additional Gibbs step (CD--2).

When an additive noise term remains at $W = 0$ (AS and NE), cubic restoring forces regularize critical slowing down into a finite static inverse-variance scale $\propto \kappa^{1/2}$ and smear the bifurcation into a smooth crossover of half-width $\propto (N_h \kappa)^{1/2}$, accompanied by a fluctuation-induced sub-threshold tail (while Eq.~\eqref{eq:lambda-T} isolates the transverse contribution within the cubic/Hartree closure, and the much smaller empirical center shift is sensitive to the fitting window, especially under NE). Within this additive class, conditioning the final hidden state (NE) obeys $\Gamma_{\mathrm{NE}} \preceq \Gamma_{\mathrm{AS}}$ without changing the mean drift, giving a dynamical justification for Ref.~\cite{Hinton2012}'s recommendation to use conditional probabilities in the negative phase: because $\Gamma_0^{\mathrm{NE}} / \Gamma_0^{\mathrm{AS}} = \lambda_u / (\lambda_u + 1) \approx 1/2$ near threshold, switching from AS to NE acts roughly like doubling the minibatch size $B$. Conversely, conditioning both hidden endpoints (BE) on centered $\pm 1$ units with zero hidden bias eliminates additive noise at $W = 0$, making the unlearned state an absorbing invariant manifold; multiplicative fluctuations then generate a negative It\^o drift that keeps $W = 0$ locally stable up to a sharp delayed threshold---$\lambda_s = \lambda_c + \kappa V_{uu}(\lambda_s)/2$ in the 1D projection (within $0.0014$ of the full-space threshold $\lambda_s^{\mathrm{full}}$ at $B = 4$ and sub-grid for $B \ge 6$, while transverse angular diffusion modifies $\lambda_s^{\mathrm{full}}$ at $B \le 3$)---with the reduced scalar normal form yielding a generalized-Gamma amplitude distribution that tracks the full-network crossover shape above onset.

Equilibrium checks on the $12 \times 6$ benchmark (Figs.~\ref{fig:kl-comparison}--\ref{fig:kl-phase} and Appendix~\ref{app:protocol}) confirm that $\ell_{\mathrm{eq}}$ closely tracks $\ell$ (median $|\ell - \ell_{\mathrm{eq}}| \le 0.006$, with the largest AS/NE discrepancies below threshold at $B = 1$), verifying that $\ell$ captures genuine equilibrium spike correlations. At the same time, the equilibrium KL divergence on this $12 \times 6$ frozen-bias benchmark reveals a nuanced descriptive ranking of sample means: at weak noise below and immediately above $\lambda_s^{\mathrm{full}}$, fluctuation-assisted spike alignment allows AS and NE to briefly achieve lower $D_{\mathrm{KL}}(\pdata \| p_\Theta)$ than BE, whereas at stronger noise transverse corruption degrades $p_\Theta$ below uniform ($\eta_{\mathrm{KL}} < 0$), and once well into the learned phase ($\lambda_u \ge \lambda_s^{\mathrm{full}} + 0.05$) BE achieves the lowest mean $D_{\mathrm{KL}}$ across $>99\%$ of grid points.

Tracking $N_v$ and $N_h$ shows that layer sizes enter through $N_h \kappa$ and $N_v \kappa$ (except for the BE threshold shift, which scales with $\kappa$ alone). Scaling $B \propto \epsilon N_v$ to hold $\kappa N_v$ fixed alongside $\lambda_u$, $\psi = N_h/N_v$, and $\rho_W$ \cite{SaadSolla1995PRL,SaadSolla1995PRE,BiehlSchwarze1995,BenArousGheissariJagannath2022} drives the stationary learnability profiles toward size-independent curves (with shrinking finite-size residuals across $12 \times 6$ to $96 \times 48$): along this path (for $\kappa N_v < \rho_W$), direct linearized measurements across $N_v = 12\text{--}96$ (motivated heuristically by stationary angular control in Sec.~\ref{sec:be-phase}) are consistent with the full-space BE shift $\lambda_s^{\mathrm{full}} - \lambda_c$ vanishing as $1/N_v$ (up to a possible $\mathcal{O}(1/N_v)$ angular prefactor correction), whereas AS and NE retain a finite crossover width set by $\psi \kappa N_v$. These results place data-restarted CD--1 within the broader physics of online learning \cite{BiehlMietzner1993,Biehl1994} and stochastic collapse in SGD \cite{ChenKuninYamamuraGanguli2023,Ziyin2024,ZiyinLiUeda2025,ParkLuciniAarts2025,SclocchiGeigerWyart2023}, demonstrating how an estimator choice alone switches between noise-rounded and noise-shifted transitions at fixed deterministic drift.

\paragraph{Limitations and practical guidelines.}
Our analysis relies on four modeling choices: (i)~a single spike mode with online draws from $\pdata$ and data-restarted CD--1 (finite-sample generalization and persistent chains \cite{Tieleman2008,BerglundRaiko2014}, which introduce particle history across updates, remain open); (ii)~centered $\pm 1$ units with frozen zero biases (Appendix~\ref{app:robustness} confirms that trained biases preserve the weight-noise dichotomy on centered units via the invariant $W = c = 0$ submanifold under BE, even though fluctuating visible biases degrade BE's equilibrium KL when unregularized, whereas uncentered $\{0,1\}$ units restore additive weight noise under BE); (iii)~sampled visible reconstructions $v^1$; and (iv)~network sizes up to $96 \times 48$ at $\rho_W = 0.20$ (with $\rho_W = 0.05$ checked in Appendix~\ref{app:robustness}).

Each approximation likewise carries an explicit validity window: the cubic transverse dressing $\lambda_T(\kappa)$ of AS and NE requires small transverse local-field variance $N_v \kappa \Gamma_t / (2|\mu_t|) \ll 1$ ($\kappa \le 10^{-3}$, where this proxy is $\le 0.055$ here); the 1D projected BE threshold $\lambda_s$ agrees with $\lambda_s^{\mathrm{full}}$ within $0.0014$ at $B = 4$ and sub-grid for $B \ge 6$; and local stability of $W = 0$ under BE at isotropy is guaranteed by $\kappa(N_v - 1) < \rho_W$ and strictly violated once $\kappa(N_v - 5 + 4/N_v) > \rho_W$, beyond which transverse norm growth turns BE effectively additive (as confirmed directly at $N_v = 96, B = 8$). Practically, this implies two scaling rules: keep $\kappa N_v$ modest ($B \propto \epsilon N_v$) across both classes to limit transverse loading, and when using centered BE, ensure $\kappa(N_v - 1) < \rho_W$---a stringent bound for wide layers with weak weight decay.

\section*{Acknowledgments}

The author acknowledges useful discussions with Roberto Andre Kraenkel, Renato Mendes Coutinho, Gabriel Vinicius Vian and Denise Stefania Cammarota. 
S.N.J. also acknowledges financial support from the Coordena\c{c}\~ao de
Aperfei\c{c}oamento de Pessoal de N\'ivel Superior--Brasil (CAPES),
Finance Code 001, Grant No.~88887.142182/2025-00.

\bigskip

\textit{Declaration of generative-AI use.---}
In preparing this manuscript the author used Claude Code with Claude Opus 5 and Claude Opus 5.5 (Anthropic), Gemini 4 Argon and Gemini 4 Neon (Google) and GPT 6.2 Astra (OpenAI) for language and structural
revision, for literature organization, and for assistance with the
\LaTeX{} and with the numerical implementation, including the code that
produces the figures. The author takes full responsibility for the scientific
content and the final form of the manuscript.

\section*{Data and Code Availability}

The simulation, enumeration, analysis, and plotting code and the corresponding data are available in the \texttt{cd1-rbm-noise} release archived on Zenodo (version 1.0.0)~\cite{NatzukaJunior2026CD1Noise} at \url{https://doi.org/10.5281/zenodo.24686500}. The release includes 148 core simulation files in \texttt{data/archive/} and 50 supplementary analysis files in \texttt{data/analyses/}. The command \texttt{python reproduce.py paper} regenerates all 19 figures from these archives on a CPU and writes the numerical checks, a report of selected values, and a manifest of the inputs and figure files.

\appendix

\section{Agreement of CD--1 and Maximum-Likelihood Drifts through Cubic Order, with an \texorpdfstring{$\mathcal{O}(\|W\|^5)$}{O(||W||\textasciicircum 5)} Difference}\label{app:cd1-ml}

In this appendix, we prove that near the unlearned state $W = 0$ (at $b = c = 0$), the expected CD--1 weight drift $F^W_{\mathrm{CD}}(W)$ of Eq.~\eqref{eq:raw-drift} and the regularized maximum-likelihood gradient $F^W_{\mathrm{ML}}(W) = \partial_W \mathcal{L} - \rho_W W$ of Eq.~\eqref{eq:exact-gradient} agree through cubic order, with an $\mathcal{O}(\|W\|^5)$ difference. Subtracting Eq.~\eqref{eq:exact-gradient} from Eq.~\eqref{eq:raw-drift} cancels both the positive phase and weight decay, leaving
\begin{equation}
    F^W_{\mathrm{CD},\,ia} - F^W_{\mathrm{ML},\,ia} = \E_{v \sim p_\Theta}\!\big[v_i \tanh(w_a \cdot v)\big] - \E_{v \sim \pone}\!\big[v_i \tanh(w_a \cdot v)\big].
    \label{eq:app-cd-ml-diff}
\end{equation}
Expanding $\tanh(w_a \cdot v) = w_a \cdot v - \frac{1}{3}(w_a \cdot v)^3 + \mathcal{O}(W^5)$ gives two leading contributions:
\begin{equation}
\begin{split}
    F^W_{\mathrm{CD},\,ia} - F^W_{\mathrm{ML},\,ia} = {}& \sum_{j=1}^{N_v} \big(C^{\mathrm{eq}}_{ij} - C^{(1)}_{ij}\big) W_{ja} \\
    & - \frac{1}{3}\sum_{j,k,l=1}^{N_v} W_{ja} W_{ka} W_{la}\Big(\E_{p_\Theta}[v_i v_j v_k v_l] - \E_{\pone}[v_i v_j v_k v_l]\Big) + \mathcal{O}(W^5),
\end{split}
    \label{eq:app-cd-ml-sums}
\end{equation}
where $C^{\mathrm{eq}}_{ij} = \E_{p_\Theta}[v_i v_j]$. For the equilibrium visible marginal~\eqref{eq:visible-marginal} at $b = c = 0$,
\begin{equation}
    p_\Theta(v) \propto \prod_{a=1}^{N_h} \cosh(w_a \cdot v) = \exp\!\left(\frac{1}{2}\sum_{i \neq j} (W W^{\mathsf T})_{ij}\,v_i v_j + \mathcal{O}(W^4)\right),
\end{equation}
which is a high-temperature Ising distribution with effective pairwise couplings $J_{ij} = (W W^{\mathsf T})_{ij}$ ($i \neq j$). Its pairwise covariance therefore satisfies $C^{\mathrm{eq}}_{ij} = \delta_{ij} + (1 - \delta_{ij})(W W^{\mathsf T})_{ij} + \mathcal{O}(W^4)$, identical to the one-step expansion $C^{(1)}_{ij}$ in Eq.~\eqref{eq:C1-expansion} through $\mathcal{O}(W^2)$. Consequently, $C^{\mathrm{eq}} - C^{(1)} = \mathcal{O}(W^4)$, so the first sum in Eq.~\eqref{eq:app-cd-ml-sums} is $\mathcal{O}(W^5)$. In the second sum of Eq.~\eqref{eq:app-cd-ml-sums}, both $p_\Theta$ and $\pone$ reduce to the uniform spin distribution at $W = 0$ with $\mathcal{O}(W^2)$ corrections, so $\E_{p_\Theta}[v_i v_j v_k v_l] - \E_{\pone}[v_i v_j v_k v_l] = \mathcal{O}(W^2)$; multiplying by $W^3$ again yields $\mathcal{O}(W^5)$. Hence $F^W_{\mathrm{CD}}(W) - F^W_{\mathrm{ML}}(W) = \mathcal{O}(\|W\|^5)$, so every linear and cubic Landau coefficient in Secs.~\ref{sec:benchmark}--\ref{sec:multiplicative} is identical to maximum-likelihood ascent.

\begin{figure}[t]
\centering
\includegraphics[width=0.92\textwidth]{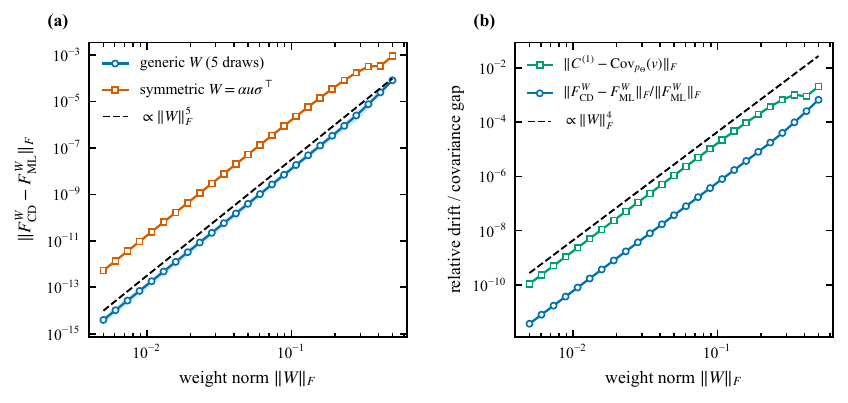}
\caption{Enumeration test of $F^W_{\mathrm{CD}} - F^W_{\mathrm{ML}} = \mathcal{O}(\|W\|^5)$ on the $12 \times 6$ machine ($\lambda_u = 1.22$, $\rho_W = 0.20$). (a)~Frobenius norm $\|F^W_{\mathrm{CD}} - F^W_{\mathrm{ML}}\|_F$ [Eqs.~\eqref{eq:exact-gradient} and~\eqref{eq:raw-drift}] against $\|W\|_F$ for generic random weight matrices (mean $\pm$ s.d.\ over $5$ draws, blue circles; small-$W$ log-log slope $5.000$) and the symmetric spike configuration $W = \alpha u \sigma^{\mathsf T}$ (orange squares; slope $4.995$), compared with $\|W\|_F^5$ (dashed). (b)~Visible covariance discrepancy $\|C^{(1)} - \Cov_{p_\Theta}(v)\|_F$ [Eqs.~\eqref{eq:visible-marginal} and~\eqref{eq:C1-expansion}] (green squares; slope $3.996$) and relative drift discrepancy $\|F^W_{\mathrm{CD}} - F^W_{\mathrm{ML}}\|_F / \|F^W_{\mathrm{ML}}\|_F$ (blue circles), both scaling as $\|W\|_F^4$ (dashed).}
\label{fig:cd1-ml}
\end{figure}

Figure~\ref{fig:cd1-ml} confirms this scaling directly by $2^{12}$-state enumeration on the $12 \times 6$ machine: $\|F^W_{\mathrm{CD}} - F^W_{\mathrm{ML}}\|_F$ follows $\|W\|_F^5$ cleanly over two decades (fitted slopes $5.000$ for generic $W$ and $4.995$ for symmetric spike weights), while $\|C^{(1)} - \Cov_{p_\Theta}(v)\|_F$ scales as $\|W\|_F^4$ (slope $3.996$).

\begin{figure}[t]
\centering
\includegraphics[width=0.94\textwidth]{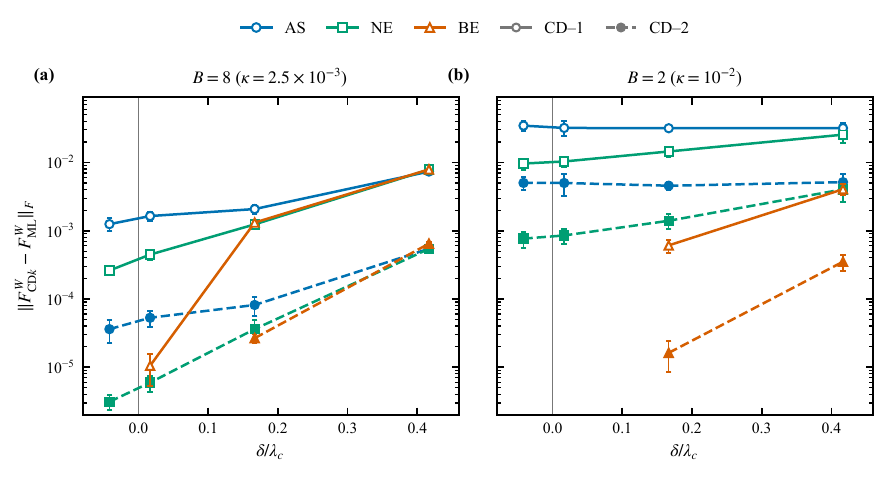}
\caption{Exact enumeration of the drift discrepancy $\|F^W_{\mathrm{CD}k} - F^W_{\mathrm{ML}}\|_F$ [Eqs.~\eqref{eq:exact-gradient}, \eqref{eq:raw-drift}, and~\eqref{eq:app-cd-ml-diff}] at trained $12 \times 6$ weights for CD--1 ($k = 1$, solid lines, open symbols) and CD--2 ($k = 2$, dashed lines, filled symbols) across four mode strengths ($\lambda_u = 1.15, 1.22, 1.40, 1.70$; $16$ independent machines per point, $\epsilon = 0.02$, $\rho_W = 0.20$; error bars: standard errors). (a)~$B = 8$ ($\kappa = 2.5 \times 10^{-3}$). (b)~$B = 2$ ($\kappa = 10^{-2}$). Sub-threshold BE points have $W \approx 0$ (zero discrepancy) and do not appear on the log scale.}
\label{fig:cd1-cd2-trained}
\end{figure}

To check CD--1 truncation bias away from $W = 0$, Fig.~\ref{fig:cd1-cd2-trained} evaluates the same drift discrepancy $\|F^W_{\mathrm{CD}k} - F^W_{\mathrm{ML}}\|_F$ at representative trained $12 \times 6$ weights on both sides of onset for one Gibbs step (CD--1) and two Gibbs steps (CD--2). At $B = 8$, the CD--1 drift discrepancy stays below $8 \times 10^{-3}$ across all three estimators and mode strengths (below $1\%$ of the negative-phase correlation norm), and even at strong noise ($B = 2$) it stays at most a few hundredths. Adding a single extra Gibbs step (CD--2) drops $\|F^W_{\mathrm{CD}k} - F^W_{\mathrm{ML}}\|_F$ by roughly an order of magnitude across every estimator and noise level, confirming that the data-restarted Gibbs chain mixes rapidly across the tested $12 \times 6$ regime.

\section{Complete Covariance Blocks}\label{app:blocks}

This appendix lists the five covariance blocks of the single-path update that complement the weight--weight block of Eq.~\eqref{eq:cov-WW}. Every component of the raw increment $g$ of Eq.~\eqref{eq:increments} is a difference between a positive-phase and a negative-phase term, so the four-term expansion of Eq.~\eqref{eq:four-terms} applies to every pair of components. Taking the conditional expectation over the final hidden state $h^1$ given $v^1$ and, where appropriate, over $v^1$ given $h^0$, using the conditional moments of Eqs.~\eqref{eq:cond-h}, \eqref{eq:cond-v}, and~\eqref{eq:cond-moments}, and abbreviating $\E_0 \equiv \E_{v \sim \pdata}$ and $\E_1 \equiv \E_{v \sim \pone}$, we obtain for the sampled (AS) path
\begin{align}
    \Gamma^{Wb}_{ia, j} &= \E_0\qty[v_i v_j t_a(v)] + \E_1\qty[v_i v_j t_a(v)] \nonumber \\
    &\quad - \E_\Xi\qty[v_i^0 h_a^0\, \tau_j(h^0)] - \E_\Xi\qty[v_j^0 v_i^1\, t_a(v^1)] - G^W_{ia} G^b_j, \label{eq:app-cov-Wb} \\
    \Gamma^{Wc}_{ia, d} &= \E_0\qty[v_i H_{ad}(v)] + \E_1\qty[v_i H_{ad}(v)] \nonumber \\
    &\quad - \E_\Xi\qty[v_i^0 h_a^0\, t_d(v^1)] - \E_\Xi\qty[h_d^0 v_i^1\, t_a(v^1)] - G^W_{ia} G^c_d, \label{eq:app-cov-Wc} \\
    \Gamma^{bb}_{ij} &= \E_0\qty[v_i v_j] + \E_1\qty[v_i v_j] - \E_\Xi\qty[v_i^0\, \tau_j(h^0)] - \E_\Xi\qty[v_j^0\, \tau_i(h^0)] - G^b_i G^b_j, \label{eq:app-cov-bb} \\
    \Gamma^{bc}_{i, a} &= \E_0\qty[v_i t_a(v)] + \E_1\qty[v_i t_a(v)] - \E_\Xi\qty[v_i^0\, t_a(v^1)] - \E_\Xi\qty[h_a^0\, \tau_i(h^0)] - G^b_i G^c_a, \label{eq:app-cov-bc} \\
    \Gamma^{cc}_{ad} &= \E_0\qty[H_{ad}(v)] + \E_1\qty[H_{ad}(v)] - \E_\Xi\qty[h_a^0\, t_d(v^1)] - \E_\Xi\qty[h_d^0\, t_a(v^1)] - G^c_a G^c_d, \label{eq:app-cov-cc}
\end{align}
where $\E_\Xi$ denotes an average under the three-stage distribution of Eq.~\eqref{eq:three-stage}. The remaining blocks follow by symmetry: $\Gamma^{bW} = (\Gamma^{Wb})^{\mathsf T}$, $\Gamma^{cW} = (\Gamma^{Wc})^{\mathsf T}$, and $\Gamma^{cb} = (\Gamma^{bc})^{\mathsf T}$.

For the mean-field estimators of Eq.~\eqref{eq:estimator-variants}, the same expansion holds with the substituted hidden states. Under NE, $H_{ad}(v)$ is replaced by $t_a(v) t_d(v)$ in the $\E_1$ terms, while the cross-phase terms are unchanged because $\E[h^1 \mid v^1] = t(v^1)$. Under BE, $H_{ad}(v)$ is replaced by $t_a(v) t_d(v)$ in both the $\E_0$ and the $\E_1$ terms, and $h^0_a$ is replaced by $t_a(v^0)$ in the $\E_\Xi$ terms. All other terms, and the whole block $\Gamma^{bb}$, are common to the three estimators.

Every entry of $\Gamma$ is thus a finite sum over at most three chain states, and the $\E_\Xi$ terms factorize through the intermediate hidden layer: each is a sum over the $2^{N_h}$ configurations of $h^0$ of a product of a sum over $v^0$, weighted by $\pdata(v^0)\, p_\Theta(h^0 \mid v^0)$, and a sum over $v^1$, weighted by $p_\Theta(v^1 \mid h^0)$. Evaluating the full covariance therefore costs $\mathcal{O}(2^{N_v} 2^{N_h})$ operations, up to polynomial factors, which makes complete enumeration feasible on the $12 \times 6$ machine to check the analytical coefficients of Secs.~\ref{sec:theory}--\ref{sec:multiplicative} (Appendix~\ref{app:protocol}).

\section{Moments of the Latent-Spike Data}\label{app:moments}

\subsection{Fourth Moment Along the Spike Mode}

For the latent-spike data distribution of Section~\ref{sec:data-model}, expanding $\mu_4 = \E_{v \sim \pdata}[X(v)^4]$ with $X(v)$ from Eq.~\eqref{eq:X-def} gives
\begin{equation}
    \mu_4 = \frac{1}{N_v^2} \sum_{i,j,k,l=1}^{N_v} \E\qty[v_i v_j v_k v_l].
    \label{eq:app-mu4-sum}
\end{equation}
Because $v_i^2 = 1$ and distinct visible units factorize conditioned on $s \in \{-1, +1\}$ with $\E[v_i \mid s] = s m_0$, the expectation $\E[v_i v_j v_k v_l]$ depends only on the index coincidence class of $(i, j, k, l)$. Partitioning the $N_v^4$ terms of Eq.~\eqref{eq:app-mu4-sum} into the five coincidence classes gives:
\begin{itemize}
    \item $N_v$ terms with all four indices equal ($i = j = k = l$), where $v_i^4 = 1$;
    \item $3N_v(N_v - 1)$ terms with two distinct pairs ($i = j \neq k = l$ and permutations), where $v_i^2 v_k^2 = 1$;
    \item $4N_v(N_v - 1)$ terms with three indices equal and one distinct ($i = j = k \neq l$ and permutations), where $\E[v_i^3 v_l] = m_0^2$;
    \item $6N_v(N_v - 1)(N_v - 2)$ terms with one pair and two distinct indices ($i = j$ with $i, k, l$ distinct, and permutations), where $\E[v_i^2 v_k v_l] = m_0^2$;
    \item $N_v(N_v - 1)(N_v - 2)(N_v - 3)$ terms with all four indices distinct, where $\E_s[(s m_0)^4] = m_0^4$.
\end{itemize}
Summing these five contributions gives
\begin{equation}
\begin{split}
    \sum_{i,j,k,l=1}^{N_v} \E\qty[v_i v_j v_k v_l] = {}& N_v + 3 N_v(N_v - 1) + 4 N_v(N_v - 1) m_0^2 \\
    & + 6 N_v(N_v - 1)(N_v - 2) m_0^2 \\
    & + N_v(N_v - 1)(N_v - 2)(N_v - 3) m_0^4,
\end{split}
\end{equation}
and dividing by $N_v^2$ yields Eq.~\eqref{eq:mu4} of the main text.

\subsection{Mixed Spike--Transverse Fourth Moment}

To evaluate $\E[X(v)^2 (e_\perp^{\mathsf T} v)^2]$ for any unit vector $e_\perp \perp u$ ($e_\perp^{\mathsf T} \mathbf{1} = 0, \|e_\perp\|^2 = 1$), we write $v_i = s m_0 + \xi_i$. Conditioned on $s$, the fluctuations $\xi_i$ are independent with zero mean, variance $\sigma^2 \equiv 1 - m_0^2 = \lambda_t$, and central moments and fourth cumulant
\begin{equation}
\begin{gathered}
    \E[\xi_i^2 \mid s] = \sigma^2, \qquad
    \E[\xi_i^3 \mid s] = -2 s m_0 \sigma^2, \qquad
    \E[\xi_i^4 \mid s] = \sigma^2(1 + 3m_0^2), \\
    c_4(\xi) \equiv \E[\xi_i^4 \mid s] - 3\sigma^4 = -2 + 8m_0^2 - 6m_0^4.
\end{gathered}
    \label{eq:app-xi-moments}
\end{equation}
Writing $X(v) = s m_0 \sqrt{N_v} + \xi_u$ and $e_\perp^{\mathsf T} v = \xi_\perp$ with $\xi_u \equiv u^{\mathsf T} \xi$ and $\xi_\perp \equiv e_\perp^{\mathsf T} \xi$, we expand
\begin{equation}
    \E\qty[X(v)^2 (e_\perp^{\mathsf T} v)^2 \mid s] = N_v m_0^2 \E[\xi_\perp^2 \mid s] + 2 s m_0 \sqrt{N_v}\,\E[\xi_u \xi_\perp^2 \mid s] + \E[\xi_u^2 \xi_\perp^2 \mid s].
    \label{eq:app-mixed-expansion}
\end{equation}
The three conditional expectations on the right-hand side evaluate to
\begin{equation}
\begin{gathered}
    \E[\xi_\perp^2 \mid s] = \sigma^2, \qquad
    \E[\xi_u \xi_\perp^2 \mid s] = \frac{1}{\sqrt{N_v}}\sum_{i=1}^{N_v} e_{\perp,i}^2 \E[\xi_i^3 \mid s] = -\frac{2s m_0 \sigma^2}{\sqrt{N_v}}, \\
    \E[\xi_u^2 \xi_\perp^2 \mid s] = \sigma^4 + \frac{c_4(\xi)}{N_v}.
\end{gathered}
\end{equation}
Substituting these relations into Eq.~\eqref{eq:app-mixed-expansion} and using $(N_v m_0^2 + \sigma^2)\sigma^2 = \lambda_u \lambda_t$ directly yields Eq.~\eqref{eq:x2y2} of the main text.

\subsection{Binomial Reduction in the Symmetric Configuration}

In the symmetric configuration $W = \alpha\, u \sigma^{\mathsf T}$, the projections $X^0$, $S^0 = \sigma^{\mathsf T} h^0$, and $X^1$ are determined by the counts $k_0 \in \{0, \dots, N_v\}$ of $+1$ spins in $v^0$, $j \in \{0, \dots, N_h\}$ of hidden units with $\sigma_a h^0_a = +1$, and $k_1 \in \{0, \dots, N_v\}$ of $+1$ spins in $v^1$:
\begin{equation}
    X^0(k_0) = \frac{2k_0 - N_v}{\sqrt{N_v}}, \qquad
    S^0(j) = 2j - N_h, \qquad
    X^1(k_1) = \frac{2k_1 - N_v}{\sqrt{N_v}}.
\end{equation}
Writing the binomial distribution as $\Binom(k \mid N, p) = \binom{N}{k} p^k (1 - p)^{N - k}$, the transition probabilities of the Markov chain $k_0 \to j \to k_1$ and the resulting one-step marginal $P^{(1)}(k_1)$ are
\begin{align}
    P_0(k_0) &= \frac{1}{2}\Binom\!\left(k_0 \,\Big|\, N_v, \frac{1 + m_0}{2}\right) + \frac{1}{2}\Binom\!\left(k_0 \,\Big|\, N_v, \frac{1 - m_0}{2}\right), \nonumber \\
    P_h(j \mid k_0) &= \Binom\!\left(j \,\Big|\, N_h, \frac{1 + \tanh(\alpha X^0(k_0))}{2}\right), \\
    P_1(k_1 \mid j) &= \Binom\!\left(k_1 \,\Big|\, N_v, \frac{1 + \tanh(\alpha S^0(j) / \sqrt{N_v})}{2}\right), \nonumber \\
    P^{(1)}(k_1) &= \sum_{k_0=0}^{N_v} \sum_{j=0}^{N_h} P_0(k_0)\, P_h(j \mid k_0)\, P_1(k_1 \mid j). \nonumber
\end{align}
The amplitude drift~\eqref{eq:branch-drift} then evaluates to the finite sum
\begin{equation}
\begin{split}
    \phi(\alpha) = {}& \sum_{k_0=0}^{N_v} P_0(k_0)\, X^0(k_0)\tanh\!\big(\alpha X^0(k_0)\big) \\
    & - \sum_{k_1=0}^{N_v} P^{(1)}(k_1)\, X^1(k_1)\tanh\!\big(\alpha X^1(k_1)\big) - \rho_W \alpha.
\end{split}
\end{equation}

\section{The Cubic Drift Couplings}\label{app:couplings}

\subsection{Third-Order Weight Drift}

Expanding $t_a(v) = \tanh(w_a \cdot v)$ to third order in Eq.~\eqref{eq:raw-drift} at $b = c = 0$,
\begin{equation}
    t_a(v) = w_a \cdot v - \frac{1}{3}(w_a \cdot v)^3 + \mathcal{O}(W^5),
\end{equation}
gives the weight drift expansion
\begin{align}
    F^W_{ia} &= \sum_{j=1}^{N_v} \left(C^0_{ij} - C^{(1)}_{ij} - \rho_W \delta_{ij}\right) W_{ja} \nonumber \\
    &\quad - \frac{1}{3}\E_{v \sim \pdata}\!\left[v_i (w_a \cdot v)^3\right] + \frac{1}{3}\E_{v \sim \pone}\!\left[v_i (w_a \cdot v)^3\right] + \mathcal{O}(W^5).
    \label{eq:app-FW-expansion}
\end{align}
Substituting the $\mathcal{O}(W^2)$ piece of $C^{(1)}_{ij}$ from Eq.~\eqref{eq:C1-expansion} into the first line of Eq.~\eqref{eq:app-FW-expansion} contributes
\begin{equation}
    -\sum_{j=1}^{N_v} (1 - \delta_{ij}) \sum_{b=1}^{N_h} W_{ib} W_{jb} W_{ja} = -\sum_{b=1}^{N_h} (w_a \cdot w_b) W_{ib} + \sum_{b=1}^{N_h} W_{ib}^2 W_{ia}.
    \label{eq:app-C1-cubic}
\end{equation}
In the second line of Eq.~\eqref{eq:app-FW-expansion}, the negative-phase cubic expectation can be evaluated at $W = 0$, where the uniform spin fourth moment is
\begin{equation}
    \E[v_i v_j v_k v_l]\Big|_{W=0} = \delta_{ij}\delta_{kl} + \delta_{ik}\delta_{jl} + \delta_{il}\delta_{jk} - 2\delta_{ijkl},
\end{equation}
which yields
\begin{equation}
    \frac{1}{3}\E_{v \sim \pone}\!\left[v_i (w_a \cdot v)^3\right]\Big|_{W=0} = \|w_a\|^2 W_{ia} - \frac{2}{3} W_{ia}^3.
    \label{eq:app-pone-fourth}
\end{equation}
Adding Eqs.~\eqref{eq:app-C1-cubic} and~\eqref{eq:app-pone-fourth}, the $b = a$ terms $\mp \|w_a\|^2 W_{ia}$ cancel and $+W_{ia}^3 - \frac{2}{3}W_{ia}^3 = \frac{1}{3}W_{ia}^3$, yielding Eq.~\eqref{eq:F-cubic-tensor} of the main text.

\subsection{Projection onto the Spike Mode}

To project the third-order drift onto the spike mode, we substitute $w_a = x_a u + w_{\perp, a}$ into $F^{(3)}_{u,a} = \sum_{i=1}^{N_v} u_i F^{W,(3)}_{ia}$ of Eq.~\eqref{eq:F-cubic-tensor} and average over an isotropic (reflection- and rotation-invariant) transverse distribution at fixed $\|w_{\perp, a}\|$ at order $x^3$ and $x \|w_\perp\|^2$. In the positive-phase term, expanding $w_a \cdot v = x_a X(v) + w_{\perp, a}^{\mathsf T} v$ causes terms odd in $w_{\perp, a}$ to vanish by transverse reflection symmetry $w_{\perp, a} \to -w_{\perp, a}$, while averaging over an orthonormal basis of the transverse subspace yields $\langle (w_{\perp, a}^{\mathsf T} v)^2 \rangle_\perp = \|w_{\perp, a}\|^2 \|(I_{N_v} - u u^{\mathsf T}) v\|^2 / (N_v - 1)$. Taking the data expectation and using visible-coordinate permutation symmetry of $\pdata$ replaces $\E[X(v)^2\|(I_{N_v} - u u^{\mathsf T})v\|^2]/(N_v - 1)$ by $\E[X(v)^2(e_\perp^{\mathsf T} v)^2]$ for any transverse unit vector $e_\perp$, giving
\begin{equation}
    -\frac{1}{3}\E_{v \sim \pdata}\!\left[X(v)(w_a \cdot v)^3\right] \longrightarrow -\frac{\mu_4}{3} x_a^3 - x_a \|w_{\perp, a}\|^2 \E_{v \sim \pdata}\!\left[X(v)^2 (e_\perp^{\mathsf T} v)^2\right].
\end{equation}
In the self-column negative-phase term, using $u_i = 1/\sqrt{N_v}$, $\sum_i u_i^4 = 1/N_v$, and $\sum_i u_i^2 w_{\perp, ia}^2 = \|w_{\perp, a}\|^2 / N_v$ yields
\begin{equation}
    \frac{1}{3}\sum_{i=1}^{N_v} u_i (x_a u_i + w_{\perp, ia})^3 \longrightarrow \frac{1}{3N_v} x_a^3 + \frac{1}{N_v} x_a \|w_{\perp, a}\|^2.
\end{equation}
Finally, in the cross-column negative-phase sum ($b \neq a$), expanding the inner product and cubic overlap gives
\begin{equation}
\begin{gathered}
    w_a \cdot w_b = x_a x_b + w_{\perp, a}^{\mathsf T} w_{\perp, b}, \\
    \sum_{i=1}^{N_v} u_i W_{ib}^2 W_{ia} \longrightarrow \frac{1}{N_v} x_a \big(x_b^2 + \|w_{\perp, b}\|^2\big) + \frac{2}{N_v} x_b \big(w_{\perp, a}^{\mathsf T} w_{\perp, b}\big),
\end{gathered}
\end{equation}
so that the $b \neq a$ contribution becomes
\begin{equation}
    -\sum_{b \neq a}\left(1 - \frac{1}{N_v}\right) x_a x_b^2 + \frac{1}{N_v} x_a \sum_{b \neq a} \|w_{\perp, b}\|^2 - \sum_{b \neq a}\left(1 - \frac{2}{N_v}\right) x_b (w_{\perp, a}^{\mathsf T} w_{\perp, b}).
    \label{eq:app-cross-column}
\end{equation}
For uncorrelated transverse columns ($\langle w_{\perp, a}^{\mathsf T} w_{\perp, b} \rangle = 0$ for $b \neq a$), collecting the coefficients of these three contributions yields Eqs.~\eqref{eq:Fu-cubic}--\eqref{eq:cubic-couplings} of the main text.

\subsection{Gaussian Closure of the Transverse Drift}

Let $\zeta_a \equiv e_\perp^{\mathsf T} w_a$ for a transverse unit vector $e_\perp$, and let the components of $W$ be independent Gaussian variables, with variance $\sigma_x^2$ for every spike amplitude $x_b$ and $\sigma_\perp^2$ for every transverse entry. For a Gaussian state, the best linear approximation of a function $F(W)$ in $\zeta_a$ is $\langle \partial F / \partial \zeta_a \rangle\, \zeta_a$, which reproduces the contractions of Eq.~\eqref{eq:wick-contraction} for the spike drift. To apply this closure to the transverse projection $e_\perp^{\mathsf T} F^{W,(3)}_{\cdot a}$ of Eq.~\eqref{eq:F-cubic-tensor}, we use the Gaussian second moments for $v \in \{-1, +1\}^{N_v}$,
\begin{equation}
    \big\langle (w_a \cdot v)^2 \big\rangle = \sigma_x^2 X(v)^2 + \sigma_\perp^2 \big(N_v - X(v)^2\big), \qquad
    \big\langle W_{ib}^2 \big\rangle = \frac{\sigma_x^2}{N_v} + \sigma_\perp^2\left(1 - \frac{1}{N_v}\right).
\end{equation}
Contracting each piece of Eq.~\eqref{eq:F-cubic-tensor} in turn gives the positive-phase, self-column negative-phase, and cross-column ($b \neq a$, for each of the $N_h - 1$ columns) contributions to the linear coefficient of $\zeta_a$:
\begin{align}
    -\E_{v \sim \pdata}\!\left[(e_\perp^{\mathsf T} v)^2 \big\langle (w_a \cdot v)^2 \big\rangle\right] &= -(\sigma_x^2 - \sigma_\perp^2)\,\E_{v \sim \pdata}\!\left[X(v)^2 (e_\perp^{\mathsf T} v)^2\right] - N_v \lambda_t \sigma_\perp^2, \nonumber \\
    \frac{1}{3}\sum_{i=1}^{N_v} e_{\perp,i} W_{ia}^3 &\longrightarrow \sum_{i=1}^{N_v} e_{\perp,i}^2 \big\langle W_{ia}^2 \big\rangle = \frac{\sigma_x^2}{N_v} + \sigma_\perp^2 \left(1 - \frac{1}{N_v}\right), \\
    -(w_a \cdot w_b)(e_\perp^{\mathsf T} w_b) + \sum_{i=1}^{N_v} e_{\perp,i} W_{ib}^2 W_{ia} &\longrightarrow -\sigma_\perp^2 + \frac{\sigma_x^2}{N_v} + \sigma_\perp^2 \left(1 - \frac{1}{N_v}\right). \nonumber
\end{align}
Summing the cross-column contribution over the $N_h - 1$ columns $b \neq a$ and collecting coefficients with $\chi_1$ and $\chi_2$ of Eq.~\eqref{eq:cubic-couplings} yields the dressed transverse growth rate
\begin{equation}
    \tilde{\mu}_t = \mu_t + K\sigma_x^2 + \big(1 - N_v \lambda_t - K\big)\sigma_\perp^2,
\end{equation}
which rearranges directly into Eq.~\eqref{eq:mu-dressed}. Notably, the spike variance $\sigma_x^2$ enters the transverse rate with the same coupling $K$ that carries the transverse floor into the spike drift.

\section{Numerical Methods and Checks}\label{app:protocol}

\subsection{Simulation Protocol and Quantitative Verification}

\paragraph{Training protocol.}
All machines of a given estimator, minibatch size, and architecture are trained simultaneously on a GPU as a single vectorized batch (PyTorch~2.5.1, CUDA~12.1, NVIDIA RTX~2060, single precision). Visible and hidden biases are held at zero throughout, which is preserved along the noiseless trajectory by the spin-flip symmetry of $\pdata$ (Sec.~\ref{sec:data-model}). For each phase diagram, $16$ independent machines are trained at each of $73$ mode strengths $\lambda_u \in [1.02, 1.74]$ (uniform step $0.01$, placing $\lambda_c = 1.20$ on the grid) and $16$ minibatch sizes $B = 1, 2, 3, 4, 6, 8, 11, 16, 23, 32, 45, 64, 91, 128, 181, 256$ (successive ratios close to $\sqrt{2}$, apart from $B = 1$ to $2$).

Weights are initialized with independent normal entries of standard deviation $0.01$ and updated for $3 \times 10^4$ steps ($t = 600$ at $\epsilon = 0.02$). Observables are measured every $250$ steps over the final $10^4$ steps ($t \in [400, 600)$) and averaged first over time and then across the $16$ independent machines, whose independence provides valid standard errors regardless of temporal autocorrelation. At each measurement step, $\ell$ is evaluated via the variance-reduced estimator~\eqref{eq:ell-estimator} over $2048$ fresh draws of $(v^0, h^0)$, analytically integrating out the visible reconstruction $v^1$.

\paragraph{Phase-diagram smoothing.}
The phase diagrams of Figs.~\ref{fig:heatmaps-additive}, \ref{fig:kl-phase}, and~\ref{fig:phase-be}(a) apply a light Gaussian kernel smoothing to the $16$-machine grid means, with standard deviations of one grid step in $\lambda_u$ ($0.01$) and half an octave in $\kappa$ (truncated at two standard deviations and renormalized at grid borders), followed by bilinear interpolation in $(\delta/\lambda_c, \log\kappa)$. The kernel width in $\lambda_u$ is half the narrowest crossover half-width ($0.020$, under NE at $\kappa = 7.8 \times 10^{-5}$). Outside the unlearned BE region, smoothing alters $93\%$ of grid values by less than two standard errors (median shift below $0.004$ in $\ell$); inside the BE gap $\lambda_c < \lambda_u \le \lambda_s(\kappa)$, smoothed $\ell$ stays below $0.014$. All horizontal cuts [Figs.~\ref{fig:curves-additive}, \ref{fig:kl-comparison}, and~\ref{fig:phase-be}(b--e)] and quoted numbers use unsmoothed means.

\paragraph{Analytical benchmarks and BE Lyapunov protocol.}
The deterministic benchmark $\ell_{\text{mean}}$ of Eq.~\eqref{eq:ell-mean} is evaluated without sampling by solving $\phi(\alpha_\star) = 0$ via the binomial sums in Appendix~\ref{app:moments}. The additive and BE truncations $\ell_{\text{trunc}}$ [Eq.~\eqref{eq:ell-as-ne-theory}] and $\ell_{\text{trunc}}^{\text{BE}}$ [Eq.~\eqref{eq:ell-be-theory}] evaluate all couplings and noise variances at each $\lambda_u$, except for the phase-diagram reference curves $\lambda_T(\kappa) \pm \sqrt{\Lambda_{\text{H}} T_u}$ in Figs.~\ref{fig:heatmaps-additive} and~\ref{fig:kl-phase}, which fix the couplings at $\lambda_c$. To measure BE Lyapunov exponents in Fig.~\ref{fig:lyapunov}, $64$ machines per point are initialized in double precision with weight standard deviation $10^{-6}$ and evolved for $4000$ steps, fitting $\gamma$ linearly to $\langle \ln P_u \rangle / 2$ over $t \in [10, 80]$. Projected control runs with $W = u x^{\mathsf T}$ at $B = 1, 2, 4$ follow Eq.~\eqref{eq:lyapunov} within $2.3$ standard errors, whereas unprojected runs initialized on $u$ reproduce the transverse deviations of Fig.~\ref{fig:lyapunov}.

\paragraph{Enumeration and quantitative verification.}
Complete enumeration over the hidden layer on the $12 \times 6$ machine (Appendix~\ref{app:blocks}) reproduces $\Gamma^{WW}(0)$ [Eq.~\eqref{eq:Gamma0-Gammat}] to machine precision, and central finite differences of the enumerated drift and covariance converge quadratically to every perturbative coefficient: the cubic couplings~\eqref{eq:cubic-couplings}, $V_{uu}$ and $V_{tu}$ [Eqs.~\eqref{eq:v2} and~\eqref{eq:be-eta}], the dressed transverse rate~\eqref{eq:mu-dressed}, and the BE renormalization bracket~\eqref{eq:be-renorm}. On the $12 \times 6$ benchmark ($\lambda_u = 1.22$, with $K$ and $\Lambda_3/\Lambda_{\mathrm{H}}$ evaluated at $\lambda_c = 1.20$), these reference constants evaluate to $K = -0.45$, $\Lambda_3 / \Lambda_{\mathrm{H}} = 0.70$, $V_{uu} = 4.385$ (reconstruction part $1.833$), $V_{tu} = 1.797$, and $4.630$ vs.\ $4.634$ for the BE renormalization bracket (analytic vs.\ finite differences); replica-bootstrapped log-log slopes of $|\delta_{\mathrm{eff}}|$ in Fig.~\ref{fig:floor}(b) over $\kappa \le 5 \times 10^{-3}$ are $0.513 \pm 0.007$ (AS) and $0.486 \pm 0.010$ (NE). For the deterministic symmetric branch $W = \alpha_\star u \sigma^{\mathsf T}$ of Sec.~\ref{sec:mean-learnability}, central finite differences of the exact enumerated $12 \times 6$ CD--1 drift confirm that all $72$ Jacobian eigenvalues are strictly real and negative above $\lambda_c$ ($\max \mathrm{Re} = -0.0059$, $-0.020$, and $-0.037$ at $\lambda_u = 1.25, 1.40, 1.70$), and generic off-branch initializations drive $P_t \to 0$ rapidly to machine precision while column-magnitude differences relax more slowly along the cubic anisotropy modes toward $\alpha_\star$.

\begin{figure}[t]
\centering
\includegraphics[width=0.98\textwidth]{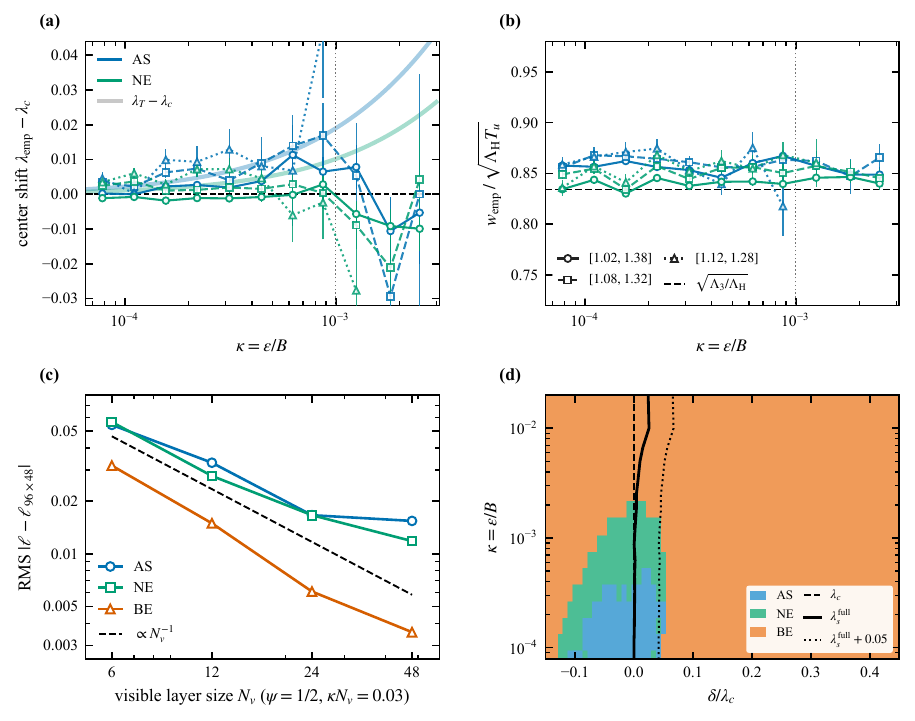}
\caption{Quantitative checks for additive-noise crossover fits, finite-size collapse, and equilibrium KL ranking ($12 \times 6$ except~(c); $\epsilon = 0.02$, $\rho_W = 0.20$). (a,b)~Sensitivity of the weighted three-parameter Hartree fit $P_u(\lambda_u) = \frac{1}{2} s\big[(\lambda_u - \lambda_{\mathrm{emp}}) + \sqrt{(\lambda_u - \lambda_{\mathrm{emp}})^2 + 4 w_{\mathrm{emp}}^2}\big]$ across three mode-strength windows ($[1.02, 1.38]$, $[1.08, 1.32]$, $[1.12, 1.28]$) for AS and NE: (a)~empirical center shift $\lambda_{\mathrm{emp}} - \lambda_c$ vs.\ $\lambda_T(\kappa) - \lambda_c$ [Eq.~\eqref{eq:lambda-T}, pale solid curves], and (b)~normalized half-width $w_{\mathrm{emp}} / \sqrt{\Lambda_{\mathrm{H}} T_u}$ vs.\ $\sqrt{\Lambda_3/\Lambda_{\mathrm{H}}}$ (dashed); vertical dotted line marks $\kappa = 10^{-3}$. (c)~Finite-size collapse residuals $\mathrm{RMS}\,|\ell - \ell_{96 \times 48}|$ across the $25$ cut mode strengths at fixed $\psi = N_h/N_v = 1/2$ and $\kappa N_v = 0.03$ [Figs.~\ref{fig:sizes-additive}(g,h) and~\ref{fig:sizes-be}(d)]. (d)~Unsmoothed $73 \times 16$ descriptive sample-mean winner map colored by the estimator achieving the lowest mean equilibrium $D_{\mathrm{KL}}(\pdata \| p_\Theta)$ [Eq.~\eqref{eq:ell-eq-kl}], with $\lambda_c$ (dashed), $\lambda_s^{\mathrm{full}}$ (solid), and $\lambda_s^{\mathrm{full}} + 0.05$ (dotted).}
\label{fig:app-additive-kl-size}
\end{figure}

Figure~\ref{fig:app-additive-kl-size} collects the additive-crossover, finite-size, and equilibrium-KL diagnostics. In Figs.~\ref{fig:app-additive-kl-size}(a,b), fitting unsmoothed $P_u(\lambda_u)$ with weights $1/\mathrm{s.e.}^2$ and free asymptotic slope $s$ (omitting rows with $\mathrm{s.e.}(\lambda_{\mathrm{emp}}) \ge 0.035$ from Fig.~\ref{fig:heatmaps-additive}(c,d), i.e.\ $B \le 3$ for AS and $B \le 2$ for NE on $[1.02, 1.38]$) shows a sharp contrast between width and center: the normalized half-width $w_{\mathrm{emp}}/\sqrt{\Lambda_{\mathrm{H}} T_u}$ is nearly invariant across all three windows (hovering near $\sqrt{\Lambda_3/\Lambda_{\mathrm{H}}} \approx 0.834$), whereas the much smaller center shift $\lambda_{\mathrm{emp}} - \lambda_c$ varies noticeably with window width---even flipping sign relative to $\lambda_c$ under NE at $B = 256$ (where $\chi^2_{\mathrm{red}}$ drops from $3.31$ on $[1.02, 1.38]$ to $0.57$ on $[1.12, 1.28]$). Figure~\ref{fig:app-additive-kl-size}(c) shows that the finite-size collapse residuals at fixed $\kappa N_v = 0.03$ decrease monotonically with $N_v$ for all three estimators (while $12 \times 6$ still retains a resolved finite-size offset, $48 \times 24$ and $96 \times 48$ agree with median $|z| \le 1.2$ for AS, $1.0$ for NE, and $0.4$ for BE). Figure~\ref{fig:app-additive-kl-size}(d) maps the equilibrium KL winner across the full $73 \times 16$ grid: AS and NE achieve lower $D_{\mathrm{KL}}$ inside the weak-noise sub-threshold pocket and across a narrow reversal sliver just above $\lambda_s^{\mathrm{full}}$ ($52$ of $857$ points above $\lambda_s^{\mathrm{full}}$, $41$ beyond $2\text{ s.e.}$), whereas BE wins across the noisy sub-threshold zone and at $>99\%$ of points deeper in the learned phase ($772/777$ points with $\lambda_u \ge \lambda_s^{\mathrm{full}} + 0.05$). Across the same grid, median / max $|\ell - \ell_{\mathrm{eq}}|$ is $0.0059 / 0.054$ (AS, max at $B = 1, \lambda_u = 1.10$), $0.0056 / 0.037$ (NE, max at $B = 1, \lambda_u = 1.08$), and $0.0049 / 0.030$ (BE, max at $B = 91, \lambda_u = 1.74$).

\begin{figure}[t]
\centering
\includegraphics[width=0.98\textwidth]{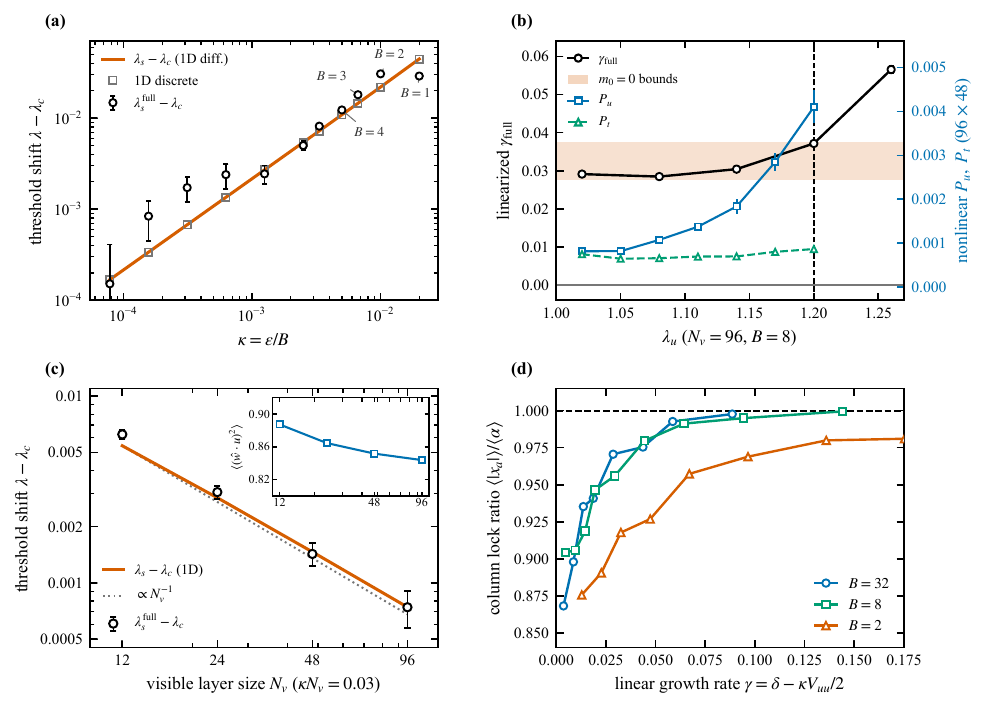}
\caption{Quantitative checks for BE thresholds, norm instability, scaling, and column locking ($\epsilon = 0.02$, $\rho_W = 0.20$). (a)~$12 \times 6$ BE threshold shift $\lambda - \lambda_c$ against $\kappa$: continuous-time 1D diffusion $\lambda_s - \lambda_c$ [Eq.~\eqref{eq:be-threshold}, orange line], exact discrete 1D binomial convolution of Eq.~\eqref{eq:discrete-ito} (grey squares), and full $12 \times 12$ linearized threshold $\lambda_s^{\mathrm{full}} - \lambda_c$ (open circles with standard errors). (b)~$N_v = 96, B = 8$ ($\kappa = 2.5 \times 10^{-3}$) norm-growth instability below $\lambda_c$: full $96 \times 96$ linearized exponent $\gamma_{\mathrm{full}}$ (left axis, circles) inside the $m_0 = 0$ diffusion bounds of Eq.~\eqref{eq:be-validity} (shaded band), alongside nonlinear $96 \times 48$ spike and transverse powers $P_u, P_t$ (right axis, squares and triangles). (c)~Full-space threshold shift $\lambda_s^{\mathrm{full}} - \lambda_c$ vs.\ $N_v$ along the fixed-$\kappa N_v = 0.03$ scaling path ($N_v = 12, 24, 48, 96$; $B = 8, 16, 32, 64$) compared with 1D $\lambda_s - \lambda_c$ and $N_v^{-1}$; inset shows stationary spike alignment $\langle(\hat{w}\cdot u)^2\rangle$ at threshold. (d)~BE column-locking ratio $\langle|x_a|\rangle / \langle\alpha\rangle$ against $\gamma$ across the Fig.~\ref{fig:be-amplitude} runs ($B = 32, 8, 2$).}
\label{fig:app-be-checks}
\end{figure}

Figure~\ref{fig:app-be-checks} summarizes the BE linearized-stability and amplitude checks. In Fig.~\ref{fig:app-be-checks}(a), the exact discrete 1D binomial-convolution threshold is virtually indistinguishable from the continuous-time diffusion curve $\lambda_s$ down to $B = 1$ (differing by at most $2.64 \times 10^{-4}$), proving that the upward displacement of $\lambda_s^{\mathrm{full}}$ at $B = 4, 3, 2$ and its downward bend at $B = 1$ originate from full-space angular diffusion rather than time discretization. Figure~\ref{fig:app-be-checks}(b) directly verifies the $N_v = 96, B = 8$ norm-growth instability of Fig.~\ref{fig:sizes-be}(b,c): below $\lambda_c$, $\gamma_{\mathrm{full}}$ is strictly positive inside the $m_0 = 0$ diffusion bounds of Eq.~\eqref{eq:be-validity} (with isotropic alignment $\langle(\hat{w}\cdot u)^2\rangle \approx 1/96$ at $\lambda_u = 1.02$), sustaining a nonzero isotropic floor $P_u \approx P_t > 0$ in the full nonlinear runs. Figure~\ref{fig:app-be-checks}(c) shows across $N_v = 12\text{--}96$ along the fixed-$\kappa N_v = 0.03$ path that $\lambda_s^{\mathrm{full}} - \lambda_c$ decreases consistently with $1/N_v$ near $\lambda_s - \lambda_c$ (within uncertainties that leave room for a small $\mathcal{O}(1/N_v)$ angular prefactor correction), even while the stationary alignment stays strictly below unity (inset). Finally, Fig.~\ref{fig:app-be-checks}(d) quantifies the column-locking ratio $\langle|x_a|\rangle/\langle\alpha\rangle$ behind Fig.~\ref{fig:be-amplitude}: consistent with slow cubic column equalization near onset, the ratio starts near $0.87\text{--}0.90$ immediately above threshold and approaches $1$ deeper in the learned phase (while the binned total-variation distances of Fig.~\ref{fig:be-amplitude}(a) stay within $0.032\text{--}0.063$ across all nine scanned $\lambda_u$ at $B = 8$).

\subsection{Stationarity and Near-Threshold BE Relaxation}\label{app:stationarity}

\begin{figure}[t]
\centering
\includegraphics[width=\textwidth]{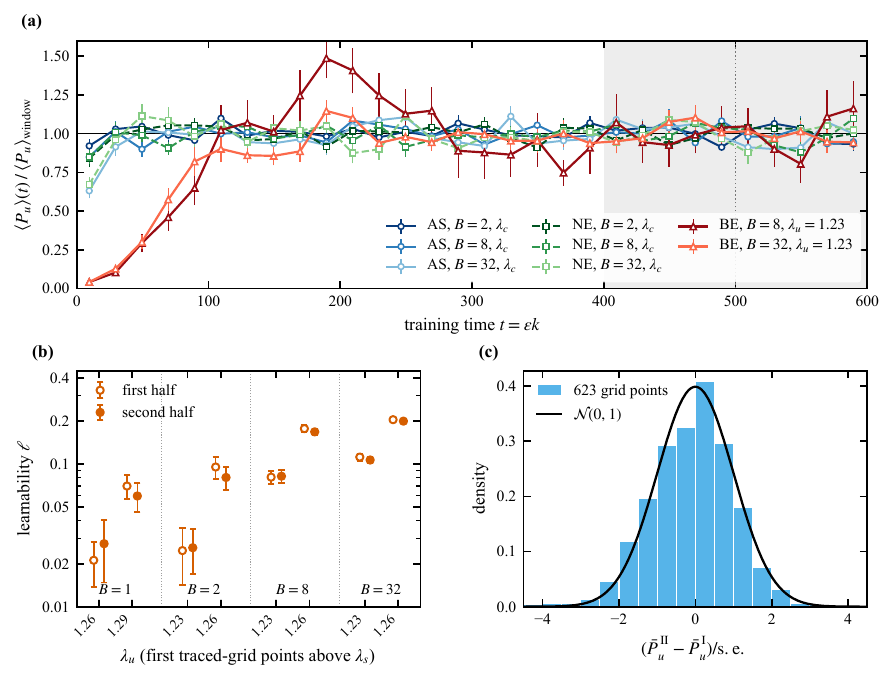}
\caption{Stationarity of the phase-diagram runs. (a)~Relaxation of the spike power $P_u$ [Eq.~\eqref{eq:Pu-Pt}]: replica average in blocks of $20$ time units ($t = \epsilon k$), relative to its value in the averaging window (shaded; dotted line separates halves), for AS and NE at $\lambda_u = \lambda_c$ [Eq.~\eqref{eq:rates-def}] and for BE at the first point of the traced grid above $\lambda_s$ [Eq.~\eqref{eq:be-threshold}] ($\lambda_u = 1.23$ for $B = 8$ and $32$). (b)~BE learnability $\ell$ [Eq.~\eqref{eq:ell}] at the first two traced-grid points above $\lambda_s$ for $B = 1$, $2$, $8$, and $32$, averaged over the first (open) and second (filled) halves of the window. (c)~Normalized difference between second- and first-half window means of $P_u$ for all $623$ grid points with $P_u \ge 10^{-8}$ of the $27$ traced runs, against $\mathcal{N}(0,1)$. Error bars and standard errors are taken over $16$ machines; $12 \times 6$, $\epsilon = 0.02$, $\rho_W = 0.20$.}
\label{fig:stationarity}
\end{figure}

To confirm stationarity before the averaging window $t \in [400, 600)$, we repeated the $27$ phase-diagram runs at $B = 1, 2, 4, \dots, 256$ and $\lambda_u = 1.02, 1.05, \dots, 1.74$ with identical seeds, recording time traces of $P_u$ every $50$ steps and $\ell$ every $250$ steps. In Fig.~\ref{fig:stationarity}(a), $P_u$ equilibrates by $t \approx 50$ under AS and NE at $\lambda_c$, and by $t \approx 300$ under BE at the first traced point above $\lambda_s$ ($\lambda_u = 1.23$), well ahead of $t = 400$. Closer to $\lambda_s$ at strong noise ($B = 1, 2$), the first ($400 \le t < 500$) and second ($500 \le t < 600$) halves of the window remain statistically consistent [Fig.~\ref{fig:stationarity}(b)].

Across all $623$ traced grid points selected by $P_u \ge 10^{-8}$, Fig.~\ref{fig:stationarity}(c) shows that the normalized difference between second- and first-half window means of $P_u$ follows a standard normal distribution (mean $-0.09$, s.d.\ $1.07$; $1.0\%$ beyond three standard errors, matching the $0.9\%$ expected for a Student-$t$ distribution with $15$ degrees of freedom). Across the remaining $2611$ grid points with $P_u \ge 10^{-8}$, the same statistic has mean $-0.01$ and s.d.\ $1.10$ ($1.3\%$ beyond three standard errors). The integrated autocorrelation time of $P_u$ within the window has median $1.6$ time units and stays below $13$ time units across all learned traced points.

\begin{figure}[t]
\centering
\includegraphics[width=\textwidth]{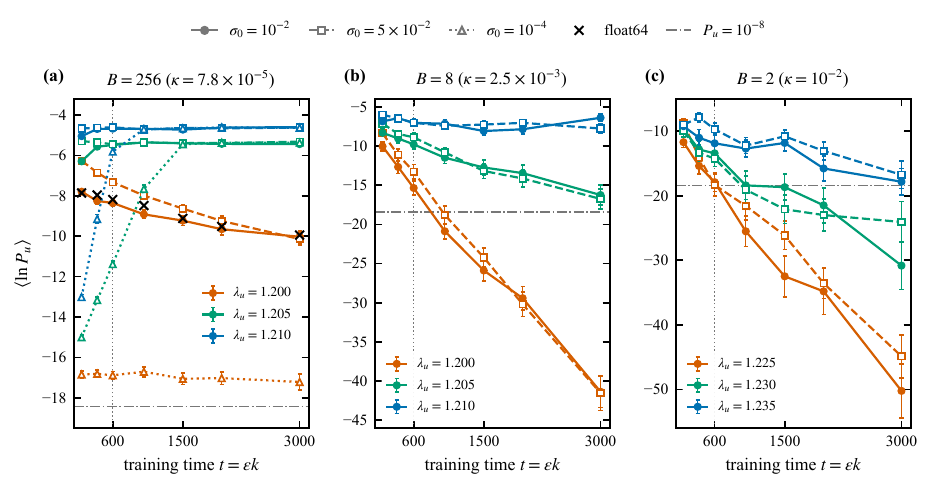}
\caption{Extended near-threshold BE relaxation ($12 \times 6$, $\epsilon = 0.02$, $\rho_W = 0.20$, $32$ independent machines per point) tracking $\langle \ln P_u \rangle$ [Eq.~\eqref{eq:Pu-Pt}] out to $t = 3000$ ($1.5 \times 10^5$ steps) from multiple initial weight scales ($\sigma_0 = 10^{-2}$ solid circles, $5 \times 10^{-2}$ open squares, and $10^{-4}$ open triangles in~(a); error bars: standard errors across machines). (a)~$B = 256$ ($\lambda_s^{\mathrm{full}} = 1.2002 \pm 0.0003$), with double-precision (\texttt{float64}) cross-check at $\lambda_u = 1.200, \sigma_0 = 10^{-2}$ (black crosses). (b)~$B = 8$ ($\lambda_s^{\mathrm{full}} \approx 1.205\text{--}1.206$). (c)~$B = 2$ ($\lambda_s^{\mathrm{full}} = 1.2307 \pm 0.0004$). Vertical dotted line: standard run length $t = 600$; horizontal dash-dotted line: the $P_u = 10^{-8}$ selection cutoff used in Fig.~\ref{fig:stationarity}(c).}
\label{fig:be-long-relaxation}
\end{figure}

Because the pooled $z$-score statistic of Fig.~\ref{fig:stationarity}(c) applies a $P_u \ge 10^{-8}$ cutoff and averages over many well-relaxed points, it cannot by itself resolve slow local transients right near $\lambda_s^{\mathrm{full}}$ where critical slowing is strongest. Figure~\ref{fig:be-long-relaxation} therefore tracks $\langle \ln P_u \rangle$ out to $t = 3000$ from multiple nonzero initial weight scales at representative near-threshold points for $B = 256$, $8$, and $2$. Below $\lambda_s^{\mathrm{full}}$, every initial scale decays monotonically---including at $B = 256, \lambda_u = 1.200$ (where \texttt{float32} and \texttt{float64} coincide and $\ell$ drops to $5 \times 10^{-4}$ by $t = 3000$), at $B = 8, \lambda_u \le 1.205$, and at $B = 2, \lambda_u = 1.225, 1.230$ (directly confirming subcriticality between $\lambda_s = 1.222$ and $\lambda_s^{\mathrm{full}} = 1.231$). Just above $\lambda_s^{\mathrm{full}}$, all initial scales converge to a common stationary plateau ($B = 256, \lambda_u = 1.205, 1.210$; $B = 8, \lambda_u = 1.210$), while at $B = 2, \lambda_u = 1.235$ ($\gamma_{\mathrm{full}}/(\kappa V_{uu}) \approx 0.09$), heavy-tailed on--off excursions carry nearly half the replicas momentarily below the $P_u = 10^{-8}$ cutoff. Zero replicas reach \texttt{float32} underflow ($P_u = 0$) at any checkpoint across all tested runs.

\subsection{Noise Strength as the Control Parameter}

\begin{figure}[t]
\centering
\includegraphics[width=\textwidth]{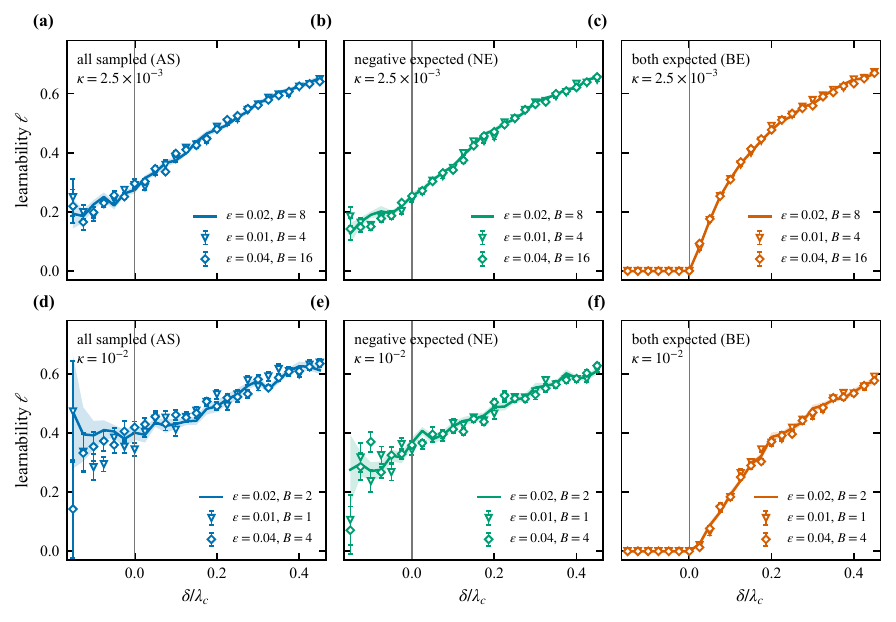}
\caption{Learnability $\ell$ [Eq.~\eqref{eq:ell}] against $\delta/\lambda_c$ [Eq.~\eqref{eq:rates-def}] at fixed noise strength $\kappa = \epsilon/B$ [Eq.~\eqref{eq:ito-W}], $\kappa = 2.5 \times 10^{-3}$ (a--c) and $\kappa = 10^{-2}$ (d--f), for three learning rates: $\epsilon = 0.02$ (line with standard-error band; the runs of Figs.~\ref{fig:heatmaps-additive} and~\ref{fig:phase-be}, $B = 8$ and $B = 2$), and $\epsilon = 0.01$ and $0.04$ with the minibatch size scaled to keep $\kappa$ fixed (points with standard errors), at equal training time. $12 \times 6$ machine, $\rho_W = 0.20$, $16$ machines per point.}
\label{fig:kappa}
\end{figure}

In the continuous-time It\^o SDE~\eqref{eq:ito-W}, $\epsilon$ and $B$ enter exclusively through their ratio $\kappa = \epsilon/B$, up to $\mathcal{O}(\epsilon)$ discretization corrections. Figure~\ref{fig:kappa} tests this scaling at moderate ($\kappa = 2.5 \times 10^{-3}$) and strong ($\kappa = 10^{-2}$) noise by halving ($\epsilon = 0.01$) and doubling ($\epsilon = 0.04$) the learning rate while scaling $B$ proportionally at fixed training time $t = 600$ and averaging window $\Delta t = 200$. Across all three estimators and both noise levels, the profiles collapse within statistical error ($88\text{--}100\%$ of grid points agreeing within two standard errors, with the first sampled learned BE point on the plotted cuts pinned at $\lambda_u = 1.23$, distinct from the local linear stability threshold $\lambda_s^{\mathrm{full}}$ near $1.205$ at $\kappa = 2.5 \times 10^{-3}$ and $1.231$ at $\kappa = 10^{-2}$). Around $\epsilon = 0.02$, finite-step corrections are therefore negligible and $\kappa = \epsilon/B$ acts as the sole noise control parameter, matching the linear scaling rule of SGD \cite{LiMalladiArora2021} and PCD-trained RBMs \cite{AartsLuciniPark2025}.

\subsection{Constant-Noise Control}\label{app:constnoise}

\begin{figure}[t]
\centering
\includegraphics[width=\textwidth]{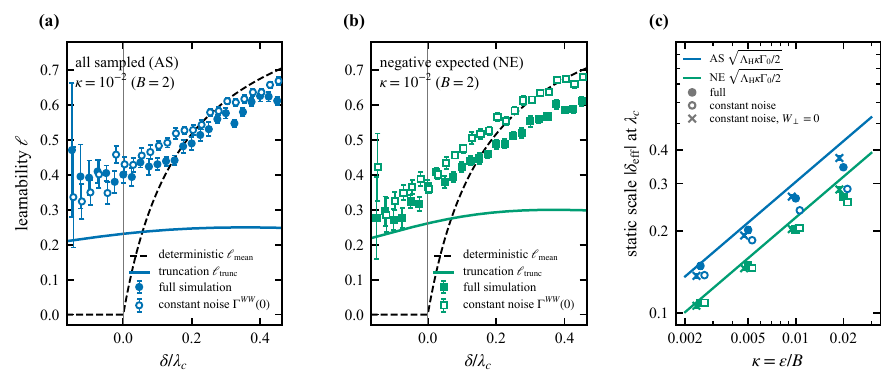}
\caption{Constant-noise control. (a,b)~Learnability $\ell$ [Eq.~\eqref{eq:ell}] against $\delta/\lambda_c$ [Eq.~\eqref{eq:rates-def}] at $\kappa = 10^{-2}$ ($B = 2$) under AS and NE: full simulations (filled symbols), simulations with a large-batch estimate of the drift and the constant single-path covariance $\Gamma^{WW}(0)$ of Eq.~\eqref{eq:Gamma-zero} (open symbols), the truncation $\ell_{\text{trunc}}$ of Eq.~\eqref{eq:ell-as-ne-theory} (solid curves), and $\ell_{\text{mean}}$ of Eq.~\eqref{eq:ell-mean} (dashed). (c)~Static inverse-variance scale $|\delta_{\mathrm{eff}}| = N_h \kappa \Gamma_0/(2P_u)$ [Eqs.~\eqref{eq:Gamma0-Gammat} and~\eqref{eq:hartree-root}] at $\lambda_u = \lambda_c$ against $\kappa$ [Eq.~\eqref{eq:ito-W}] for the full simulations (filled symbols), constant-noise simulations (open symbols), and constant-noise simulations with $W = u x^{\mathsf T}$ (crosses), against the Hartree prediction of Eq.~\eqref{eq:rate-threshold} (solid lines). $12 \times 6$, $\epsilon = 0.02$, $\rho_W = 0.20$, $16$ machines per point; error bars: standard errors.}
\label{fig:constnoise}
\end{figure}

The analytical theory of Sec.~\ref{sec:additive} approximates the state-dependent covariance $\Gamma^{WW}(W)$ by its unlearned value $\Gamma^{WW}(0)$ [Eq.~\eqref{eq:Gamma-zero}]. To isolate this approximation from the cubic truncation and Gaussian closure of the drift, we ran control simulations on the $12 \times 6$ machine under AS and NE driven by a large-batch drift estimate and constant Gaussian noise:
\begin{equation}
    W(k + 1) = W(k) + \epsilon\big[\widehat{G}\big(W(k)\big) - \rho_W W(k) + \xi_k\big], \qquad
    \xi_{k,\cdot a} \stackrel{\text{i.i.d.}}{\sim} \cN\!\left(0,\, \frac{\Gamma^{(0)}}{B}\right),
    \label{eq:app-constnoise-update}
\end{equation}
where $\Gamma^{(0)} = C^0 + I_{N_v}$ (AS) or $\Gamma^{(0)} = C^0$ (NE) is the $N_v \times N_v$ per-column covariance block corresponding to $\Cov(\vect\xi_k) = I_{N_h} \otimes (\Gamma^{(0)}/B) = \Gamma^{WW}(0)/B$ [Eq.~\eqref{eq:Gamma-zero}], and $\widehat{G}(W)$ is a $512$-path BE average (residual variance below $1\%$ of $\Gamma_0/B$).

In Figs.~\ref{fig:constnoise}(a,b) ($\kappa = 10^{-2}$), comparing full simulations (filled) against constant-noise runs (open) separates two distinct regimes. Below threshold, constant-noise runs track the full simulations while $\ell_{\text{trunc}}$ falls below both, showing that the sub-threshold departure stems from truncating the drift to cubic order rather than from state-dependent noise. Deep in the learned phase ($\delta/\lambda_c \gtrsim 0.2$), constant-noise runs follow $\ell_{\text{mean}}$ while full simulations sag below it, showing that strong-noise learned-phase suppression is driven by the state dependence of $\Gamma^{WW}(W)$.

Figure~\ref{fig:constnoise}(c) adds a spike-only control ($W = u x^{\mathsf T}$, crosses) to diagnose Fig.~\ref{fig:floor}(b). Because the spike-only cubic SDE~\eqref{eq:langevin-x} is a gradient flow of $U(x) = -\frac{\delta}{2}\sum_a x_a^2 + \frac{g_s}{4}\sum_a x_a^4 + \frac{g_c}{4}\sum_{a\neq b} x_a^2 x_b^2$, integrating $p(x) \propto \exp[-U(x)/T_u]$ directly at $\lambda_c$ shows that the exact quartic integral yields $P_u$ about $6.6\%$ larger than the Hartree prediction (independent of $\kappa$), explaining the slight weak-noise offset. At strong noise ($\kappa \ge 10^{-2}$), comparing crosses against open symbols confirms that beyond-cubic saturation of the spike drift and nonlinear transverse feedback produce the downward bend---and under AS at $\kappa \ge 10^{-2}$, transverse fluctuations reverse sign and \emph{raise} $P_u$ (lowering $|\delta_{\text{eff}}|$), matching the empirical band-center turnover in Fig.~\ref{fig:heatmaps-additive}(c).

\subsection{Robustness Controls: Trained Biases, Uncentered \texorpdfstring{$\{0,1\}$}{\{0,1\}} Units, and Weight Decay}\label{app:robustness}

\begin{figure}[t]
\centering
\includegraphics[width=\textwidth]{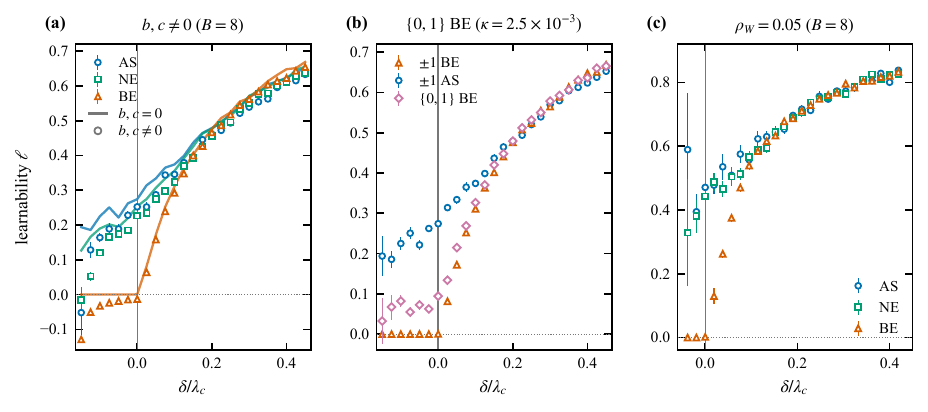}
\caption{Robustness controls on the $12 \times 6$ machine ($B = 8$, $\kappa = \epsilon/B = 2.5 \times 10^{-3}$ [Eq.~\eqref{eq:ito-W}], $16$ machines per point except $32$ in the $\{0,1\}$ control; error bars: standard errors) showing $\ell$ [Eq.~\eqref{eq:ell}] against $\delta/\lambda_c$ [Eq.~\eqref{eq:rates-def}]. (a)~Trained visible and hidden biases $b, c \neq 0$ [Eq.~\eqref{eq:joint}, open symbols] vs.\ frozen zero biases $b, c = 0$ (solid lines) for AS, NE, and BE. (b)~Uncentered $\{0,1\}$ BE positive control (purple diamonds, zero-mean alternating spike on the zero-Ising-bias manifold, run at matched $\kappa_{\mathrm{eff}} = 2.5 \times 10^{-3}$ with $\epsilon_{\mathrm{eff}} = 0.005$ and $B = 2$) vs.\ centered $\pm 1$ BE (orange triangles) and AS (blue circles) at $\epsilon = 0.02$ and $B = 8$. (c)~Smaller weight decay $\rho_W = 0.05$ [Eq.~\eqref{eq:raw-drift}, $\lambda_c = 1.05$ from Eq.~\eqref{eq:rates-def}] for AS, NE, and BE.}
\label{fig:robustness}
\end{figure}

Figure~\ref{fig:robustness} tests three modeling restrictions of the main text on the $12 \times 6$ machine at $B = 8$ ($\kappa = 2.5 \times 10^{-3}$).

\paragraph{Trained biases [Fig.~\ref{fig:robustness}(a)].}
Updating $b$ and $c$ alongside $W$ on centered $\pm 1$ units (also verified at $B = 2$) preserves the weight-noise dichotomy between additive (AS/NE) and multiplicative (BE) classes, while separating weight-noise stability from equilibrium generative quality. Because $g^b = v^0 - v^1$ is identical for all three estimators, visible biases receive both input and reconstruction noise even at $W = c = 0$, fluctuating with $b_{\mathrm{rms}} \approx 0.050$ ($B = 8$) and $0.099$ ($B = 2$) below threshold and subtracting $\approx b_{\mathrm{rms}}^2/(\lambda_u - 1)$ from $\ell$ near $\lambda_u \to 1^+$. Under BE, $W = c = 0$ remains an exact invariant submanifold while $b$ fluctuates (note that linear perturbations around $W = c = 0$ couple $W$ and $c$ through the updates $(v^0 - v^1)c^{\mathsf T}$ and $W^{\mathsf T}(v^0 - v^1)$, an enlarged stability problem not covered by the frozen-bias Lyapunov calculation of Sec.~\ref{sec:be-theory}); from random initial weights ($\sigma_0 = 0.01$), finite-time trajectories decay to tiny residuals at $\lambda_u = \lambda_c$ ($c_{\mathrm{rms}} = 2.82 \times 10^{-5}$, $P_u = 4.97 \times 10^{-6}$ at $B = 8$; $c_{\mathrm{rms}} = 1.47 \times 10^{-8}$, $P_u = 1.14 \times 10^{-12}$ at $B = 2$; and $c_{\mathrm{rms}} = 5.20 \times 10^{-9}$, $P_u = 1.01 \times 10^{-18}$ at $\lambda_u = 1.02, B = 8$), whereas under AS and NE hidden biases fluctuate with $c_{\mathrm{rms}} \approx 0.30$ and $0.20$ at $B = 8$. Above threshold ($\lambda_u \ge 1.29$), $\ell$ changes by at most $6\text{--}11\%$ ($|\Delta \ell| \le 0.042$). Crucially, however, because unregularized visible-bias fluctuations perturb the equilibrium marginal $p_\Theta$ even as $W \to 0$, BE's equilibrium KL degrades below uniform when biases are trained freely ($\eta_{\mathrm{KL}} = -1.58$ at $B = 8, \lambda_u = 1.20$ and $-6.25$ at $B = 2, \lambda_u = 1.20$), so robustness of the weight-noise dichotomy and equilibrium generative quality are distinct properties.

\paragraph{Uncentered $\{0,1\}$ BE control [Fig.~\ref{fig:robustness}(b)].}
To isolate the uncentered $\{0,1\}$ BE weight update at matched $\lambda_c = 1.20$ and $\kappa_{\mathrm{eff}} = 2.5 \times 10^{-3}$, we set $\rho_{\mathrm{bin}} = \rho_W/16$ and $\epsilon_{\mathrm{bin}} = 16\epsilon_{\mathrm{eff}}$ with $\epsilon_{\mathrm{eff}} = 0.005$ and $B = 2$ (compared against the centered $\pm 1$ reference curves at $\epsilon = 0.02$ and $B = 8$, which share the same $\kappa = 2.5 \times 10^{-3}$), use the gauge-equivalent zero-mean spike $u_i = (-1)^i/\sqrt{N_v}$, and hold the $\{0,1\}$ biases on the zero-Ising-bias manifold $b_{\mathrm{bin}} = -\tfrac{1}{2}W_{\mathrm{bin}}\mathbf{1}_{N_h}$, $c_{\mathrm{bin}} = -\tfrac{1}{2}W_{\mathrm{bin}}^{\mathsf T}\mathbf{1}_{N_v}$ so that $p_\Theta$ and expected weight drift match the main text without uncentered bias runaway \cite{MelchiorFischerWiskott2016}. Because $\sigma(0) = 1/2$ injects rank-1 additive noise $\frac{1}{4}(v^0 - v^1)\mathbf{1}_{N_h}^{\mathsf T}$ at $W_{\mathrm{bin}} = 0$, $\{0,1\}$ BE loses its absorbing state ($P_u = 0.032\text{--}0.047$ below $\lambda_c$) and rounds into a smooth sub-threshold tail ($\ell = 0.094 \pm 0.008$ at $\lambda_c$, and $0.073 \pm 0.005$ at $\kappa = 6.25 \times 10^{-4}$). When $\{0,1\}$ biases are trained freely without regularization, $c_{\mathrm{bin}}$ drifts negative ($\approx -2.4$ at $\kappa = 2.5 \times 10^{-3}$), still breaking $W = 0$ with $P_u > 0$ while suppressing hidden gain.

\paragraph{Smaller weight decay [Fig.~\ref{fig:robustness}(c)].}
Reducing weight decay fourfold to $\rho_W = 0.05$ ($\lambda_c = 1.05$) shifts the onset cleanly to $1.05$ and strongly amplifies the AS and NE sub-threshold susceptibility ($\ell \approx 0.34\text{--}0.59$ below $\lambda_c$ at $B = 32$ and $B = 8$), consistent with the $1/\rho_W^2$ scaling of Eq.~\eqref{eq:ell-plateau} capped by cubic saturation. Meanwhile, BE remains sharp below $\lambda_c$ ($P_u = 1.37 \times 10^{-14}$ at $\lambda_u = 1.01$, $2.57 \times 10^{-10}$ at $1.03$, and a small finite-time transient $1.18 \times 10^{-4}$ right at $\lambda_c = 1.05$ for $B = 8$) with onset at $\lambda_s \approx 1.051\text{--}1.055$, because $\kappa(N_v - 1) \le 0.0275 < \rho_W = 0.05$ still satisfies the sufficient local stability bound~\eqref{eq:be-validity}.

\bibliographystyle{iopart-num-title}
\bibliography{references}

@incollection{LeCunEtAl2006,
  author    = {LeCun, Yann and Chopra, Sumit and Hadsell, Raia and Ranzato, Marc'Aurelio and Huang, Fu Jie},
  title     = {Energy-Based Models},
  booktitle = {Predicting Structured Data},
  editor    = {Bakir, G{\"o}khan and Hofmann, Thomas and Sch{\"o}lkopf, Bernhard and Smola, Alexander J. and Taskar, Ben and Vishwanathan, S. V. N.},
  year      = {2007},
  pages     = {191--246},
  publisher = {MIT Press},
  doi       = {10.7551/mitpress/7443.003.0014},
  url       = {https://doi.org/10.7551/mitpress/7443.003.0014}
}

@article{HintonOsinderoTeh2006,
  author  = {Hinton, Geoffrey E. and Osindero, Simon and Teh, Yee-Whye},
  title   = {A Fast Learning Algorithm for Deep Belief Nets},
  journal = {Neural Computation},
  year    = {2006},
  volume  = {18},
  number  = {7},
  pages   = {1527--1554},
  doi     = {10.1162/neco.2006.18.7.1527},
  url     = {https://doi.org/10.1162/neco.2006.18.7.1527}
}

@inproceedings{SalakhutdinovMnihHinton2007,
  author    = {Salakhutdinov, Ruslan and Mnih, Andriy and Hinton, Geoffrey},
  title     = {Restricted {Boltzmann} Machines for Collaborative Filtering},
  booktitle = {Proceedings of the 24th International Conference on Machine Learning},
  year      = {2007},
  pages     = {791--798},
  publisher = {ACM},
  doi       = {10.1145/1273496.1273596},
  url       = {https://doi.org/10.1145/1273496.1273596}
}

@inproceedings{LarochelleBengio2008,
  author    = {Larochelle, Hugo and Bengio, Yoshua},
  title     = {Classification Using Discriminative Restricted {Boltzmann} Machines},
  booktitle = {Proceedings of the 25th International Conference on Machine Learning},
  year      = {2008},
  pages     = {536--543},
  publisher = {ACM},
  doi       = {10.1145/1390156.1390224},
  url       = {https://doi.org/10.1145/1390156.1390224}
}

@article{TorlaiMelko2016,
  author  = {Torlai, Giacomo and Melko, Roger G.},
  title   = {Learning Thermodynamics with {Boltzmann} Machines},
  journal = {Physical Review B},
  year    = {2016},
  volume  = {94},
  number  = {16},
  pages   = {165134},
  doi     = {10.1103/PhysRevB.94.165134},
  url     = {https://doi.org/10.1103/PhysRevB.94.165134}
}

@article{CarleoTroyer2017,
  author  = {Carleo, Giuseppe and Troyer, Matthias},
  title   = {Solving the Quantum Many-Body Problem with Artificial Neural Networks},
  journal = {Science},
  year    = {2017},
  volume  = {355},
  number  = {6325},
  pages   = {602--606},
  doi     = {10.1126/science.aag2302},
  url     = {https://doi.org/10.1126/science.aag2302}
}

@article{TubianaCoccoMonasson2019,
  author  = {Tubiana, J{\'e}r{\^o}me and Cocco, Simona and Monasson, R{\'e}mi},
  title   = {Learning Protein Constitutive Motifs from Sequence Data},
  journal = {eLife},
  year    = {2019},
  volume  = {8},
  pages   = {e39397},
  doi     = {10.7554/eLife.39397},
  url     = {https://doi.org/10.7554/eLife.39397}
}

@article{AckleyHintonSejnowski1985,
  author  = {Ackley, David H. and Hinton, Geoffrey E. and Sejnowski, Terrence J.},
  title   = {A Learning Algorithm for {Boltzmann} Machines},
  journal = {Cognitive Science},
  year    = {1985},
  volume  = {9},
  number  = {1},
  pages   = {147--169},
  doi     = {10.1207/s15516709cog0901_7},
  url     = {https://doi.org/10.1207/s15516709cog0901_7}
}

@article{Hinton2002,
  author  = {Hinton, Geoffrey E.},
  title   = {Training Products of Experts by Minimizing Contrastive Divergence},
  journal = {Neural Computation},
  year    = {2002},
  volume  = {14},
  number  = {8},
  pages   = {1771--1800},
  doi     = {10.1162/089976602760128018},
  url     = {https://doi.org/10.1162/089976602760128018}
}

@inproceedings{CarreiraPerpinanHinton2005,
  author    = {Carreira-Perpi{\~n}{\'a}n, Miguel {\'A}. and Hinton, Geoffrey E.},
  title     = {On Contrastive Divergence Learning},
  booktitle = {Proceedings of the Tenth International Workshop on Artificial Intelligence and Statistics},
  year      = {2005},
  volume    = {R5},
  series    = {Proceedings of Machine Learning Research},
  pages     = {33--40},
  publisher = {PMLR},
  url       = {https://proceedings.mlr.press/r5/carreira-perpinan05a.html}
}

@inproceedings{Yuille2004,
  author    = {Yuille, Alan L.},
  title     = {The Convergence of Contrastive Divergences},
  booktitle = {Advances in Neural Information Processing Systems 17},
  year      = {2004},
  publisher = {MIT Press},
  url       = {https://papers.nips.cc/paper/2617-the-convergence-of-contrastive-divergences}
}

@article{BengioDelalleau2009,
  author  = {Bengio, Yoshua and Delalleau, Olivier},
  title   = {Justifying and Generalizing Contrastive Divergence},
  journal = {Neural Computation},
  year    = {2009},
  volume  = {21},
  number  = {6},
  pages   = {1601--1621},
  doi     = {10.1162/neco.2008.11-07-647},
  url     = {https://doi.org/10.1162/neco.2008.11-07-647}
}

@inproceedings{Tieleman2008,
  author    = {Tieleman, Tijmen},
  title     = {Training Restricted {Boltzmann} Machines Using Approximations to the Likelihood Gradient},
  booktitle = {Proceedings of the 25th International Conference on Machine Learning},
  year      = {2008},
  pages     = {1064--1071},
  publisher = {ACM},
  doi       = {10.1145/1390156.1390290},
  url       = {https://doi.org/10.1145/1390156.1390290}
}

@inproceedings{SutskeverTieleman2010,
  author    = {Sutskever, Ilya and Tieleman, Tijmen},
  title     = {On the Convergence Properties of Contrastive Divergence},
  booktitle = {Proceedings of the Thirteenth International Conference on Artificial Intelligence and Statistics},
  year      = {2010},
  volume    = {9},
  series    = {Proceedings of Machine Learning Research},
  pages     = {789--795},
  publisher = {PMLR},
  url       = {https://proceedings.mlr.press/v9/sutskever10a.html}
}

@article{FischerIgel2011,
  author  = {Fischer, Asja and Igel, Christian},
  title   = {Bounding the Bias of Contrastive Divergence Learning},
  journal = {Neural Computation},
  year    = {2011},
  volume  = {23},
  number  = {3},
  pages   = {664--673},
  doi     = {10.1162/NECO_a_00085},
  url     = {https://doi.org/10.1162/NECO_a_00085}
}

@article{LeRouxBengio2008,
  author  = {Le Roux, Nicolas and Bengio, Yoshua},
  title   = {Representational Power of Restricted {Boltzmann} Machines and Deep Belief Networks},
  journal = {Neural Computation},
  year    = {2008},
  volume  = {20},
  number  = {6},
  pages   = {1631--1649},
  doi     = {10.1162/neco.2008.04-07-510},
  url     = {https://doi.org/10.1162/neco.2008.04-07-510}
}

@article{MontufarAy2011,
  author  = {Mont{\'u}far, Guido and Ay, Nihat},
  title   = {Refinements of Universal Approximation Results for Deep Belief Networks and Restricted {Boltzmann} Machines},
  journal = {Neural Computation},
  year    = {2011},
  volume  = {23},
  number  = {5},
  pages   = {1306--1319},
  doi     = {10.1162/NECO_a_00113},
  url     = {https://doi.org/10.1162/NECO_a_00113}
}

@incollection{Hinton2012,
  author    = {Hinton, Geoffrey E.},
  title     = {A Practical Guide to Training Restricted {Boltzmann} Machines},
  booktitle = {Neural Networks: Tricks of the Trade},
  year      = {2012},
  volume    = {7700},
  series    = {Lecture Notes in Computer Science},
  pages     = {599--619},
  publisher = {Springer},
  doi       = {10.1007/978-3-642-35289-8_32},
  url       = {https://doi.org/10.1007/978-3-642-35289-8_32}
}

@article{MelchiorFischerWiskott2016,
  author  = {Melchior, Jan and Fischer, Asja and Wiskott, Laurenz},
  title   = {How to Center Deep {Boltzmann} Machines},
  journal = {Journal of Machine Learning Research},
  year    = {2016},
  volume  = {17},
  number  = {99},
  pages   = {1--61},
  url     = {https://jmlr.org/papers/v17/14-237.html}
}

@article{HuangToyoizumi2015,
  author  = {Huang, Haiping and Toyoizumi, Taro},
  title   = {Advanced Mean-Field Theory of the Restricted {Boltzmann} Machine},
  journal = {Physical Review E},
  year    = {2015},
  volume  = {91},
  pages   = {050101},
  doi     = {10.1103/PhysRevE.91.050101},
  url     = {https://doi.org/10.1103/PhysRevE.91.050101}
}

@inproceedings{GabrieTramelKrzakala2015,
  author    = {Gabri{\'e}, Marylou and Tramel, Eric W. and Krzakala, Florent},
  title     = {Training Restricted {Boltzmann} Machines via the {Thouless--Anderson--Palmer} Free Energy},
  booktitle = {Advances in Neural Information Processing Systems 28},
  year      = {2015},
  pages     = {640--648},
  url       = {https://proceedings.neurips.cc/paper/2015/hash/13f3cf8c531952d72e5847c4183e6910-Abstract.html}
}

@article{KarakidaOkadaAmari2016,
  author  = {Karakida, Ryo and Okada, Masato and Amari, Shun-ichi},
  title   = {Dynamical Analysis of Contrastive Divergence Learning: Restricted {Boltzmann} Machines with {Gaussian} Visible Units},
  journal = {Neural Networks},
  year    = {2016},
  volume  = {79},
  pages   = {78--87},
  doi     = {10.1016/j.neunet.2016.03.013},
  url     = {https://doi.org/10.1016/j.neunet.2016.03.013}
}

@article{TubianaMonasson2017,
  author  = {Tubiana, J{\'e}r{\^o}me and Monasson, R{\'e}mi},
  title   = {Emergence of Compositional Representations in Restricted {Boltzmann} Machines},
  journal = {Physical Review Letters},
  year    = {2017},
  volume  = {118},
  pages   = {138301},
  doi     = {10.1103/PhysRevLett.118.138301},
  url     = {https://doi.org/10.1103/PhysRevLett.118.138301}
}

@article{DecelleFissoreFurtlehner2017,
  author  = {Decelle, Aur{\'e}lien and Fissore, Giancarlo and Furtlehner, Cyril},
  title   = {Spectral Dynamics of Learning in Restricted {Boltzmann} Machines},
  journal = {EPL (Europhysics Letters)},
  year    = {2017},
  volume  = {119},
  number  = {6},
  pages   = {60001},
  doi     = {10.1209/0295-5075/119/60001},
  url     = {https://doi.org/10.1209/0295-5075/119/60001}
}

@article{DecelleFissoreFurtlehner2018,
  author  = {Decelle, Aur{\'e}lien and Fissore, Giancarlo and Furtlehner, Cyril},
  title   = {Thermodynamics of Restricted {Boltzmann} Machines and Related Learning Dynamics},
  journal = {Journal of Statistical Physics},
  year    = {2018},
  volume  = {172},
  number  = {6},
  pages   = {1576--1608},
  doi     = {10.1007/s10955-018-2105-y},
  url     = {https://doi.org/10.1007/s10955-018-2105-y}
}

@article{DecelleFurtlehner2021,
  author  = {Decelle, Aur{\'e}lien and Furtlehner, Cyril},
  title   = {Restricted {Boltzmann} Machine: Recent Advances and Mean-Field Theory},
  journal = {Chinese Physics B},
  year    = {2021},
  volume  = {30},
  number  = {4},
  pages   = {040202},
  doi     = {10.1088/1674-1056/abd160},
  url     = {https://doi.org/10.1088/1674-1056/abd160}
}

@inproceedings{DecelleFurtlehnerSeoane2021,
  author    = {Decelle, Aur{\'e}lien and Furtlehner, Cyril and Seoane, Beatriz},
  title     = {Equilibrium and Non-Equilibrium Regimes in the Learning of Restricted {Boltzmann} Machines},
  booktitle = {Advances in Neural Information Processing Systems 34},
  year      = {2021},
  url       = {https://proceedings.neurips.cc/paper/2021/hash/2aedcba61ca55ceb62d785c6b7f10a83-Abstract.html}
}

@article{DabelowUeda2022,
  author  = {Dabelow, Lennart and Ueda, Masahito},
  title   = {Three Learning Stages and Accuracy--Efficiency Tradeoff of
             Restricted {Boltzmann} Machines},
  journal = {Nature Communications},
  year    = {2022},
  volume  = {13},
  pages   = {5474},
  doi     = {10.1038/s41467-022-33126-x},
  url     = {https://doi.org/10.1038/s41467-022-33126-x}
}

@inproceedings{BachtisBiroliDecelleSeoane2024,
  author    = {Bachtis, Dimitrios and Biroli, Giulio and Decelle, Aur{\'e}lien and Seoane, Beatriz},
  title     = {Cascade of Phase Transitions in the Training of {Energy-Based Models}},
  booktitle = {Advances in Neural Information Processing Systems 37},
  year      = {2024},
  doi       = {10.52202/079017-1766},
  url       = {https://proceedings.neurips.cc/paper_files/paper/2024/hash/648a5a590ca6f2bb5de53f938e230160-Abstract-Conference.html}
}

@inproceedings{XuKrzakalaZdeborova2025,
  author    = {Xu, Yizhou and Krzakala, Florent and Zdeborov{\'a}, Lenka},
  title     = {Learning with {Restricted Boltzmann Machines}: Asymptotics of {AMP} and {GD} in High Dimensions},
  booktitle = {Advances in Neural Information Processing Systems 38},
  year      = {2025},
  doi       = {10.52202/085713-2699},
  url       = {https://proceedings.neurips.cc/paper_files/paper/2025/hash/74255d3c526727fc86f853f6e5cbf8f1-Abstract-Conference.html}
}

@article{MandtHoffmanBlei2017,
  author  = {Mandt, Stephan and Hoffman, Matthew D. and Blei, David M.},
  title   = {Stochastic Gradient Descent as Approximate {Bayesian} Inference},
  journal = {Journal of Machine Learning Research},
  year    = {2017},
  volume  = {18},
  number  = {134},
  pages   = {1--35},
  url     = {https://jmlr.org/papers/v18/17-214.html}
}

@inproceedings{LiTaiE2017,
  author    = {Li, Qianxiao and Tai, Cheng and E, Weinan},
  title     = {Stochastic Modified Equations and Adaptive Stochastic Gradient Algorithms},
  booktitle = {Proceedings of the 34th International Conference on Machine Learning},
  year      = {2017},
  volume    = {70},
  series    = {Proceedings of Machine Learning Research},
  pages     = {2101--2110},
  publisher = {PMLR},
  url       = {https://proceedings.mlr.press/v70/li17f.html}
}

@inproceedings{SmithLe2018,
  author    = {Smith, Samuel L. and Le, Quoc V.},
  title     = {A {Bayesian} Perspective on Generalization and Stochastic Gradient Descent},
  booktitle = {International Conference on Learning Representations},
  year      = {2018},
  url       = {https://openreview.net/forum?id=BJij4yg0Z}
}

@article{BaikBenArousPeche2005,
  author  = {Baik, Jinho and Ben Arous, G{\'e}rard and P{\'e}ch{\'e}, Sandrine},
  title   = {Phase Transition of the Largest Eigenvalue for Nonnull Complex Sample Covariance Matrices},
  journal = {The Annals of Probability},
  year    = {2005},
  volume  = {33},
  number  = {5},
  pages   = {1643--1697},
  doi     = {10.1214/009117905000000233},
  url     = {https://doi.org/10.1214/009117905000000233}
}

@article{Paul2007,
  author  = {Paul, Debashis},
  title   = {Asymptotics of Sample Eigenstructure for a Large Dimensional Spiked Covariance Model},
  journal = {Statistica Sinica},
  year    = {2007},
  volume  = {17},
  number  = {4},
  pages   = {1617--1642},
  url     = {https://www3.stat.sinica.edu.tw/statistica/j17n4/17-4.html}
}

@article{HintonSalakhutdinov2006,
  author  = {Hinton, Geoffrey E. and Salakhutdinov, Ruslan R.},
  title   = {Reducing the Dimensionality of Data with Neural Networks},
  journal = {Science},
  year    = {2006},
  volume  = {313},
  number  = {5786},
  pages   = {504--507},
  doi     = {10.1126/science.1127647},
  url     = {https://doi.org/10.1126/science.1127647}
}

@inproceedings{SalakhutdinovMurray2008,
  author    = {Salakhutdinov, Ruslan and Murray, Iain},
  title     = {On the Quantitative Analysis of Deep Belief Networks},
  booktitle = {Proceedings of the 25th International Conference on Machine Learning},
  year      = {2008},
  pages     = {872--879},
  publisher = {ACM},
  doi       = {10.1145/1390156.1390266},
  url       = {https://doi.org/10.1145/1390156.1390266}
}

@article{Gu2022Thermodynamics,
  author  = {Gu, Jing and Zhang, Kai},
  title   = {Thermodynamics of the {Ising} Model Encoded in Restricted {Boltzmann} Machines},
  journal = {Entropy},
  year    = {2022},
  volume  = {24},
  number  = {12},
  pages   = {1701},
  doi     = {10.3390/e24121701},
  url     = {https://doi.org/10.3390/e24121701}
}

@article{AartsLuciniPark2025,
  author  = {Aarts, Gert and Lucini, Biagio and Park, Chanju},
  title   = {Stochastic Weight Matrix Dynamics During Learning and {Dyson}
             {Brownian} Motion},
  journal = {Physical Review E},
  volume  = {111},
  pages   = {015303},
  year    = {2025},
  doi     = {10.1103/PhysRevE.111.015303},
  url     = {https://doi.org/10.1103/PhysRevE.111.015303}
}

@misc{BerglundRaiko2014,
  author        = {Berglund, Mathias and Raiko, Tapani},
  title         = {Stochastic Gradient Estimate Variance in Contrastive Divergence and Persistent Contrastive Divergence},
  year          = {2013},
  eprint        = {1312.6002},
  archiveprefix = {arXiv},
  primaryclass  = {cs.NE},
  note          = {{ICLR} 2014 workshop track},
  doi           = {10.48550/arXiv.1312.6002},
  url           = {https://arxiv.org/abs/1312.6002}
}

@inproceedings{ChenKuninYamamuraGanguli2023,
  author    = {Chen, Feng and Kunin, Daniel and Yamamura, Atsushi and Ganguli, Surya},
  title     = {Stochastic Collapse: How Gradient Noise Attracts {SGD} Dynamics Towards Simpler Subnetworks},
  booktitle = {Advances in Neural Information Processing Systems 36},
  pages     = {35027--35063},
  year      = {2023},
  doi       = {10.52202/075280-1522},
  eprint    = {2306.04251},
  archiveprefix = {arXiv},
  url       = {https://arxiv.org/abs/2306.04251}
}

@inproceedings{BenArousGheissariJagannath2022,
  author    = {Ben Arous, G{\'e}rard and Gheissari, Reza and Jagannath, Aukosh},
  title     = {High-Dimensional Limit Theorems for {SGD}: Effective Dynamics and Critical Scaling},
  booktitle = {Advances in Neural Information Processing Systems 35},
  year      = {2022},
  eprint    = {2206.04030},
  archiveprefix = {arXiv},
  url       = {https://arxiv.org/abs/2206.04030}
}

@inproceedings{Ziyin2024,
  author    = {Ziyin, Liu},
  title     = {Symmetry Induces Structure and Constraint of Learning},
  booktitle = {Proceedings of the 41st International Conference on Machine Learning},
  series    = {Proceedings of Machine Learning Research},
  volume    = {235},
  pages     = {62847--62866},
  publisher = {PMLR},
  year      = {2024},
  url       = {https://proceedings.mlr.press/v235/ziyin24a.html}
}

@inproceedings{AgoritsasCataniaDecelleSeoane2023,
  author    = {Agoritsas, Elisabeth and Catania, Giovanni and Decelle, Aur{\'e}lien and Seoane, Beatriz},
  title     = {Explaining the Effects of Non-Convergent {MCMC} in the Training of Energy-Based Models},
  booktitle = {Proceedings of the 40th International Conference on Machine Learning},
  series    = {Proceedings of Machine Learning Research},
  volume    = {202},
  pages     = {322--336},
  publisher = {PMLR},
  year      = {2023},
  url       = {https://proceedings.mlr.press/v202/agoritsas23a.html}
}

@article{TheriaultToselloTantari2025,
  author  = {Th{\'e}riault, Robin and Tosello, Francesco and Tantari, Daniele},
  title   = {Modeling Structured Data Learning with Restricted {Boltzmann} Machines in the Teacher--Student Setting},
  journal = {Neural Networks},
  volume  = {189},
  pages   = {107542},
  year    = {2025},
  eprint  = {2410.16150},
  archiveprefix = {arXiv},
  doi     = {10.1016/j.neunet.2025.107542},
  url     = {https://doi.org/10.1016/j.neunet.2025.107542}
}

@article{HarshTubianaCoccoMonasson2020,
  author  = {Harsh, Moshir and Tubiana, J{\'e}r{\^o}me and Cocco, Simona and Monasson, R{\'e}mi},
  title   = {{`Place-cell'} Emergence and Learning of Invariant Data with Restricted {Boltzmann} Machines: Breaking and Dynamical Restoration of Continuous Symmetries in the Weight Space},
  journal = {Journal of Physics A: Mathematical and Theoretical},
  year    = {2020},
  volume  = {53},
  number  = {17},
  pages   = {174002},
  eprint  = {1912.12942},
  archiveprefix = {arXiv},
  doi     = {10.1088/1751-8121/ab7d00},
  url     = {https://doi.org/10.1088/1751-8121/ab7d00}
}

@inproceedings{WangLu2016,
  author    = {Wang, Chuang and Lu, Yue M.},
  title     = {Online Learning for Sparse {PCA} in High Dimensions: Exact Dynamics and Phase Transitions},
  booktitle = {2016 IEEE Information Theory Workshop (ITW)},
  year      = {2016},
  pages     = {186--190},
  eprint    = {1609.02191},
  archiveprefix = {arXiv},
  doi       = {10.1109/ITW.2016.7606821},
  url       = {https://doi.org/10.1109/ITW.2016.7606821}
}

@book{HorsthemkeLefever1984,
  author    = {Horsthemke, Werner and Lefever, Ren{\'e}},
  title     = {Noise-Induced Transitions: Theory and Applications in Physics, Chemistry, and Biology},
  series    = {Springer Series in Synergetics},
  volume    = {15},
  publisher = {Springer},
  address   = {Berlin},
  year      = {1984}
}

@book{ChaikinLubensky1995,
  author    = {Chaikin, Paul M. and Lubensky, Tom C.},
  title     = {Principles of Condensed Matter Physics},
  publisher = {Cambridge University Press},
  address   = {Cambridge},
  year      = {1995}
}

@misc{BuchacaEtAl2013,
  author        = {Buchaca, David and Romero, Enrique and Mazzanti, Ferran and Delgado, Jordi},
  title         = {Stopping Criteria in Contrastive Divergence: Alternatives to the Reconstruction Error},
  year          = {2013},
  eprint        = {1312.6062},
  archiveprefix = {arXiv},
  url           = {https://arxiv.org/abs/1312.6062}
}

@article{WatkinNadal1994,
  author  = {Watkin, Timothy L. H. and Nadal, Jean-Pierre},
  title   = {Optimal Unsupervised Learning},
  journal = {Journal of Physics A: Mathematical and General},
  volume  = {27},
  pages   = {1899--1915},
  year    = {1994},
  doi     = {10.1088/0305-4470/27/6/016},
  url     = {https://doi.org/10.1088/0305-4470/27/6/016}
}

@article{ReimannVandenBroeck1996,
  author  = {Reimann, Peter and Van den Broeck, Christian},
  title   = {Learning by Examples from a Nonuniform Distribution},
  journal = {Physical Review E},
  volume  = {53},
  pages   = {3989--3998},
  year    = {1996},
  doi     = {10.1103/PhysRevE.53.3989},
  url     = {https://doi.org/10.1103/PhysRevE.53.3989}
}

@incollection{Smolensky1986,
  author    = {Smolensky, Paul},
  title     = {Information Processing in Dynamical Systems: Foundations of Harmony Theory},
  booktitle = {Parallel Distributed Processing: Explorations in the Microstructure of Cognition, Volume 1: Foundations},
  editor    = {Rumelhart, David E. and McClelland, James L. and {PDP Research Group}},
  publisher = {MIT Press},
  address   = {Cambridge, MA},
  year      = {1986},
  pages     = {194--281}
}

@article{DecelleFurtlehnerNavasGomezSeoane2024,
  author  = {Decelle, Aur{\'e}lien and Furtlehner, Cyril and Navas G{\'o}mez, Alfonso de Jes{\'u}s and Seoane, Beatriz},
  title   = {Inferring Effective Couplings with Restricted {Boltzmann} Machines},
  journal = {SciPost Physics},
  volume  = {16},
  number  = {4},
  pages   = {095},
  year    = {2024},
  doi     = {10.21468/SciPostPhys.16.4.095},
  url     = {https://doi.org/10.21468/SciPostPhys.16.4.095}
}

@article{Oja1982,
  author  = {Oja, Erkki},
  title   = {Simplified Neuron Model as a Principal Component Analyzer},
  journal = {Journal of Mathematical Biology},
  volume  = {15},
  number  = {3},
  pages   = {267--273},
  year    = {1982},
  doi     = {10.1007/BF00275687},
  url     = {https://doi.org/10.1007/BF00275687}
}

@article{BiehlMietzner1993,
  author  = {Biehl, M. and Mietzner, A.},
  title   = {Statistical Mechanics of Unsupervised Learning},
  journal = {Europhysics Letters},
  volume  = {24},
  number  = {5},
  pages   = {421--426},
  year    = {1993},
  doi     = {10.1209/0295-5075/24/5/017},
  url     = {https://doi.org/10.1209/0295-5075/24/5/017}
}

@article{Biehl1994,
  author  = {Biehl, M.},
  title   = {An Exactly Solvable Model of Unsupervised Learning},
  journal = {Europhysics Letters},
  volume  = {25},
  number  = {5},
  pages   = {391--396},
  year    = {1994},
  doi     = {10.1209/0295-5075/25/5/014},
  url     = {https://doi.org/10.1209/0295-5075/25/5/014}
}

@inproceedings{LiWangLiuZhang2017,
  author    = {Li, Chris Junchi and Wang, Mengdi and Liu, Han and Zhang, Tong},
  title     = {Diffusion Approximations for Online Principal Component Estimation and Global Convergence},
  booktitle = {Advances in Neural Information Processing Systems 30},
  year      = {2017},
  url       = {https://proceedings.neurips.cc/paper_files/paper/2017/hash/13f3cf8c531952d72e5847c4183e6910-Abstract.html}
}

@inproceedings{PretoriusKroonKamper2018,
  author    = {Pretorius, Arnu and Kroon, Steve and Kamper, Herman},
  title     = {Learning Dynamics of Linear Denoising Autoencoders},
  booktitle = {Proceedings of the 35th International Conference on Machine Learning},
  series    = {Proceedings of Machine Learning Research},
  volume    = {80},
  pages     = {4141--4150},
  publisher = {PMLR},
  year      = {2018},
  url       = {https://proceedings.mlr.press/v80/pretorius18a.html}
}

@techreport{WilliamsAgakov2002,
  author      = {Williams, Christopher K. I. and Agakov, Felix V.},
  title       = {An Analysis of Contrastive Divergence Learning in {Gaussian} {Boltzmann} Machines},
  institution = {University of Edinburgh},
  year        = {2002},
  url         = {https://www.research.ed.ac.uk/en/publications/an-analysis-of-contrastive-divergence-learning-in-gaussian-boltzm}
}

@inproceedings{SwerskyChenMarlinDeFreitas2010,
  author    = {Swersky, Kevin and Chen, Bo and Marlin, Ben and de Freitas, Nando},
  title     = {A Tutorial on Stochastic Approximation Algorithms for Training Restricted {Boltzmann} Machines and Deep Belief Nets},
  booktitle = {2010 Information Theory and Applications Workshop (ITA)},
  pages     = {1--10},
  publisher = {IEEE},
  year      = {2010},
  doi       = {10.1109/ITA.2010.5454138},
  url       = {https://doi.org/10.1109/ITA.2010.5454138}
}

@article{FachechiAgliariAquaroCoolenMulder2025,
  author  = {Fachechi, Alberto and Agliari, Elena and Aquaro, Miriam and Coolen, Anthony and Mulder, Menno},
  title   = {Fundamental Operating Regimes, Hyper-Parameter Fine-Tuning and Glassiness: Towards an Interpretable Replica-Theory for Trained Restricted {Boltzmann} Machines},
  journal = {Journal of Physics A: Mathematical and Theoretical},
  volume  = {58},
  number  = {6},
  pages   = {065004},
  year    = {2025},
  doi     = {10.1088/1751-8121/ada986},
  url     = {https://doi.org/10.1088/1751-8121/ada986}
}

@article{HuangToyoizumi2016,
  author  = {Huang, Haiping and Toyoizumi, Taro},
  title   = {Unsupervised Feature Learning from Finite Data by Message Passing: Discontinuous versus Continuous Phase Transition},
  journal = {Physical Review E},
  volume  = {94},
  number  = {6},
  pages   = {062310},
  year    = {2016},
  doi     = {10.1103/PhysRevE.94.062310},
  url     = {https://doi.org/10.1103/PhysRevE.94.062310}
}

@article{CallawayDoanLambRasmussen2017,
  author  = {Callaway, Mark and Doan, Thai Son and Lamb, Jeroen S. W. and Rasmussen, Martin},
  title   = {The Dichotomy Spectrum for Random Dynamical Systems and Pitchfork Bifurcations with Additive Noise},
  journal = {Annales de l'Institut Henri Poincar{\'e}, Probabilit{\'e}s et Statistiques},
  volume  = {53},
  number  = {4},
  pages   = {1548--1574},
  year    = {2017},
  doi     = {10.1214/16-AIHP763},
  url     = {https://doi.org/10.1214/16-AIHP763}
}

@article{AumaitreMallickPetrelis2006,
  author  = {Auma{\^\i}tre, S{\'e}bastien and Mallick, Kirone and P{\'e}tr{\'e}lis, Fran{\c{c}}ois},
  title   = {Effects of the Low Frequencies of Noise on On--Off Intermittency},
  journal = {Journal of Statistical Physics},
  volume  = {123},
  number  = {4},
  pages   = {909--927},
  year    = {2006},
  doi     = {10.1007/s10955-006-9116-9},
  url     = {https://doi.org/10.1007/s10955-006-9116-9}
}

@inproceedings{SaxeMcClellandGanguli2014,
  author        = {Saxe, Andrew M. and McClelland, James L. and Ganguli, Surya},
  title         = {Exact Solutions to the Nonlinear Dynamics of Learning in Deep Linear Neural Networks},
  booktitle     = {2nd International Conference on Learning Representations (ICLR)},
  year          = {2014},
  eprint        = {1312.6120},
  archiveprefix = {arXiv},
  url           = {https://arxiv.org/abs/1312.6120}
}

@inproceedings{HaoChenWeiLeeMa2021,
  author    = {HaoChen, Jeff Z. and Wei, Colin and Lee, Jason and Ma, Tengyu},
  title     = {Shape Matters: Understanding the Implicit Bias of the Noise Covariance},
  booktitle = {Proceedings of Thirty Fourth Conference on Learning Theory},
  series    = {Proceedings of Machine Learning Research},
  volume    = {134},
  pages     = {2315--2357},
  publisher = {PMLR},
  year      = {2021},
  url       = {https://proceedings.mlr.press/v134/haochen21a.html}
}

@inproceedings{ZiyinLiSimonUeda2022,
  author        = {Ziyin, Liu and Li, Botao and Simon, James B. and Ueda, Masahito},
  title         = {{SGD} Can Converge to Local Maxima},
  booktitle     = {International Conference on Learning Representations (ICLR)},
  year          = {2022},
  eprint        = {2107.11774},
  archiveprefix = {arXiv},
  url           = {https://openreview.net/forum?id=9XhPLAjjRB}
}

@misc{ZiyinLiGalantiUeda2023,
  author        = {Ziyin, Liu and Li, Botao and Galanti, Tomer and Ueda, Masahito},
  title         = {Type-{II} Saddles and Probabilistic Stability of Stochastic Gradient Descent},
  year          = {2023},
  eprint        = {2303.13093},
  archiveprefix = {arXiv},
  url           = {https://arxiv.org/abs/2303.13093}
}

@article{ZiyinLiUeda2025,
  author  = {Ziyin, Liu and Li, Hongchao and Ueda, Masahito},
  title   = {Noise Balance and Stationary Distribution of Stochastic Gradient Descent},
  journal = {Physical Review E},
  volume  = {111},
  number  = {6},
  pages   = {065303},
  year    = {2025},
  doi     = {10.1103/PhysRevE.111.065303},
  url     = {https://doi.org/10.1103/PhysRevE.111.065303}
}

@article{BarberSaadSollich1996,
  author  = {Barber, David and Saad, David and Sollich, Peter},
  title   = {Finite-Size Effects in On-Line Learning of Multilayer Neural Networks},
  journal = {Europhysics Letters},
  volume  = {34},
  number  = {2},
  pages   = {151--156},
  year    = {1996},
  doi     = {10.1209/epl/i1996-00431-5},
  url     = {https://doi.org/10.1209/epl/i1996-00431-5}
}

@inproceedings{SclocchiGeigerWyart2023,
  author    = {Sclocchi, Antonio and Geiger, Mario and Wyart, Matthieu},
  title     = {Dissecting the Effects of {SGD} Noise in Distinct Regimes of Deep Learning},
  booktitle = {Proceedings of the 40th International Conference on Machine Learning},
  series    = {Proceedings of Machine Learning Research},
  volume    = {202},
  pages     = {30381--30405},
  publisher = {PMLR},
  year      = {2023},
  url       = {https://proceedings.mlr.press/v202/sclocchi23a.html}
}

@article{ParkLuciniAarts2025,
  author  = {Park, Chanju and Lucini, Biagio and Aarts, Gert},
  title   = {Phase Diagram and Eigenvalue Dynamics of Stochastic Gradient Descent in Multilayer Neural Networks},
  journal = {Machine Learning: Science and Technology},
  volume  = {6},
  number  = {4},
  pages   = {045048},
  year    = {2025},
  doi     = {10.1088/2632-2153/ae1acc},
  url     = {https://doi.org/10.1088/2632-2153/ae1acc}
}

@inproceedings{LiMalladiArora2021,
  author    = {Li, Zhiyuan and Malladi, Sadhika and Arora, Sanjeev},
  title     = {On the Validity of Modeling {SGD} with Stochastic Differential Equations ({SDEs})},
  booktitle = {Advances in Neural Information Processing Systems 34},
  pages     = {12712--12725},
  year      = {2021},
  url       = {https://proceedings.neurips.cc/paper_files/paper/2021/hash/69f62956429865909921fa916d61c1f8-Abstract.html}
}

@article{CrauelFlandoli1998,
  author  = {Crauel, Hans and Flandoli, Franco},
  title   = {Additive Noise Destroys a Pitchfork Bifurcation},
  journal = {Journal of Dynamics and Differential Equations},
  volume  = {10},
  number  = {2},
  pages   = {259--274},
  year    = {1998},
  doi     = {10.1023/A:1022665916629},
  url     = {https://doi.org/10.1023/A:1022665916629}
}

@article{SchenzleBrand1979,
  author  = {Schenzle, Axel and Brand, Helmut},
  title   = {Multiplicative Stochastic Processes in Statistical Physics},
  journal = {Physical Review A},
  volume  = {20},
  number  = {4},
  pages   = {1628--1640},
  year    = {1979},
  doi     = {10.1103/PhysRevA.20.1628},
  url     = {https://doi.org/10.1103/PhysRevA.20.1628}
}

@article{GrahamSchenzle1982,
  author  = {Graham, Robert and Schenzle, Axel},
  title   = {Stabilization by Multiplicative Noise},
  journal = {Physical Review A},
  volume  = {26},
  number  = {3},
  pages   = {1676--1685},
  year    = {1982},
  doi     = {10.1103/PhysRevA.26.1676},
  url     = {https://doi.org/10.1103/PhysRevA.26.1676}
}

@article{PlattSpiegelTresser1993,
  author  = {Platt, N. and Spiegel, E. A. and Tresser, C.},
  title   = {On-Off Intermittency: A Mechanism for Bursting},
  journal = {Physical Review Letters},
  volume  = {70},
  number  = {3},
  pages   = {279--282},
  year    = {1993},
  doi     = {10.1103/PhysRevLett.70.279},
  url     = {https://doi.org/10.1103/PhysRevLett.70.279}
}

@article{HeagyPlattHammel1994,
  author  = {Heagy, J. F. and Platt, N. and Hammel, S. M.},
  title   = {Characterization of On-Off Intermittency},
  journal = {Physical Review E},
  volume  = {49},
  number  = {2},
  pages   = {1140--1150},
  year    = {1994},
  doi     = {10.1103/PhysRevE.49.1140},
  url     = {https://doi.org/10.1103/PhysRevE.49.1140}
}

@article{DesaiZwanzig1978,
  author  = {Desai, Rashmi C. and Zwanzig, Robert},
  title   = {Statistical Mechanics of a Nonlinear Stochastic Model},
  journal = {Journal of Statistical Physics},
  volume  = {19},
  number  = {1},
  pages   = {1--24},
  year    = {1978},
  doi     = {10.1007/BF01020331},
  url     = {https://doi.org/10.1007/BF01020331}
}

@article{HeskesKappen1991,
  author  = {Heskes, Tom M. and Kappen, Bert},
  title   = {Learning Processes in Neural Networks},
  journal = {Physical Review A},
  volume  = {44},
  number  = {4},
  pages   = {2718--2726},
  year    = {1991},
  doi     = {10.1103/PhysRevA.44.2718},
  url     = {https://doi.org/10.1103/PhysRevA.44.2718}
}

@article{SaadSolla1995PRL,
  author  = {Saad, David and Solla, Sara A.},
  title   = {Exact Solution for On-Line Learning in Multilayer Neural Networks},
  journal = {Physical Review Letters},
  volume  = {74},
  number  = {21},
  pages   = {4337--4340},
  year    = {1995},
  doi     = {10.1103/PhysRevLett.74.4337},
  url     = {https://doi.org/10.1103/PhysRevLett.74.4337}
}

@article{SaadSolla1995PRE,
  author  = {Saad, David and Solla, Sara A.},
  title   = {On-Line Learning in Soft Committee Machines},
  journal = {Physical Review E},
  volume  = {52},
  number  = {4},
  pages   = {4225--4243},
  year    = {1995},
  doi     = {10.1103/PhysRevE.52.4225},
  url     = {https://doi.org/10.1103/PhysRevE.52.4225}
}

@article{BiehlSchwarze1995,
  author  = {Biehl, Michael and Schwarze, Holm},
  title   = {Learning by On-Line Gradient Descent},
  journal = {Journal of Physics A: Mathematical and General},
  volume  = {28},
  number  = {3},
  pages   = {643--656},
  year    = {1995},
  doi     = {10.1088/0305-4470/28/3/018},
  url     = {https://doi.org/10.1088/0305-4470/28/3/018}
}

@inproceedings{NijkampHillZhuWu2019,
  author        = {Nijkamp, Erik and Hill, Mitch and Zhu, Song-Chun and Wu, Ying Nian},
  title         = {Learning Non-Convergent Non-Persistent Short-Run {MCMC} Toward Energy-Based Model},
  booktitle     = {Advances in Neural Information Processing Systems 32},
  year          = {2019},
  eprint        = {1904.09770},
  archiveprefix = {arXiv},
  url           = {https://arxiv.org/abs/1904.09770}
}

@article{JiangWuJinWong2018,
  author  = {Jiang, Bai and Wu, Tung-Yu and Jin, Yifan and Wong, Wing H.},
  title   = {Convergence of Contrastive Divergence Algorithm in Exponential Family},
  journal = {The Annals of Statistics},
  volume  = {46},
  number  = {6A},
  pages   = {3067--3098},
  year    = {2018},
  doi     = {10.1214/17-AOS1649},
  url     = {https://doi.org/10.1214/17-AOS1649}
}

@incollection{MontavonMuller2012,
  author    = {Montavon, Gr{\'e}goire and M{\"u}ller, Klaus-Robert},
  title     = {Deep {Boltzmann} Machines and the Centering Trick},
  booktitle = {Neural Networks: Tricks of the Trade},
  year      = {2012},
  volume    = {7700},
  series    = {Lecture Notes in Computer Science},
  pages     = {621--637},
  publisher = {Springer},
  doi       = {10.1007/978-3-642-35289-8_33},
  url       = {https://doi.org/10.1007/978-3-642-35289-8_33}
}

@article{FischerIgel2014,
  author  = {Fischer, Asja and Igel, Christian},
  title   = {Training Restricted {Boltzmann} Machines: An Introduction},
  journal = {Pattern Recognition},
  year    = {2014},
  volume  = {47},
  number  = {1},
  pages   = {25--39},
  doi     = {10.1016/j.patcog.2013.05.025},
  url     = {https://doi.org/10.1016/j.patcog.2013.05.025}
}

@article{Heskes1994,
  author  = {Heskes, Tom},
  title   = {On {Fokker--Planck} Approximations of On-Line Learning Processes},
  journal = {Journal of Physics A: Mathematical and General},
  year    = {1994},
  volume  = {27},
  number  = {15},
  pages   = {5145--5160},
  doi     = {10.1088/0305-4470/27/15/015},
  url     = {https://doi.org/10.1088/0305-4470/27/15/015}
}

@misc{NatzukaJunior2026CD1Noise,
  author       = {Natzuka Junior, Sidney},
  title        = {{cd1noise}: Code and Data for ``Noise Effects of {CD-1} Training near the Mode-Learning Transition in Restricted {Boltzmann} Machines''},
  year         = {2026},
  howpublished = {Zenodo},
  note         = {Version 1.0.0},
  doi          = {10.5281/zenodo.24686500},
  url          = {https://doi.org/10.5281/zenodo.24686500}
}

\end{document}